\documentclass[aps, pra, twocolumn, superscriptaddress, longbibliography]{revtex4-2}
\input{components/settings}
\newcommand{\half}{\tfrac{1}{2}}
\newcommand{\raw}{\mathrm{raw}}

\newcommand{\id}{I}
\newcommand{\Te}{T_{\mathrm{even}}}
\newcommand{\To}{T_{\mathrm{odd}}}
\newcommand{\Tint}{V_{\mathrm{int}}}
\newcommand{\cdag}{c^{\dagger}}
\newcommand{\g}{\gamma}
\newcommand{\ii}{\mathrm{i}}

\begin{document}

\title{MPS Compressed Majorana Propagation}

\author{Hirmay~Sandesara\,\orcidlink{0000-0001-7098-8673}}
\email{hirmay.sandesara@tum.de}
\affiliation{Technical University of Munich, School of Computation, Information and Technology, Department of Computer Science, Boltzmannstr.~3, 85748 Garching, Germany}

\author{Benjamin~Decker\,\orcidlink{0000-0002-0921-0026}}
\email{benjamin.decker@tum.de}
\affiliation{Technical University of Munich, School of Computation, Information and Technology, Department of Computer Science, Boltzmannstr.~3, 85748 Garching, Germany}
\affiliation{Munich Center for Quantum Science and Technology (MCQST), Schellingstr.~4, 80799 Munich, Germany}

\author{Christian~B.~Mendl\,\orcidlink{0000-0002-6386-0230}}
\email{christian.mendl@tum.de}
\affiliation{Technical University of Munich, School of Computation, Information and Technology, Department of Computer Science, Boltzmannstr.~3, 85748 Garching, Germany}
\affiliation{Munich Center for Quantum Science and Technology (MCQST), Schellingstr.~4, 80799 Munich, Germany}
\affiliation{Technical University of Munich, Institute for Advanced Study, Lichtenbergstr.~2a, 85748 Garching, Germany}

\date{December 14, 2026}

\begin{abstract}
Majorana propagation approximates Trotterized Heisenberg evolution by expanding a fermionic operator in Majorana strings and truncating small contributions.
In imaginary time this builds thermal operators $e^{-\beta H}$, but retained string counts grow rapidly with inverse temperature $\beta$. On a 37-site triangular-lattice Hubbard model, Rudolph et al.'s simulations reached $500\,\mathrm{GB}$.
To curb this growth in imaginary and real time, we compress the tensor of Majorana-string coefficients as an operator-space matrix product state (MPS) rather than an explicit sparse dictionary.
A $\mathbb{Z}_2$ parity block-sparse MPS carries a virtual bond charge that tracks non-local fermionic crossing signs across local, long-range, and linearized two-dimensional couplings.
On the triangular-lattice Hubbard model, the MPS energy error is 6--16$\times$ smaller on 19 sites and 8--11$\times$ smaller on 37 sites than with the open-source code Rudolph et al.\ used, on the same first-order Trotter product and with less memory.
At a maximum bond dimension of 32, the thermal MPS reached $\beta=1$ on 1027 sites with $0.22\,\mathrm{GiB}$ of peak process memory, although its energy error at fixed bond dimension grows with lattice width.

\end{abstract}

\maketitle

\newcommand{\chapterfile}[1]{\input{#1}}

\section{Introduction}
\label{sec:introduction}

The Fermi--Hubbard model~\cite{Hubbard_1963} is exactly solvable in one dimension~\cite{Lieb_1968}, whereas in higher dimensions exponential Hilbert-space growth and the quantum Monte Carlo sign problem~\cite{troyer2004computationalcomplexityfundamentallimitations} make thermal states and dynamics hard to compute.
On the frustrated triangular lattice, numerical linked-cluster expansions (NLCE) have provided high- to moderate-temperature references for the Hubbard model~\cite{garwood2022siteresolvedobservablesdopedspinimbalanced}.

\emph{Majorana propagation}~\cite{miller2025simulationfermioniccircuitsusing} approximates Trotterized Heisenberg evolution by expanding an operator in Majorana strings and truncating small coefficients (and, where valid, long strings); its polynomial scaling on an ensemble of quantum-chemistry circuits~\cite{miller2025simulationfermioniccircuitsusing} does not extend to the interacting thermal and real-time problems studied here.
D'Anna et al.~\cite{danna2026majoranastringsimulationnonequilibrium} used it to study dynamics after a quench in the Fermi--Hubbard model, and Rudolph et al.~\cite{rudolph2026thermalstatesimulationpauli} extended it to thermal states by evolving $I$ in imaginary time to build $e^{-\beta H}$ in a Majorana-string expansion.
At lower temperatures, high-weight strings cannot be dropped by length (\cref{sec:dictionary}), so storage grows rapidly: their 37-site triangular-lattice Hubbard runs required on the order of $500\,\mathrm{GB}$~\cite[Fig.~5]{rudolph2026thermalstatesimulationpauli}.

Instead of a \emph{dictionary}, we compress the full Majorana-string coefficient tensor as an \emph{operator matrix product state} (operator MPS)~\cite{schollwoeck2011densitymatrixrenormalizationgroupage} with a four-dimensional local operator basis per fermionic mode. The coefficient norm equals the normalized Hilbert--Schmidt norm of the operator (\cref{eq:operator-coefficient-norm}).
While matrix product density operators (MPDOs) with thermal purification~\cite{verstraete2004matrixproductdensityoperators}, superoperator renormalization~\cite{zwolak2004mixedstatedynamicsonedimensionalquantum}, minimally entangled typical thermal states (METTS)~\cite{white2009minimallyentangledtypicalquantum}, Heisenberg-picture MPS~\cite{hartmann2009densitymatrixrenormalizationgroup}, and fermionic tensor networks~\cite{corboz2009fermionicmultiscaleentanglementrenormalization,bultinck2017fermionicmatrixproductstates,gao2025fermionictensornetworkcontraction} are established, we compress the same Majorana-string coefficients inside gate-by-gate propagation~\cite{miller2025simulationfermioniccircuitsusing,rudolph2026thermalstatesimulationpauli} to compare MPS and dictionary storage directly.
To treat local and long-range couplings in one representation, including those of two-dimensional lattices whose sites are ordered along a chain (linearized), we build on fermionic tensor networks, which attach $\mathbb{Z}_2$ parity labels to tensor legs to account for fermionic signs~\cite{corboz2009fermionicmultiscaleentanglementrenormalization,bultinck2017fermionicmatrixproductstates,gao2025fermionictensornetworkcontraction}. We adapt this construction to the Majorana-string coefficients: a $\mathbb{Z}_2$ parity block-sparse MPS carries a \emph{virtual} (\emph{prefix}) \emph{charge} on each bond equal to the left-mode parity, reads non-local crossing signs at gate endpoints, and compresses spanned cuts per parity sector.

The dictionary is economical when few strings have appreciable coefficients, as can happen at high temperature or shortly after a local operator starts to evolve. The MPS can store many such coefficients compactly if the operator Schmidt rank stays low.
We compare the two representations on nearest-neighbor spinless chains of up to 100 sites and on 19- and 37-site triangular-lattice Hubbard hexagons~\cite{rudolph2026thermalstatesimulationpauli}. Additional tests cover long-range spinless chains and 7-site hexagons (\cref{sec:lr-thermal,app:tri-real}). We match the gates, order, and local cutoff $\epsilon$ except on the thermal hexagons, where we run the open-source library Rudolph et al.\ used, \texttt{MajoranaPropagation.jl}~\cite{majoranapropagation_jl,danna2026majoranastringsimulationnonequilibrium}, with their gates and threshold.
To test how the MPS scales beyond these comparisons, we report results on triangular-lattice Hubbard hexagons of up to 1027 sites, including partial runs at the largest size, and compare energies at fixed bond dimension.
Because different truncation bases make equal local cutoffs inequivalent globally and local losses compound alongside Trotter error, we report runtime, storage, bond growth, errors against exact evolution and the untruncated Trotter product, and physical observables.

\section{Preliminaries}
\label{sec:preliminaries}

We fix our Majorana conventions, models, and dictionary baseline. Derivations are in \cref{app:majorana-details}.

\subsection{Majorana strings}
\label{sec:strings}

Each mode $j$ carries two Hermitian, self-inverse Majoranas~\cite{bravyi2000fermionicquantumcomputation} satisfying $\{\gamma_a,\gamma_b\}=2\delta_{ab}$:
\begin{equation}
\gamma_{2j} = c_j + c_j^\dagger,
\qquad
\gamma_{2j+1} = \frac{c_j - c_j^\dagger}{\ii},
\label{eq:majorana-def}
\end{equation}
\begin{equation}
c_j = \tfrac12\left(\gamma_{2j} + \ii\gamma_{2j+1}\right),
\qquad
c_j^\dagger = \tfrac12\left(\gamma_{2j} - \ii\gamma_{2j+1}\right).
\label{eq:c-from-majorana}
\end{equation}
Operators on $L$ modes expand in the $4^L$ ordered Majorana products, which we call \emph{raw strings} because they carry no phase convention to enforce Hermiticity: $R_m=\gamma_{a_1}\cdots\gamma_{a_k}$ ($a_1<\cdots<a_k$).
The bit mask $0\leq m<2^{2L}$ has bit $a$ set exactly when $\gamma_a$ appears in the product. The string length $|m|$, also called the Majorana weight, is the number of set bits: for example, $m=9=1001_2$ labels $R_9=\g_0\g_3$ and has length two.
Reversing $|m|$ Majoranas gives
\begin{equation}
R_m^\dagger=\g_{a_k}\cdots\g_{a_1}=(-1)^{|m|(|m|-1)/2}\,R_m ,
\label{eq:raw-dagger}
\end{equation}
so $R_m$ is Hermitian exactly when $|m|\equiv0,1\pmod4$.
Dividing out a phase $\phi(m)$ gives the Hermitian strings
\begin{equation}
M_m = \frac{R_m}{\phi(m)} = \alpha(m)\, R_m,
\qquad
\alpha(m) = \phi(m)^{*},
\label{eq:alpha-def}
\end{equation}
with
\begin{equation}
\phi(m)=\begin{cases}
1, & |m|\equiv0,1 \pmod 4,\\
-\ii, & |m|\equiv2,3 \pmod 4,
\end{cases}
\label{eq:raw-global-phase}
\end{equation}
and they satisfy $M_m^2=I$ (\cref{app:majorana-details}).
Multiplying two strings cancels their shared Majoranas and leaves bit mask $m\oplus m'$ (\cref{eq:string_product_local}),
\begin{equation}
R_m R_{m'} = (-1)^{\nu(m,m')} R_{m\oplus m'},
\label{eq:mask-sign}
\end{equation}
where $\nu(m,m')$ counts, modulo 2, the index inversions: pairs of a set bit $a$ of $m$ and a set bit $b$ of $m'$ with $a>b$.
Two strings therefore commute or anticommute as
\begin{equation}
R_m R_{m'} = (-1)^{|m||m'|-|m\wedge m'|} R_{m'} R_m,
\label{eq:string-commutation}
\end{equation}
where $|m\wedge m'|$ counts the Majoranas the two strings share. This fixes dictionary branching (\cref{sec:dictionary}) and commuting Trotter layers (\cref{sec:evolution}).

\subsection{Models}
\label{sec:models}

\begin{figure}[tb]
\centering
\resizebox{\columnwidth}{!}{%
\begin{tikzpicture}[font=\small,
  bond/.style={Slate!70,thick},
  far/.style={Slate!45},
  lsite/.style={circle,draw=Pantone540,fill=Pantone283!23,minimum size=5.4mm,inner sep=0pt,font=\scriptsize},
  center/.style={lsite,fill=Pantone158!45}]
 \node[font=\normalsize] at (-0.8,4.3) {(a)};
 \draw[bond] (0,4.3) -- (8,4.3);
 \foreach \k in {0,...,7} {\ifnum\k=4 \node[center] at (8*\k/7,4.3) {\k};\else\node[lsite] at (8*\k/7,4.3) {\k};\fi}
 \node at (1.714,4.72) {$t,\ V$};
 \node[font=\normalsize] at (-0.8,2.0) {(b)};
 \foreach \i in {0,...,3} {
   \pgfmathtruncatemacro{\js}{\i+2}
   \foreach \j in {\js,...,5} {
     \pgfmathsetmacro{\h}{2.27+0.24*(\j-\i)}
     \draw[far] (1.6*\i,2.27) .. controls (1.6*\i,\h) and (1.6*\j,\h) .. (1.6*\j,2.27);}}
 \draw[Pantone540,thick,dashed] (0,1.73) .. controls (0,0.85) and (8,0.85) .. (8,1.73);
 \node[Pantone540,fill=white,inner sep=1pt] at (4,1.07) {$t_{0,N-1}$};
 \node[above] at (4,3.15) {$V_{ij}$};
 \draw[bond] (0,2.0) -- (8,2.0);
 \foreach \k in {0,...,5} {\ifnum\k=3 \node[center] at (1.6*\k,2.0) {\k};\else\node[lsite] at (1.6*\k,2.0) {\k};\fi}
 \node[font=\normalsize] at (-0.8,-0.3) {(c)};
\begin{scope}[xshift=0.0cm, yshift=-0.75cm, scale=1.15]
  \draw[bond] (0.500,0.000) -- (1.000,-0.866);
  \draw[bond] (0.500,0.000) -- (1.500,0.000);
  \draw[bond] (0.500,0.000) -- (0.000,-0.866);
  \draw[bond] (1.500,0.000) -- (2.000,-0.866);
  \draw[bond] (1.500,0.000) -- (1.000,-0.866);
  \draw[bond] (0.000,-0.866) -- (0.500,-1.732);
  \draw[bond] (0.000,-0.866) -- (1.000,-0.866);
  \draw[bond] (1.000,-0.866) -- (1.500,-1.732);
  \draw[bond] (1.000,-0.866) -- (2.000,-0.866);
  \draw[bond] (1.000,-0.866) -- (0.500,-1.732);
  \draw[bond] (2.000,-0.866) -- (1.500,-1.732);
  \draw[bond] (0.500,-1.732) -- (1.500,-1.732);
  \node[lsite] at (0.500,0.000) {0};
  \node[lsite] at (1.500,0.000) {1};
  \node[lsite] at (0.000,-0.866) {2};
  \node[center] at (1.000,-0.866) {3};
  \node[lsite] at (2.000,-0.866) {4};
  \node[lsite] at (0.500,-1.732) {5};
  \node[lsite] at (1.500,-1.732) {6};
\end{scope}
\begin{scope}[xshift=4.6cm, scale=1.0]
  \draw[bond] (1.000,0.000) -- (1.500,-0.866);
  \draw[bond] (1.000,0.000) -- (2.000,0.000);
  \draw[bond] (1.000,0.000) -- (0.500,-0.866);
  \draw[bond] (2.000,0.000) -- (2.500,-0.866);
  \draw[bond] (2.000,0.000) -- (3.000,0.000);
  \draw[bond] (2.000,0.000) -- (1.500,-0.866);
  \draw[bond] (3.000,0.000) -- (3.500,-0.866);
  \draw[bond] (3.000,0.000) -- (2.500,-0.866);
  \draw[bond] (0.500,-0.866) -- (1.000,-1.732);
  \draw[bond] (0.500,-0.866) -- (1.500,-0.866);
  \draw[bond] (0.500,-0.866) -- (0.000,-1.732);
  \draw[bond] (1.500,-0.866) -- (2.000,-1.732);
  \draw[bond] (1.500,-0.866) -- (2.500,-0.866);
  \draw[bond] (1.500,-0.866) -- (1.000,-1.732);
  \draw[bond] (2.500,-0.866) -- (3.000,-1.732);
  \draw[bond] (2.500,-0.866) -- (3.500,-0.866);
  \draw[bond] (2.500,-0.866) -- (2.000,-1.732);
  \draw[bond] (3.500,-0.866) -- (4.000,-1.732);
  \draw[bond] (3.500,-0.866) -- (3.000,-1.732);
  \draw[bond] (0.000,-1.732) -- (0.500,-2.598);
  \draw[bond] (0.000,-1.732) -- (1.000,-1.732);
  \draw[bond] (1.000,-1.732) -- (1.500,-2.598);
  \draw[bond] (1.000,-1.732) -- (2.000,-1.732);
  \draw[bond] (1.000,-1.732) -- (0.500,-2.598);
  \draw[bond] (2.000,-1.732) -- (2.500,-2.598);
  \draw[bond] (2.000,-1.732) -- (3.000,-1.732);
  \draw[bond] (2.000,-1.732) -- (1.500,-2.598);
  \draw[bond] (3.000,-1.732) -- (3.500,-2.598);
  \draw[bond] (3.000,-1.732) -- (4.000,-1.732);
  \draw[bond] (3.000,-1.732) -- (2.500,-2.598);
  \draw[bond] (4.000,-1.732) -- (3.500,-2.598);
  \draw[bond] (0.500,-2.598) -- (1.000,-3.464);
  \draw[bond] (0.500,-2.598) -- (1.500,-2.598);
  \draw[bond] (1.500,-2.598) -- (2.000,-3.464);
  \draw[bond] (1.500,-2.598) -- (2.500,-2.598);
  \draw[bond] (1.500,-2.598) -- (1.000,-3.464);
  \draw[bond] (2.500,-2.598) -- (3.000,-3.464);
  \draw[bond] (2.500,-2.598) -- (3.500,-2.598);
  \draw[bond] (2.500,-2.598) -- (2.000,-3.464);
  \draw[bond] (3.500,-2.598) -- (3.000,-3.464);
  \draw[bond] (1.000,-3.464) -- (2.000,-3.464);
  \draw[bond] (2.000,-3.464) -- (3.000,-3.464);
  \node[lsite] at (1.000,0.000) {0};
  \node[lsite] at (2.000,0.000) {1};
  \node[lsite] at (3.000,0.000) {2};
  \node[lsite] at (0.500,-0.866) {3};
  \node[lsite] at (1.500,-0.866) {4};
  \node[lsite] at (2.500,-0.866) {5};
  \node[lsite] at (3.500,-0.866) {6};
  \node[lsite] at (0.000,-1.732) {7};
  \node[lsite] at (1.000,-1.732) {8};
  \node[center] at (2.000,-1.732) {9};
  \node[lsite] at (3.000,-1.732) {10};
  \node[lsite] at (4.000,-1.732) {11};
  \node[lsite] at (0.500,-2.598) {12};
  \node[lsite] at (1.500,-2.598) {13};
  \node[lsite] at (2.500,-2.598) {14};
  \node[lsite] at (3.500,-2.598) {15};
  \node[lsite] at (1.000,-3.464) {16};
  \node[lsite] at (2.000,-3.464) {17};
  \node[lsite] at (3.000,-3.464) {18};
\end{scope}
 \node at (1.15,-4.05) {$N=7$, 12 bonds};
 \node at (6.6,-4.05) {$N=19$, 42 bonds};
\end{tikzpicture}}
\caption{The lattices, with sites numbered in the order of the MPS tensors. (a) The nearest-neighbor chain, drawn for $N=8$: hopping $t$ and interaction $V$ join neighbors. (b) The long-range chain, drawn for $N=6$: the density coupling $V_{ij}$ also joins all sites with $j-i\geq2$ (gray arcs), and the second variant adds the distant hopping $t_{0,N-1}$ (dashed). (c) The two smaller triangular patches, numbered row by row. Every edge is one lattice bond of the $t$-$V$ and Hubbard models. Orange sites are the central sites $j_0=\lfloor N/2\rfloor$, where the real-time runs start.}
\label{fig:lattices}
\end{figure}
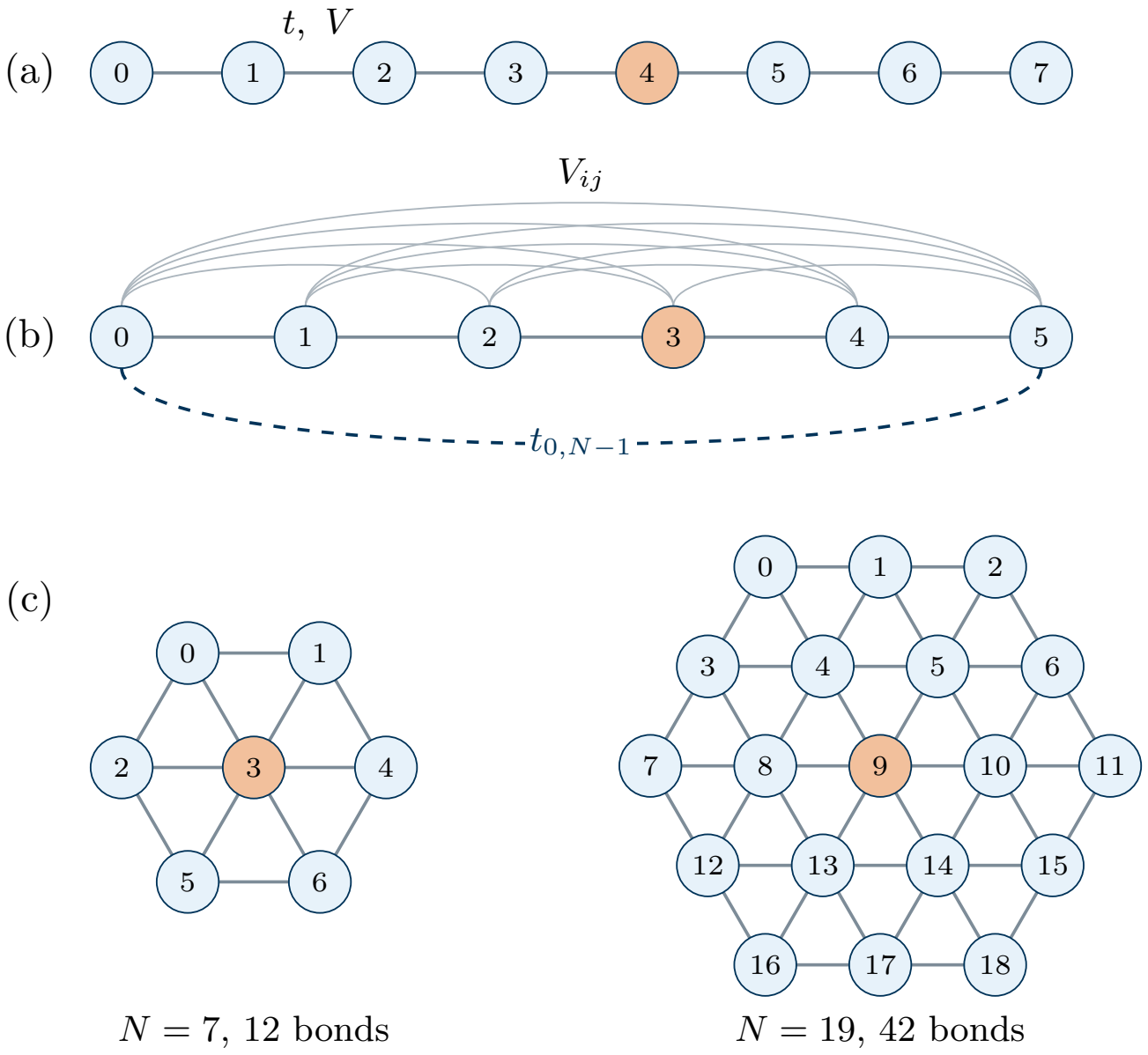

We study four models (\cref{fig:lattices}), three of spinless fermions and one with spin:
\begin{enumerate}[label=(\roman*),leftmargin=*,itemsep=1pt,topsep=3pt]
\item the \emph{nearest-neighbor chain}, with hopping $t$ and interaction $V$ between neighbors, equivalent to the spin-$1/2$ XXZ chain;
\item the \emph{long-range chain}, which adds a density coupling $V_{ij}\propto1/(j-i)^2$ for $j-i\geq2$ and, in a second variant, also an end-to-end \emph{distant hopping} $t_{0,N-1}$;
\item the spinless \emph{$t$-$V$ model} on hexagonal patches of the triangular lattice, with hopping and interaction on the lattice bonds (not in Ref.~\cite{rudolph2026thermalstatesimulationpauli});
\item the spinful \emph{Hubbard model}~\cite{Hubbard_1963} on the same patches.
\end{enumerate}
Each site holds one fermionic mode in the spinless models and two in the Hubbard model. \Cref{sec:what-compared} gives the parameters.
All models combine hopping and centered density couplings,
\begin{equation}
H = -\sum_{i<j} t_{ij} \big(c_i^\dagger c_j+c_j^\dagger c_i\big) + \sum_{i<j} V_{ij} \big(n_i-\half\big)\big(n_j-\half\big),
 \label{eq:graded-long-range-H}
\end{equation}
where $t_{ij}$ is the hopping amplitude and $V_{ij}$ the density coupling between modes $i$ and $j$, and $n_i=c_i^\dagger c_i$.
By \cref{eq:c-from-majorana}, each pair $(i,j)$ yields three Hermitian strings (\cref{app:majorana-details}),
\begin{equation}
-\frac{t_{ij}}2 M_{\{2i,2j+1\}}
+\frac{t_{ij}}2 M_{\{2i+1,2j\}}
-\frac{V_{ij}}4 M_{\{2i,2i+1,2j,2j+1\}},
\label{eq:pair-strings}
\end{equation}
so $H=\sum_m h_m M_m$, where the real coefficients $h_m$ are those of \cref{eq:pair-strings} summed over all pairs.
In the long-range chain, the distant hopping is the only term that crosses intermediate modes with a non-trivial sign, because density terms carry two Majoranas at each end and their parity strings cancel.

The hexagonal patches of Rudolph et al.~\cite{rudolph2026thermalstatesimulationpauli} have $N=3r(r+1)+1$ sites ($N=7,19,37$ for $r=1,2,3$) and are ordered row by row (\cref{fig:lattices}c).
The $t$-$V$ model uses \cref{eq:graded-long-range-H} on the bonds $\langle i,j\rangle$, and the Hubbard model reads
\begin{equation}
\begin{aligned}
H_{\mathrm{Hubbard}}={}&-t\sum_{\langle i,j\rangle} \sum_{\sigma=\uparrow,\downarrow}
\left(c_{i\sigma}^\dagger c_{j\sigma}+c_{j\sigma}^\dagger c_{i\sigma}\right)\\
& + U \sum_{j=0}^{N-1}\left(n_{j\uparrow}-\half\right)\left(n_{j\downarrow}-\half\right).
\end{aligned}
\label{eq:triangular-hubbard}
\end{equation}
Centering sets $\mu=U/2$, near half filling on this non-bipartite lattice.
Site $j$ holds modes $2j$ ($\uparrow$) and $2j+1$ ($\downarrow$) (\cref{eq:spinful-hopping,eq:onsite-majorana}).

\subsection{Majorana propagation with a dictionary}
\label{sec:dictionary}

The baseline stores the retained coefficients of $O=\sum_m c_m M_m$ in a mask-keyed dictionary.
Each gate exponentiates one Hamiltonian string $M_g$ (written $M$ in the following) with angle $\theta=h_g\Delta\tau$ or $h_g\Delta t$, halved for half-steps.
Because of $M^2=I$, the action of a time-step gate on another Majorana string $M_{m'}$ reads
\begin{equation}
e^{-\theta M}M_{m'}=\cosh\theta\,M_{m'}-\sinh\theta\,MM_{m'}
\label{eq:dict-imag}
\end{equation}
in imaginary time, and
\begin{equation}
\begin{gathered}
e^{\ii\theta M}M_{m'}e^{-\ii\theta M}=\\
\begin{cases}
M_{m'}, & [M,M_{m'}]=0,\\
\cos(2\theta)\,M_{m'}+\ii\sin(2\theta)\,M M_{m'}, & \{M,M_{m'}\}=0,
\end{cases}
\end{gathered}
\label{eq:dict-real}
\end{equation}
in real time, where $MM_{m'}$ is a single string up to a phase (\cref{eq:mask-sign}).
Each gate thus maps one string to at most two.
After each gate, the smallest coefficients are dropped while
\begin{equation}
\sum_{m\ \mathrm{removed}}|c_m|^2\leq\epsilon^2,
\label{eq:dict-pruning}
\end{equation}
matching the MPS singular-value rule (\cref{sec:truncation}).
As in Ref.~\cite{rudolph2026thermalstatesimulationpauli}, we do not apply weight truncation~\cite{miller2025simulationfermioniccircuitsusing}, because high-weight strings dominate at these temperatures (\cref{sec:lr-storage}).
Each dictionary gate visits every stored string.

\section{Operator MPS}
\label{sec:operator-mps}

We compress an operator's Majorana-string coefficients as an MPS and evolve them gate by gate, from the identity $I$ in imaginary time or from an initial operator $O(0)$ in real time (\cref{sec:evolution}).
This section defines the operator space, the coefficient tensor, its evolution, and the observables read from it.
\Cref{sec:block-sparse} gives the algorithm: parity blocks and a virtual bond charge for non-local fermionic signs, the gate update, truncation, and readout.

\subsection{The coefficient tensor and its MPS}
\label{sec:coefficient-tensor}

\begin{figure}[htbp]
\centering
\begin{tikzpicture}[tn,
  bit/.style={draw=MediumGray,minimum width=0.6cm,minimum height=0.44cm,inner sep=0pt,font=\scriptsize},
  on/.style={bit,fill=Pantone158!25}]
 \foreach \a/\b in {0/0,1/0,2/0,3/1,4/1,5/1,6/1,7/0} {
   \pgfmathsetmacro{\x}{1.85*floor(\a/2)+0.32*(2*mod(\a,2)-1)}
   \ifnum\b=1 \node[on] at (\x,2.35) {$1$};\else \node[bit] at (\x,2.35) {$0$};\fi
   \node[font=\scriptsize] at (\x,2.82) {$\g_{\a}$};}
 \node[note,anchor=east] at (-0.72,2.35) {$m=120$};
 \foreach \k/\s/\op in {0/0/{\id},1/2/{\g_3},2/3/{\g_4\g_5},3/1/{\g_6}} {
   \node[tens] (A\k) at (1.85*\k,0) {$A^{[\k]}$};
   \draw[leg] (A\k.north) -- (1.85*\k,0.9) node[above,font=\scriptsize,inner sep=1pt] {$s_{\k}=\s$};
   \node[note] at (1.85*\k,1.72) {$\op$};}
 \draw[leg] (-0.85,0) -- (A0.west);
 \draw[leg] (A0.east) -- (A1.west); \draw[leg] (A1.east) -- (A2.west); \draw[leg] (A2.east) -- (A3.west);
 \draw[leg] (A3.east) -- (6.4,0);
 \node[note] at (2.78,-0.78) {$C_{0231}=c^{\raw}_{120}$, the coefficient of $R_{120}=\g_3\,\g_4\g_5\,\g_6$};
\end{tikzpicture}
\caption{Reading one coefficient of the operator MPS. Every tensor $A^{[k]}$ has one physical leg with four values. Tensor $k$ reads bits $2k$ and $2k+1$ of the mask as its label $s_k=b_{2k}+2b_{2k+1}$, which selects the local operator written above it. Fixing the label on every leg selects one entry of the coefficient tensor, the coefficient of the whole string. The horizontal bonds are contracted to obtain that coefficient.}
\label{fig:mask-labels}
\end{figure}
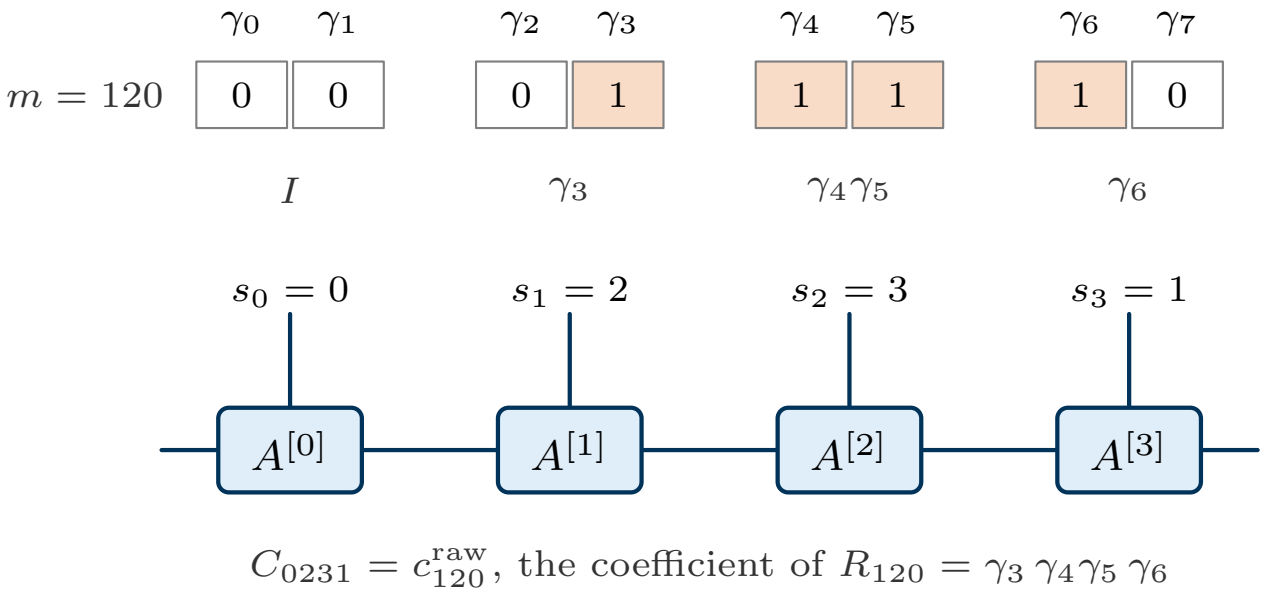

The $L$ fermionic modes span the Fock space $\mathcal F$, with occupation basis $\ket{n_0\cdots n_{L-1}}$, $n_j\in\{0,1\}$, and dimension $2^L$.
Operators on $\mathcal F$ form a $4^L$-dimensional space with the Hilbert--Schmidt inner product $\langle A,B\rangle=2^{-L}\operatorname{Tr}(A^\dagger B)$.
The raw strings are orthonormal in it, $\operatorname{Tr}(R_m^\dagger R_{m'})=2^L\delta_{mm'}$, so every operator expands as
\begin{equation}
O=\sum_{m=0}^{4^L-1}c^{\raw}_m R_m,
\qquad
c^{\raw}_m=\langle R_m,O\rangle .
\label{eq:raw-expansion}
\end{equation}
Mode $j$ carries $\gamma_{2j}$ and $\gamma_{2j+1}$, giving the four local strings
\begin{equation}
\bigl\{R_0^{(j)},\dots,R_3^{(j)}\bigr\}
=\left\{\id,\gamma_{2j},\gamma_{2j+1},\gamma_{2j}\gamma_{2j+1}\right\},
\label{eq:local-raw-basis}
\end{equation}
labeled by the two bits of $m$ that belong to mode $j$, $s_j=b_{2j}+2b_{2j+1}$.
Because ascending Majorana order is also mode order, each raw string is a product of local strings with no extra sign,
\begin{equation}
R_m=R^{(0)}_{s_0}R^{(1)}_{s_1}\cdots R^{(L-1)}_{s_{L-1}},
\qquad
m=\sum_{k=0}^{L-1}s_k4^k .
\label{eq:string-factorization}
\end{equation}
The \emph{coefficient tensor} $C$ collects the coefficients of \cref{eq:raw-expansion} by these labels,
\begin{equation}
C_{s_0\dots s_{L-1}}=c^{\raw}_m ,
\label{eq:coefficient-tensor}
\end{equation}
so that
\begin{equation}
O
=\sum_{s_0,\dots,s_{L-1}=0}^{3}
C_{s_0\dots s_{L-1}}\,
R_{s_0}^{(0)} R_{s_1}^{(1)} \cdots R_{s_{L-1}}^{(L-1)}
\label{eq:operator-expansion-raw}
\end{equation}
(\cref{fig:mask-labels}).
For example, the string $R_{120}=\g_3\g_4\g_5\g_6$ of \cref{fig:mask-labels} has $m=120=01111000_2$ (bit 0 on the right), so $(s_0,s_1,s_2,s_3)=(0,2,3,1)$.
Thus $C$ lies in $(\mathbb{C}^4)^{\otimes L}$, with one four-dimensional physical leg per mode, and $O\mapsto C$ is the vectorization of $O$ in the raw-string basis~\cite{zwolak2004mixedstatedynamicsonedimensionalquantum}.
This map is linear and, by orthonormality, preserves the norm,
\begin{equation}
\|O\|_{\mathrm{op}}^2
:=2^{-L}\operatorname{Tr}(O^\dagger O)
=\sum_m|c_m^{\raw}|^2=\|C\|_F^2 .
\label{eq:operator-coefficient-norm}
\end{equation}
The legs only label coefficients, so $(\mathbb{C}^4)^{\otimes L}$ is not a space of fermionic states; the anticommutation of Majoranas enters when gates multiply strings (\cref{sec:block-sparse}).

The dictionary (\cref{sec:dictionary}) and all readouts use the Hermitian strings instead. By \cref{eq:alpha-def}, $O=\sum_m c_mM_m$ with
\begin{equation}
c_m = \phi(m)\, c_m^{\raw}
\label{eq:extract-phase}
\end{equation}
Since $|\phi(m)|=1$, $L^2$ coefficient errors equal Hilbert--Schmidt operator errors in both methods.

We compress $C$ as an MPS~\cite{schollwoeck2011densitymatrixrenormalizationgroupage},
\begin{equation}
C_{s_0\dots s_{L-1}}
=\sum_{\alpha_1,\dots,\alpha_{L-1}}
A^{[0]}_{1,s_0,\alpha_1}
A^{[1]}_{\alpha_1,s_1,\alpha_2}
\cdots
A^{[L-1]}_{\alpha_{L-1},s_{L-1},1},
\label{eq:mps-general}
\end{equation}
where $A^{[k]}$ has shape $(\chi_k,4,\chi_{k+1})$ with bond dimension $\chi_k$ across cut $k$.
Cut singular values are operator Schmidt values~\cite{zwolak2004mixedstatedynamicsonedimensionalquantum,verstraete2004matrixproductdensityoperators,prosen2007operatorspaceentanglemententropy,dubail2017entanglementscalingoperatorsconformal}.
Hexagons use row-by-row order (\cref{fig:lattices,fig:triangular-chain}), where inter-row bonds span 3--5 sites on 19 sites (doubled in the spinful model, \cref{sec:truncation}), with non-local signs evaluated at endpoints (\cref{sec:gates-long}).

\subsection{Evolution, gates, and schedule}
\label{sec:evolution}

Thermal evolution builds $e^{-\beta H}$ by multiplying the identity from the left, and real-time Heisenberg evolution multiplies from both sides, $O(t)=e^{\ii Ht}O(0)e^{-\ii Ht}$.
Both act linearly on $C$: multiplying by a raw string from either side maps each raw string to another one up to a sign (\cref{eq:mask-sign}), so it permutes the entries of $C$ with signs (\cref{app:operator-details}).
Both initial operators have bond dimension one. In imaginary time we start from $I$ ($s_j=0$ everywhere); in real time the initial density fluctuation is $O(0)=2n_{j_0}-I=\ii\,\g_{2j_0}\g_{2j_0+1}$ on the central site $j_0=\lfloor N/2\rfloor$ (spin-up for the Hubbard model, \cref{fig:lattices}).
We apply the Trotter gates for the terms in \cref{eq:pair-strings} directly to the coefficient MPS, without constructing a Hamiltonian matrix product operator (MPO).
Each gate exponentiates one Hermitian string $M$ exactly (\cref{eq:alpha-def,eq:corrected-thermal-gate}).
Write $\theta=h_m\Delta\tau$ in imaginary time or $h_m\Delta t$ in real time. Since $M^2=I$, each exponential contributes an identity term and a term proportional to $M$. The thermal gate acts only on the left; real-time conjugation has two choices on each side of $O$, giving four terms:
\begin{align}
 e^{-\theta M}O&=\cosh\theta\,O-\sinh\theta\,MO,
 \label{eq:thermal-branches}\\
 e^{\ii\theta M}Oe^{-\ii\theta M}
 &=\cos^2\theta\,O+\sin^2\theta\,MOM\nonumber\\
 &\quad+\tfrac{\ii}{2}\sin2\theta\,(MO-OM).
 \label{eq:real-branches}
\end{align}
For a single dictionary string $M_{m'}$, commuting or anticommuting it past $M$ combines these four terms into at most two (\cref{eq:dict-real}). A general MPS can contain strings of both kinds.
Approximations enter only via Trotter splitting and singular value decomposition (SVD) compression (\cref{sec:truncation}).

We use the symmetric second-order Trotter step~\cite{Trotter_1959,Suzuki_1976,Strang_1968} $S_2(h)=e^{-\frac h2H_A}e^{-hH_B}e^{-\frac h2H_A}$ for step $h$ and two groups of terms $H_A$ and $H_B$, replaying the term list in reverse in the second half. The splitting error is $\mathcal{O}(h^3)$ per step and $\mathcal{O}(h^2)$ over a fixed evolution time~\cite{childs2021theorytrottererror}.
Only the comparison with Rudolph et al.'s code uses first-order $S_1(h)=e^{-hH_B}e^{-hH_A}$ (\cref{sec:fig5}).
Because truncation breaks commutativity, within-group order is fixed (\cref{app:hexagon-schedule-text}).

\subsection{Observables}
\label{sec:observables}

Thermally, $Z=2^Lc_0$ gives $\langle M_m\rangle_\beta=c_m/c_0$, so energy needs only $c_0$ and the coefficients of the Hamiltonian strings (\cref{app:thermal-observables}).
In real time, unnormalized readouts give the autocorrelation of an initial Hermitian string $M_{m_0}$ with unit coefficient,
\begin{equation}
2^{-L}\operatorname{Tr}[O(0)O(T)]=c_{m_0}(T),
\label{eq:autocorrelation}
\end{equation}
and the site density spread via $M_{\{2j,2j+1\}}$.
\Cref{sec:truncation} reads these coefficients from the MPS.

\section{The block-sparse MPS and the virtual charge}
\label{sec:block-sparse}

\subsection{Fermionic tensor networks and virtual charge}
\label{sec:fermionic-tn}

The operator space of \cref{sec:coefficient-tensor} is built from Majorana products on the Fock space, so the method needs no mapping to qubits: every sign comes from reordering Majoranas (\cref{eq:mask-sign}).
For a string whose Majoranas sit on distant modes, this sign depends on the operator between them (\cref{app:distant-sign}).
The Jordan--Wigner transformation~\cite{Jordan_1928} shows the same sign in a qubit picture. It identifies $\mathcal F$ with $L$ qubits, $\ket{n_0\cdots n_{L-1}}\mapsto\ket{n_0}\otimes\cdots\otimes\ket{n_{L-1}}$, and writes each fermionic operator as a prefix parity string times an operator $a_j=(X_j+\ii Y_j)/2$ that lowers qubit $j$ alone,
\begin{equation}
  c_j = \Bigl(\prod_{k<j} (-1)^{n_k}\Bigr)a_j,
  \qquad
  \cdag_j = \Bigl(\prod_{k<j} (-1)^{n_k}\Bigr)a_j^\dagger,
  \label{eq:jw}
\end{equation}
with $n_k=\cdag_kc_k$ and Pauli operators $X_j$, $Y_j$ on qubit $j$ (\cref{eq:jw-majorana}).
We use this qubit picture only to explain the sign and to build the dense reference evolutions (\cref{app:implementation}).
A $\mathbb{Z}_2$ parity block-sparse MPS recovers these signs from the bond charges at the endpoints. A nearest-neighbor gate spans only the bond joining its two sites, so only that bond needs compression.
Fermionic tensor networks~\cite{corboz2009fermionicmultiscaleentanglementrenormalization,bultinck2017fermionicmatrixproductstates,gao2025fermionictensornetworkcontraction} assign each index a parity $|i|\in\{0,1\}$, restrict to even tensors,
\begin{equation}
T_{i_1i_2\cdots i_n}=0\quad\text{unless}\quad |i_1|\oplus|i_2|\oplus\cdots\oplus|i_n|=0,
\label{eq:even-tensor}
\end{equation}
and attach $(-1)^{|i_a||i_b|}$ to leg exchanges.
On an MPS with parity-even tensors and graded bonds~\cite{bultinck2017fermionicmatrixproductstates}, each site links left charge $q_L$, local parity $p_k$, and right charge $q_R$ via $q_L\oplus p_k\oplus q_R=0$.
Setting $q_0=0$ fixes bond $k$ to the prefix parity
\begin{equation}
q_k=p_0\oplus p_1\oplus\cdots\oplus p_{k-1},
\label{eq:prefix-parity}
\end{equation}
so $c_k$ gets $(-1)^{q_k}$ from the bond before site $k$ (\cref{fig:crossing-sign,eq:jw}).
Storing $q_k$ splits each site tensor into parity blocks:
\begin{equation}
\begin{gathered}
A^{[k]}_{(q_k,a),(p_k,u),(q_{k+1},b)}\ne0
 \quad\Longrightarrow\quad q_{k+1}=q_k\oplus p_k.
\end{gathered}
\label{eq:graded-block-rule}
\end{equation}
Sector indices $a,b$ have sizes $d_k(q_k),d_{k+1}(q_{k+1})$, giving block shape $(d_k(q_k),2,d_{k+1}(q_{k+1}))$.
Slot $u\in\{0,1\}$ indexes $(\id,\g_{2k}\g_{2k+1})$ ($p_k=0$) or $(\g_{2k},\g_{2k+1})$ ($p_k=1$) (\cref{eq:local-raw-basis}), with local parity
\begin{equation}
\begin{gathered}
p(s)=\operatorname{popcount}(s)\bmod 2,\\
p(0)=0,\quad p(1)=1,\quad p(2)=1,\quad p(3)=0.
\end{gathered}
\label{eq:local-operator-parity}
\end{equation}
Identity and local-density operators start on charge-zero paths, while one Majorana flips all downstream charges (\cref{app:block-details,fig:charge-blocks}).
Storing only the four allowed keys $(q_L,p,q_R)$ ($d/2$ labels per parity) uses
\begin{equation}
\sum_{q_L,p}d_k(q_L)\,\frac d2\,d_{k+1}(q_L\oplus p)=\frac d2\,\chi_k\chi_{k+1}
\label{eq:graded-storage}
\end{equation}
numbers, where $\chi_k=d_k(0)+d_k(1)$, half the dense count $d\chi_k\chi_{k+1}$ (dropping zero blocks for definite-parity operators).

\begin{figure*}[p]
\captionsetup[sub]{skip=3pt}
\tikzset{y=0.91cm}
\centering
\begin{subfigure}{\linewidth}\centering
\begin{tikzpicture}[tn]
 \node[liso] (a0) at (0,0) {$A^{[0]}$};
 \foreach \k in {1,...,4} {\node[tens] (a\k) at (1.85*\k,0) {$A^{[\k]}$};}
 \node[riso] (a5) at (9.25,0) {$A^{[5]}$};
 \foreach \k/\s/\p in {0/{$\id$}/0,1/{$\id$}/0,2/{$\g_4$}/1,3/{$\id$}/0,4/{$\g_8$}/1,5/{$\id$}/0} {\ifnum\k=0 \def\ps{plabr}\else\def\ps{plab}\fi\draw[leg] (a\k.south) -- ++(0,-0.3) node[midway,\ps] {$\p$} node[slab] {\s};}
 \tnbonds{a}{1/{$0$}/leg,2/{$0$}/leg,3/{$1$}/leg,4/{$1$}/leg,5/{$0$}/leg}
 \tnends{a0}{a5}
 \draw[move] (a0.north) to[bend left=40] node[above,font=\scriptsize] {$R_0$} (a1.north);
 \draw[move] (a5.north) to[bend right=40] node[above,font=\scriptsize] {$R'_5$} (a4.north);
 \draw[brc,decoration={mirror}] (1.85-0.48,-0.85) -- (7.4+0.48,-0.85)
   node[midway,below=4pt,note] {gate interval, tensors 1--4};
 \node[note,below=0.62cm] at (a0.south) {left-isometric};
 \node[note,below=0.62cm] at (a5.south) {right-isometric};
\end{tikzpicture}
\caption{The operator $O=\g_4\g_8$. Step (i): QR outside the interval makes tensors 0 and 5 isometric; their triangular factors $R_0$ and $R'_5$ move into the interval.}
\label{fig:story-a}
\end{subfigure}

\vspace{5pt}
\begin{subfigure}{\linewidth}\centering
\begin{tikzpicture}[tn]
 \node[liso] (b0) at (0,0) {$A^{[0]}$};
 \foreach \k in {1,...,4} {\node[tens] (b\k) at (1.85*\k,0) {$A^{[\k]}$};}
 \node[riso] (b5) at (9.25,0) {$A^{[5]}$};
 \tnbonds{b}{1/{$0$}/leg,2/{$0$}/leg,3/{$1$}/leg,4/{$1$}/leg,5/{$0$}/leg}
 \tnends{b0}{b5}
 \foreach \k/\s/\p in {0/{$\id$}/0,2/{$\g_4$}/1,3/{$\id$}/0,5/{$\id$}/0} {\ifnum\k=0 \def\ps{plabr}\else\def\ps{plab}\fi\draw[leg] (b\k.south) -- ++(0,-1.25) node[pos=0.97,\ps] {$\p$} node[slab] {\s};}
 \node[actop,minimum width=0.62cm] (g1) at ([yshift=-5.5mm]b1.south) {$\g_2$};
 \node[actop,minimum width=0.62cm] (g4) at ([yshift=-5.5mm]b4.south) {$\g_9$};
 \draw[leg] (b1.south) -- node[left,note] {in} (g1.north);
 \draw[leg] (b4.south) -- node[right,note] {in} (g4.north);
 \draw[leg] (g1.south) -- ++(0,-0.33) node[slab] {out};
 \draw[leg] (g4.south) -- ++(0,-0.33) node[slab] {out};
 \draw[glink] (g1.east) -- node[below=1pt,note,text=Pantone158,fill=white,inner sep=1.5pt] {$e^{-\theta M}$, \ $M=\ii\,\g_2\g_9=\ii R_m$, \ $\theta=0.1$} (g4.west);
\end{tikzpicture}
\caption{The gate acts on the physical legs of tensors 1 and 4: each leg enters one piece of the gate (in) and leaves it (out). The dashed line joins the two pieces of one gate.}
\label{fig:story-b}
\end{subfigure}

\vspace{5pt}
\begin{subfigure}{\linewidth}\centering
\begin{tikzpicture}[tn]
 \node[liso] (c0) at (0,0) {$A^{[0]}$};
 \node[mod] (c1) at (1.85,0) {$\tilde A^{[1]}$};
 \node[tens] (c2) at (3.7,0) {$A^{[2]}$};
 \node[tens] (c3) at (5.55,0) {$A^{[3]}$};
 \node[mod] (c4) at (7.4,0) {$\tilde A^{[4]}$};
 \node[riso] (c5) at (9.25,0) {$A^{[5]}$};
 \foreach \k/\s/\p in {0/{$\id$}/0,2/{$\g_4$}/1,3/{$\id$}/0,5/{$\id$}/0} {\ifnum\k=0 \def\ps{plabr}\else\def\ps{plab}\fi\draw[leg] (c\k.south) -- ++(0,-0.3) node[midway,\ps] {$\p$} node[slab] {\s};}
 \foreach \k/\s/\p in {1/{$\g_2$}/1,4/{$\g_8\g_9$}/0} {
   \draw[leg] (c\k.south) -- ++(0,-0.34) node[midway,plab] {$\p$} coordinate (leg\k);
   \node[right,font=\scriptsize] at (leg\k) {\s};}
 \draw[leg] (c0.east) -- (c1.west) node[midway,qlab] {$0$};
 \draw[leg] (c1.east) -- (c2.west) node[midway,qnew] {$1$};
 \draw[leg] (c2.east) -- (c3.west) node[midway,qnew] {$0$};
 \draw[leg] (c3.east) -- (c4.west) node[midway,qnew] {$0$};
 \draw[leg] (c4.east) -- (c5.west) node[midway,qlab] {$0$};
 \tnends{c0}{c5}
 \node[actop] (o9) at ([yshift=-5.6mm]leg4) {1.\ $\g_9$: \ $(-1)^{q_4}\cdot(-1)=+1$};
 \node[actop] (o2) at ([yshift=-5.6mm]leg1) {2.\ $\g_2$: \ $(-1)^{q_1}=+1$};
 \draw[move] (o9.north) -- (leg4);
 \draw[move] (o2.north) -- (leg1);
 \draw[brc] (3.7-0.48,0.46) -- (5.55+0.48,0.46)
   node[midway,above=4pt,note] {same arrays, keys $(q_L,p,q_R)\to(q_L{\oplus}1,p,q_R{\oplus}1)$};
\end{tikzpicture}
\caption{Step (ii): the branch $R_mO$, applying $\g_9$ first. The signs are those of \cref{eq:crossing-factors}, read from the charges before each action. Tensors 1 and 4 get new arrays; tensors 2 and 3 keep theirs and only the charges on bonds 2--4 change (orange).}
\label{fig:story-c}
\end{subfigure}

\vspace{5pt}
\begin{subfigure}{\linewidth}\centering
\begin{tikzpicture}[tn]
 \node[liso] (d0) at (0,0) {$A^{[0]}$};
 \foreach \k in {1,...,4} {\node[tens] (d\k) at (1.85*\k,0) {$A^{[\k]}$};}
 \node[riso] (d5) at (9.25,0) {$A^{[5]}$};
 \foreach \k/\s/\p in {0/{$\id$}/0,1/{$\id$}/0,2/{$\g_4$}/1,3/{$\id$}/0,4/{$\g_8$}/1,5/{$\id$}/0} {\ifnum\k=0 \def\ps{plabr}\else\def\ps{plab}\fi\draw[leg] (d\k.south) -- ++(0,-0.3) node[midway,\ps] {$\p$} node[slab] {\s};}
 \tnbonds{d}{1/{$0$}/leg,2/{$0$}/leg,3/{$1$}/leg,4/{$1$}/leg,5/{$0$}/leg}
 \node[liso] (e0) at (0,-1.65) {$A^{[0]}$};
 \node[mod] (e1) at (1.85,-1.65) {$\tilde A^{[1]}$};
 \node[tens] (e2) at (3.7,-1.65) {$A^{[2]}$};
 \node[tens] (e3) at (5.55,-1.65) {$A^{[3]}$};
 \node[mod] (e4) at (7.4,-1.65) {$\tilde A^{[4]}$};
 \node[riso] (e5) at (9.25,-1.65) {$A^{[5]}$};
 \foreach \k/\s/\p in {0/{$\id$}/0,1/{$\g_2$}/1,2/{$\g_4$}/1,3/{$\id$}/0,4/{$\g_8\g_9$}/0,5/{$\id$}/0} {\ifnum\k=0 \def\ps{plabr}\else\def\ps{plab}\fi\draw[leg] (e\k.south) -- ++(0,-0.3) node[midway,\ps] {$\p$} node[slab] {\s};}
 \tnbonds{e}{1/{$0$}/leg,2/{$1$}/leg,3/{$0$}/leg,4/{$0$}/leg,5/{$0$}/leg}
 \node[anchor=east,font=\small] at (-0.75,0) {$\cosh\theta\ \times$};
 \node[anchor=east,font=\small] at (-0.75,-1.65) {$-\ii\sinh\theta\ \times$};
 \node[font=\large] at (-1.7,-0.82) {$+$};
 \tnends{d0}{d5}
 \tnends{e0}{e5}
\end{tikzpicture}
\caption{The thermal gate $e^{-\theta M}O=\cosh\theta\,O-\sinh\theta\,MO$ with $M=\ii R_m$: two branches with the same tensors outside the interval.}
\label{fig:story-d}
\end{subfigure}

\vspace{5pt}
\begin{subfigure}{\linewidth}\centering
\begin{tikzpicture}[tn]
 \node[liso] (f0) at (0,0) {$A^{[0]}$};
 \node[riso] (f5) at (9.9,0) {$A^{[5]}$};
 \begin{scope}[shift={(2.0,0)}]
  \fill[Pantone283!45] (-0.7,-0.28) rectangle (0,0.28);
  \fill[Pantone158!35] (0,-0.28) rectangle (0.7,0.28);
  \node[font=\tiny] at (-0.35,0) {$w_1A$}; \node[font=\tiny] at (0.35,0) {$w_2\tilde A$};
  \draw[Pantone540,thick,rounded corners=2pt] (-0.7,-0.28) rectangle (0.7,0.28);
  \coordinate (f1w) at (-0.7,0); \coordinate (f1e) at (0.7,0); \coordinate (f1s) at (0,-0.28);
 \end{scope}
 \foreach \k/\xx in {2/3.95,3/5.9}{
 \begin{scope}[shift={(\xx,0)}]
  \fill[Pantone283!45] (-0.5,0) rectangle (0,0.4);
  \fill[Pantone158!35] (0,-0.4) rectangle (0.5,0);
  \node[font=\tiny] at (-0.25,0.2) {$A$}; \node[font=\tiny] at (0.25,-0.2) {$A$};
  \node[font=\tiny,MediumGray] at (0.25,0.2) {$0$}; \node[font=\tiny,MediumGray] at (-0.25,-0.2) {$0$};
  \draw[Pantone540,thick,rounded corners=2pt] (-0.5,-0.4) rectangle (0.5,0.4);
  \coordinate (f\k w) at (-0.5,0); \coordinate (f\k e) at (0.5,0); \coordinate (f\k s) at (0,-0.4);
 \end{scope}}
 \begin{scope}[shift={(7.85,0)}]
  \fill[Pantone283!45] (-0.42,0) rectangle (0.42,0.42);
  \fill[Pantone158!35] (-0.42,-0.42) rectangle (0.42,0);
  \node[font=\tiny] at (0,0.21) {$A$}; \node[font=\tiny] at (0,-0.21) {$\tilde A$};
  \draw[Pantone540,thick,rounded corners=2pt] (-0.42,-0.42) rectangle (0.42,0.42);
  \coordinate (f4w) at (-0.42,0); \coordinate (f4e) at (0.42,0); \coordinate (f4s) at (0,-0.42);
 \end{scope}
 \draw[leg] (f0.east) -- (f1w) node[midway,qlab] {$0$};
 \draw[dleg] (f1e) -- (f2w) node[midway,qlab] {$0,1$};
 \draw[dleg] (f2e) -- (f3w) node[midway,qlab] {$1,0$};
 \draw[dleg] (f3e) -- (f4w) node[midway,qlab] {$1,0$};
 \draw[leg] (f4e) -- (f5.west) node[midway,qlab] {$0$};
 \draw[leg] (f0.south) -- ++(0,-0.3) node[midway,plabr] {$0$};
 \draw[leg] (f5.south) -- ++(0,-0.3) node[midway,plab] {$0$};
 \foreach \n/\p in {f1s/{0,1},f2s/1,f3s/0,f4s/{1,0}} {\draw[leg] (\n) -- ++(0,-0.3) node[midway,plab] {$\p$};}
 \tnends{f0}{f5}
 \node[note,anchor=west] at (10.9,0) {bonds 2--4:\\$\chi=1+1$};
\end{tikzpicture}
\caption{Step (iii): the weighted sum is one MPS. Blue blocks come from $O$ and orange blocks from $R_mO$; a double line carries both, with the charges of $O$ and then of $R_mO$.}
\label{fig:story-e}
\end{subfigure}

\vspace{6pt}
\begin{subfigure}{\linewidth}\centering
\begin{tikzpicture}[tn]
 \node[liso] (g0) at (0,0) {$A^{[0]}$};
 \foreach \k in {1,2,3} {\node[liso] (g\k) at (1.85*\k,0) {$U^{[\k]}$};}
 \node[tens] (g4) at (7.4,0) {$C^{[4]}$};
 \node[riso] (g5) at (9.25,0) {$A^{[5]}$};
 \foreach \k/\p in {0/0,1/{0,1},2/1,3/0,4/{1,0},5/0} {\ifnum\k<4 \def\ps{plabr}\else\def\ps{plab}\fi\draw[leg] (g\k.south) -- ++(0,-0.3) node[midway,\ps] {$\p$};}
 \tnbonds{g}{1/{$0$}/leg,2/{$0,1$}/leg,3/{$1,0$}/leg,4/{$1,0$}/leg,5/{$0$}/leg}
 \tnends{g0}{g5}
 \draw[move] (7.4,1.0) -- node[above,note] {1.\ QR from tensor 4 down to 2 (right-isometric)} (3.0,1.0);
 \draw[move] (2.2,-0.75) -- node[below,note] {2.\ SVD by charge, one cutoff per cut} (8.2,-0.75);
\end{tikzpicture}
\caption{Step (iv): a QR sweep from right to left, then SVDs from left to right. Both act one charge at a time, and each cut pools the singular values of both charges. Every inner cut keeps $\cosh\theta=1.005$ (from $O$) and $\sinh\theta=0.100$ (from $R_mO$); the center ends on tensor 4.}
\label{fig:story-f}
\end{subfigure}
\caption{One long-range thermal gate on six tensors of a longer block-sparse MPS (dotted ends), following the steps of \cref{fig:workflow-tree}; \cref{sec:six-tensors} works through the same gate with numbers. Bond numbers are the prefix charges $q_k$ (\cref{eq:prefix-parity}), the number beside each physical leg is its parity $p_k$ (\cref{eq:local-operator-parity}; for summed branches, listed in the order of the bond labels), and labels under the legs are the local operators. Triangles are isometric tensors and point toward the orthogonality center; rounded boxes keep their arrays; sharp orange boxes with a tilde have new arrays; orange bond labels are charges that changed while the arrays did not.}
\label{fig:one-gate-story}
\end{figure*}

\begin{figure*}[t]
\captionsetup[sub]{skip=4pt}
\centering
\begin{subfigure}{\linewidth}\centering
\begin{tikzpicture}[tn,x=1cm,y=1cm]
 \foreach \r/\w/\lab/\one/\fourlab/\fourstyle/\sa/\sb/\sc/\sd/\qa/\qb/\qc/\note in {
   0/{$w_1$}/{$O$}/{$\g_2$}/{$\id$}/tens/qlab/qlab/qlab/qlab/1/0/0/{},
   1/{$w_2$}/{$R_mOR_m$}/{$\g_2$}/{$\id$}/tens/qlab/qlab/qlab/qlab/1/0/0/{$=O$},
   2/{$w_3$}/{$R_mO$}/{$\id$}/{$\g_9$}/mod/qnew/qnew/qnew/qlab/0/1/1/{$+\g_4\g_9$},
   3/{$w_4$}/{$OR_m$}/{$\id$}/{$\g_9$}/mod/qnew/qnew/qnew/qlab/0/1/1/{$-\g_4\g_9$}} {
   \pgfmathsetmacro{\y}{-1.55*\r}
   \node[anchor=east,font=\small] at (-0.95,\y) {\w\ $\times$};
   \node[font=\scriptsize,anchor=east,text=DarkGray] at (-2.0,\y) {\lab};
   \ifcase\r \def\branchcol{Pantone283!50}\or\def\branchcol{Pantone383!45}\or\def\branchcol{Pantone158!40}\or\def\branchcol{MediumGray!35}\fi
   \pgfmathtruncatemacro{\branch}{\r+1}
   \foreach \k in {1,4} {
     \node[tens,fill=\branchcol] (r\r k\k) at (1.6*\k,\y) {$A_{\branch}^{[\k]}$};}
   \node[tens] (r\r k2) at (3.2,\y) {$A^{[2]}$};
   \node[tens] (r\r k3) at (4.8,\y) {$A^{[3]}$};
   \node[liso] (r\r k0) at (0,\y) {$A^{[0]}$};
   \node[riso] (r\r k5) at (8.0,\y) {$A^{[5]}$};
   \draw[leg] (r\r k0.east) -- (r\r k1.west) node[midway,qlab] {$0$};
   \draw[leg] (r\r k1.east) -- (r\r k2.west) node[midway,\sa] {$\qa$};
   \draw[leg] (r\r k2.east) -- (r\r k3.west) node[midway,\sb] {$\qb$};
   \draw[leg] (r\r k3.east) -- (r\r k4.west) node[midway,\sc] {$\qc$};
   \draw[leg] (r\r k4.east) -- (r\r k5.west) node[midway,qlab] {$0$};
   \node[note,anchor=west] at (8.75,\y) {\note};
   \ifnum\r<2 \def\pone{1}\def\pfour{0}\else\def\pone{0}\def\pfour{1}\fi
   \foreach \k/\lbl/\p in {0/{$\id$}/0,1/{\one}/\pone,2/{$\g_4$}/1,3/{$\id$}/0,4/{\fourlab}/\pfour,5/{$\id$}/0} {\ifnum\k=0 \def\ps{plabr}\else\def\ps{plab}\fi\draw[leg] (r\r k\k.south) -- ++(0,-0.25) node[midway,\ps] {$\p$} node[slab] {\lbl};}
 }
 \node[note,anchor=west,align=left] at (10.0,-0.78) {left action ($R_mO$):\\ $\g_9$: $(-1)^{q_4}=+1$,\\ $\g_2$: $(-1)^{q_1}=+1$};
 \node[note,anchor=west,align=left] at (10.0,-3.88) {right action ($OR_m$):\\ $\g_2$: $(-1)^{Q\oplus q_2}=-1$, then $Q\to1$;\\ $\g_9$: $(-1)^{Q\oplus q_5}=+1$};
\end{tikzpicture}
\caption{Step (ii) in real time for $O=\g_2\g_4$ and the same gate string $R_m=\g_2\g_9$: four branches with the weights of \cref{eq:real-branches} for $M=\ii R_m$, $w_1=\cos^2\theta$, $w_2=-\sin^2\theta$, and $w_{3,4}=\mp\tfrac12\sin2\theta$. The endpoint tensors $A_b^{[k]}$ are labeled by branch $b=1,\ldots,4$ and use the colors in (b). The right action reads the charge to the right of the tensor, $Q\oplus q_{k+1}$, where $Q$ is the total operator parity carried by the MPS; acting with $\g_2$ first flips $Q$ before $\g_9$ is applied. $R_mO$ and $OR_m$ differ by this sign; $R_mOR_m=O$.}
\label{fig:rt-branches}
\end{subfigure}

\vspace{11pt}
\begin{subfigure}{\linewidth}\centering
\begin{tikzpicture}[tn,x=1cm,y=1cm]
 \node[liso] (h0) at (0,0) {$A^{[0]}$};
 \node[riso] (h5) at (10.0,0) {$A^{[5]}$};
 \foreach \k/\xx in {2/4.0,3/6.2}{
 \begin{scope}[shift={(\xx,0)}]
  \foreach \b/\c in {0/Pantone283!50,1/Pantone383!45,2/Pantone158!40,3/MediumGray!35}{
    \fill[\c] (-0.48+0.24*\b,0.24-0.24*\b) rectangle (-0.24+0.24*\b,0.48-0.24*\b);}
  \draw[Pantone540,thick,rounded corners=2pt] (-0.48,-0.48) rectangle (0.48,0.48);
  \coordinate (h\k w) at (-0.48,0); \coordinate (h\k e) at (0.48,0); \coordinate (h\k s) at (0,-0.48);
 \end{scope}}
 \begin{scope}[shift={(1.7,0)}]
  \foreach \b/\c in {0/Pantone283!50,1/Pantone383!45,2/Pantone158!40,3/MediumGray!35}{
    \fill[\c] (-0.48+0.24*\b,-0.15) rectangle (-0.24+0.24*\b,0.15);}
  \draw[Pantone540,thick,rounded corners=2pt] (-0.48,-0.15) rectangle (0.48,0.15);
  \coordinate (h1w) at (-0.48,0); \coordinate (h1e) at (0.48,0); \coordinate (h1s) at (0,-0.15);
 \end{scope}
 \begin{scope}[shift={(8.3,0)}]
  \foreach \b/\c in {0/Pantone283!50,1/Pantone383!45,2/Pantone158!40,3/MediumGray!35}{
    \fill[\c] (-0.15,0.24-0.24*\b) rectangle (0.15,0.48-0.24*\b);}
  \draw[Pantone540,thick,rounded corners=2pt] (-0.15,-0.48) rectangle (0.15,0.48);
  \coordinate (h4w) at (-0.15,0); \coordinate (h4e) at (0.15,0); \coordinate (h4s) at (0,-0.48);
 \end{scope}
 \draw[leg] (h0.east) -- (h1w) node[midway,qlab] {$0$};
 \draw[dleg] (h1e) -- (h2w) node[midway,qlab] {$1,1,0,0$};
 \draw[dleg] (h2e) -- (h3w) node[midway,qlab] {$0,0,1,1$};
 \draw[dleg] (h3e) -- (h4w) node[midway,qlab] {$0,0,1,1$};
 \draw[leg] (h4e) -- (h5.west) node[midway,qlab] {$0$};
 \draw[leg] (h0.south) -- ++(0,-0.3) node[midway,plabr] {$0$};
 \draw[leg] (h5.south) -- ++(0,-0.3) node[midway,plab] {$0$};
 \foreach \n/\p in {h1s/{1,1,0,0},h2s/1,h3s/0,h4s/{0,0,1,1}} {\draw[leg] (\n) -- ++(0,-0.3) node[midway,plab] {$\p$};}
 \foreach \b/\c/\lab in {0/Pantone283!50/{$O$},1/Pantone383!45/{$R_mOR_m$},2/Pantone158!40/{$R_mO$},3/MediumGray!35/{$OR_m$}}{
   \fill[\c] (11.0,0.65-0.38*\b) rectangle (11.3,0.85-0.38*\b);
   \node[anchor=west,font=\scriptsize] at (11.35,0.75-0.38*\b) {\lab};}
 \node[note,anchor=west,align=left] at (13.0,0.1) {bonds 2--4: $\chi=4$;\\after the SVD: $\chi=2$,\\ values $\cos2\theta$, $\sin2\theta$};
\end{tikzpicture}
\caption{Step (iii): the four branches in one direct sum, with the weights at tensor 1 and block-diagonal inner tensors; the bond labels list the charges of the branches in the order of the legend. $R_mO$ and $OR_m$ are the same string with opposite signs, so the compression of step (iv) keeps two values per cut, $\cos2\theta=0.980$ and $\sin2\theta=0.199$ for $\theta=0.1$: the gate gives $\cos2\theta\,O-\sin2\theta\,\g_4\g_9$.}
\label{fig:rt-sum}
\end{subfigure}
\caption{The steps of \cref{fig:one-gate-story} that change in real time, $e^{\ii\theta M}Oe^{-\ii\theta M}$; steps (i) and (iv) are as before. Conventions as in \cref{fig:one-gate-story}.}
\label{fig:one-gate-realtime}
\end{figure*}

\subsection{Long-range gate update}
\label{sec:gates-long}

Every gate follows \cref{fig:workflow-tree}: canonicalize outside its interval, apply endpoint-signed string actions, sum weighted branches, and compress spanned cuts (\cref{sec:truncation}),
\begin{equation}
\begin{gathered}
O\ \xrightarrow{\text{string actions}}\ \{O_b\}
\ \xrightarrow{\text{weighted addition}}\ \sum_b w_bO_b\\
\xrightarrow{\text{QR and sector SVDs}}\ \widetilde O'.
\end{gathered}
\label{eq:update-general}
\end{equation}
The branches are $O,R_mO$ in imaginary time and $O,R_mO,OR_m,R_mOR_m$ in real time (\cref{eq:thermal-branches,eq:real-branches}).
\Cref{fig:one-gate-story,fig:one-gate-realtime} illustrate one thermal and one real-time gate (\cref{sec:six-tensors}, string action in \cref{alg:string}).

For a Majorana acting on site $k$, the crossing sign is determined by the charges before the action:
\begin{equation}
 \text{left action: }(-1)^{q_k},\qquad
 \text{right action: }(-1)^{Q\oplus q_{k+1}}.
 \label{eq:crossing-factors}
\end{equation}
\begin{table*}[t]
\centering\small
\begin{tabular}{L{3.1cm}L{2.2cm}L{1.9cm}L{1.0cm}L{2.0cm}L{2.6cm}}
\toprule
Study & Evolved & Final time & Step & Cutoffs $\epsilon$ & Sizes\\
\midrule
Short range, imaginary & $I$ & $\beta=1.2$ & 0.04 & $1\text{e-}6,1\text{e-}8$ & dictionary $\le10$, MPS $\le20$\\
Short range, real & $2n_{j_0}-I$ & $T=1.2$ & 0.04 & $1\text{e-}6,1\text{e-}8$ & up to 100\\
Short range, long times & $2n_{j_0}-I$ & $T$ up to 20 & 0.04 & $1\text{e-}6$ & 10 to 100\\
Long range (both kinds) & $I$ or $2n_{j_0}-I$ & $\beta,T=0.12$ & 0.04 & $1\text{e-}6,1\text{e-}8$ & 3 to 20\\
Triangular, real & $2n_{j_0}-I$ & $T$ up to 2 & 0.02 & $1\text{e-}4$--$1\text{e-}6$ & 7 to 1027 sites (partial runs at 1027)\\
Triangular, thermal & $I$ & $\beta$ up to 2 & 0.02, 0.04 & $1\text{e-}4$--$1\text{e-}6$, fixed $\chi_{\max}$ & 7 to 1027 sites (partial runs at 1027)\\
\bottomrule
\end{tabular}
\caption{The main settings. Fixed-size studies at $N=6$ vary the step, cutoff,
maximum bond dimension, interaction, and final time around the first two rows. The thermal runs on
19 and 37 sites also use step 0.04 (for the first-order comparison) and their own truncation rules, explained in
\cref{sec:fig5}; the larger hexagons (\cref{sec:large-hexagons}) use a fixed bond $\chi=16$ to 256.}
\label{tab:settings}
\end{table*}

The final bond carries the total operator parity $Q$, so $Q\oplus q_{k+1}$ gives the parity to the right of site $k$.
It is well defined because $O(0)$ is one string and every Hamiltonian term is even.
Applying $R_m=\gamma_{a_1}\cdots\gamma_{a_r}$ nearest-to-$O$ first (descending on the left, ascending on the right) keeps \cref{eq:crossing-factors} valid throughout, with local signs from the multiplication table.
Each odd action shifts $(q_L,p,q_R)\to(q_L,p\oplus1,q_R\oplus1)$ (\cref{fig:majorana-action,eq:majorana-on-blocks}) and relabels downstream keys without multiplying inner blocks.
For an even string, relabelings cancel past the right endpoint, and odd actions at $i<j$ flip the bond charges $q_{i+1},\ldots,q_j$. In the product of local parity signs, each interior charge appears twice and cancels:
\begin{equation}
 \prod_{k=i}^{j-1}(-1)^{p_k}
 =\prod_{k=i}^{j-1}(-1)^{q_k\oplus q_{k+1}}
 =(-1)^{q_i\oplus q_j}.
 \label{eq:graded-telescoping}
\end{equation}

Using $M_m=R_m/\phi(m)$ (\cref{eq:raw-global-phase}) in \cref{eq:thermal-branches,eq:real-branches} gives thermal weights $(\cosh\theta,-\sinh\theta/\phi(m))$ on $(O,R_mO)$ and real-time weights
\begin{equation}
 \Bigl(\cos^2\theta,\ \frac{\sin^2\theta}{\phi(m)^2},\ \frac{\ii\sin2\theta}{2\phi(m)},\ -\frac{\ii\sin2\theta}{2\phi(m)}\Bigr)
 \label{eq:branch-weights}
\end{equation}
on $(O,R_mOR_m,R_mO,OR_m)$.
The gate has Schmidt rank at most four across each inner bond.

Single-tensor strings, such as on-site $d=16$ terms (\cref{sec:truncation}), add in place without bond growth.
Otherwise, the exact branch direct sum shares outer bonds and its inner tensors are block diagonal in branch space, with the weights on site $i$ only, so contraction creates no cross terms.
For two branches on $[i,j]$ (\cref{app:block-details,fig:direct-sum-sector}),
\begin{equation}
\begin{gathered}
A'^{[i]}=\begin{pmatrix}w_1A_1^{[i]} & w_2A_2^{[i]}\end{pmatrix},\;
A'^{[j]}=\begin{pmatrix}A_1^{[j]}\\A_2^{[j]}\end{pmatrix},\\
A'^{[k]}=\begin{pmatrix}A_1^{[k]}&0\\0&A_2^{[k]}\end{pmatrix}\ (i<k<j).
\end{gathered}
\label{eq:direct-sum}
\end{equation}
Long-range density endpoints ($\gamma_{2k}\gamma_{2k+1}$) are even, so only hopping reads $q_i,q_j$.
Equivalently, endpoint pieces joined by a branch index $\alpha$ of size $b\in\{2,4\}$ carried across inner tensors reproduce \cref{eq:direct-sum} at dimension $b\chi$ when $\alpha$ is grouped with the bond, since inner tensors act as the identity on $\alpha$ up to relabeled charges and signs.
Before truncation both views give the same operator, though this equivalence makes no claim about computational cost and another truncation order can differ.
Adjacent endpoints, including nearest-neighbor terms, have no inner tensors and reduce to one sector SVD.
Without truncation, this update and a separate dense two-site update (the two tensors merged before one SVD) both reproduced the same second-order Trotter product to within $3\text{e-}13$ in relative coefficient norm on chains of 4, 6, and 8 sites, in both thermal and real-time evolution.

\subsection{Truncation, readout, and code}
\label{sec:truncation}

Each gate enlarges the bonds across its span $[i,j]$.
Before compression, QR sweeps bring the MPS into mixed canonical form around $[i,j]$~\cite{schollwoeck2011densitymatrixrenormalizationgroupage}. At one cut, the sum of the discarded squared singular values is the squared Frobenius error that this truncation introduces in the full coefficient tensor (\cref{eq:local-equals-global,sec:errors}).
Tracking the orthogonality center restricts QR to sites between the center and $[i,j]$ (\cref{app:operator-details}), and adjacent sites compress across one cut as in time-evolving block decimation (TEBD)~\cite{vidal2003efficientsimulationonedimensionalquantum}.
We retain the largest singular values until the discarded squared norm is at most $\epsilon^2$, unless the bond cap intervenes:
\begin{equation}
 r_\epsilon=\min\left\{r:\sum_{a>r}\sigma_a^2\leq\epsilon^2\right\},
 \qquad r=\min(r_\epsilon,\chi_{\max}).
 \label{eq:cumulative-truncation}
\end{equation}
This matches \cref{eq:dict-pruning} in the singular-value basis, logging cap hits and discarded norm when $\chi_{\max}<r_\epsilon$.
Keeping the largest singular values is Frobenius-optimal at each cut~\cite{Eckart_1936} (\cref{eq:cut-svd}), but absolute $\epsilon$ is scale-sensitive.
Dissipation-assisted operator evolution (DAOE) instead damps high-weight strings to slow bond growth~\cite{rakovszky2020dissipationassistedoperatorevolutionmethod,kuo2023energydiffusionweaklyinteracting}.
Later gates act on truncated operators, imaginary-time gates can amplify earlier errors, and SVD guarantees neither Hermiticity nor positivity.

On $[i,j]$ in mixed canonical form, we stack site-$k$ blocks that share outgoing (rightward) or incoming (leftward) charge $q$ into one matrix $B_q$, so QR and SVD stay diagonal by charge sector (\cref{app:block-details}).
With outer isometries $E^{\mathrm L}$ and $E^{\mathrm R}$,
\begin{equation}
\begin{gathered}
C_{\mathrm{cut}}=E^{\mathrm L}\Bigl(\bigoplus_q B_q\Bigr)E^{\mathrm R},\\
(E^{\mathrm L})^\dagger E^{\mathrm L}=E^{\mathrm R}(E^{\mathrm R})^\dagger=I,
\end{gathered}
\end{equation}
the cut Schmidt values are the pooled singular values of $B_0$ and $B_1$, truncated jointly by
\begin{equation}
 \sum_{q=0}^1\sum_{\alpha\;\mathrm{discarded}}\sigma_{q,\alpha}^2
 \leq\epsilon^2,\qquad r_0+r_1\leq\chi_{\max}.
\end{equation}
When $\chi_{\max}$ binds, it overrides $\epsilon$ and diagnostics log the extra loss $\sqrt{\sum_{q,\alpha\;\mathrm{discarded}}\sigma_{q,\alpha}^2}$.
Per-cut squared losses do not generally sum to the squared final error (\cref{eq:sweep-step,app:block-details}).
After a right-to-left QR sweep, compressing cuts $i,\dots,j-1$ from left to right introduces a norm error of at most $(j-i)\epsilon$ per gate if the bond cap does not override the cutoff (\cref{app:interval-sweep}).

The coefficient of a requested mask $m$ is contracted in $\mathcal{O}(L\chi^2)$ time (\cref{fig:mask-labels}),
\begin{equation}
\begin{gathered}
v^{[0]}=(1),\;
v^{[k+1]}_{\alpha'}=\sum_{\alpha}v^{[k]}_{\alpha}A^{[k]}_{\alpha,s_k,\alpha'},\\
c_m=\phi(m)v^{[L]}_1,
\end{gathered}
\label{eq:selected-readout}
\end{equation}
with the phase of \cref{eq:extract-phase}. In the block-sparse MPS the mask also fixes the charge on every bond, so each step uses one block (\cref{app:block-details}).

Spinful site $j$ hosts $\g_{4j},\dots,\g_{4j+3}$ (\cref{sec:models}), represented as one mode ($d=4$) or one site ($d=16$) per tensor (\cref{app:spinful}). With $d=16$, the two modes of a site share one leg, the labels $s_k$ become base-16 digits, and the inter-row gates keep the span of the spinless order.
The code uses Python, NumPy~\cite{Harris_2020}, and SciPy~\cite{Virtanen_2020}, with operation costs listed in \cref{app:implementation,tab:costs}.

\section{Benchmark setup and metrics}
\label{sec:benchmark-setup}

\subsection{Parameters and compared methods}
\label{sec:what-compared}

The nearest-neighbor chain uses $t=1$ and $V=0.7$, equivalent to the XXZ chain with $\Delta=V/(2t)=0.35$.
The long-range chain adds $V_{ij}=0.5/(j-i)^2$ for $j-i\geq2$ and, in its second variant, $t_{0,N-1}=0.3$.
On the hexagons, the $t$-$V$ model uses $t=1$ and $V=2$, and the Hubbard model $t=1$ and $U=8$.
We compare the block-sparse operator MPS (\cref{sec:block-sparse}) with the explicit dictionary (\cref{sec:dictionary}) across all models, including the nearest-neighbor chain, using plain Python or Numba kernels (\cref{sec:errors}).
On chains, both apply identical gates in the second-order schedule (\cref{sec:evolution}), so without truncation they give the same Trotter product and any difference comes solely from truncation.
On thermal hexagons (\cref{sec:fig5}), the dictionary applies each gate symmetrically to its thermal operator $\rho\approx e^{-\beta H}$, as $e^{-\theta M/2}\rho\,e^{-\theta M/2}$, and for the comparison with Rudolph et al.\ we run the library they used, \texttt{MajoranaPropagation.jl}~\cite{majoranapropagation_jl}, with their first-order gate set (\cref{app:replica}).
Imaginary time evolves $I$ to $e^{-\beta H}$, while real time evolves $O(0)=2n_{j_0}-I$ on the central site $j_0=\lfloor N/2\rfloor$ (spin-up when spinful).
Both use a cumulative cutoff $\epsilon$ per compression, with an unrestricted MPS cap $\chi_{\max}=4^{\lfloor N/2\rfloor}$ unless noted, alongside matched-accuracy, storage, or runtime checks (\cref{tab:settings,sec:errors}).

\subsection{References, timing, storage, and errors}
\label{sec:errors}

We separate \emph{exact evolution} ($c_\star$) from the \emph{untruncated Trotter product} ($c_T$, same gates without truncation).
For a truncated method $\widetilde c$,
\begin{equation}
\begin{gathered}
e_{\mathrm{exact}}=\|\widetilde c-c_\star\|_2/\|c_\star\|_2,\\
e_{\mathrm{compression}}=\|\widetilde c-c_T\|_2/\|c_T\|_2,\\
e_{\mathrm{Trotter}}=\|c_T-c_\star\|_2/\|c_\star\|_2,
\end{gathered}
\label{eq:errors}
\end{equation}
giving relative Hilbert--Schmidt errors (\cref{eq:operator-coefficient-norm}).
MPS-versus-dictionary distance measures agreement, not accuracy.
Dense full-operator references reach $N=10$ (nearest-neighbor) and $N=6$ (long-range).
Particle-number sectors extend single-observable references to $N=12,14$ on chains and 7 sites on hexagons, while larger systems compare methods directly or against NLCE (\cref{sec:fig5}).
Where full vectors are too large, we use one uniform sample of 1000 non-identity even strings (all if fewer, as odd entries stay zero), scaled to unit reference norm ($c_m$ in real time, $c_m/c_0$ in imaginary time).
At large $N$ and short times, uniform samples mostly probe tiny light-cone tails (\cref{sec:sr-plateau}), where dropping cutoff-sized tails can yield relative errors near 1 (\cref{sec:lr-real}).

Chain sweeps run three fresh processes per size on one BLAS thread against our plain-Python dictionary, with a 600\,s cap, reporting the median and the min--max band of the time spent on evolution, readout, and storage accounting.
On the nearest-neighbor chain, dictionary times come from an earlier session on the same laptop with older Python, NumPy, and SciPy versions.
Four of its runs repeated now took 1.1--1.6$\times$ as long, so the MPS speedups are, if anything, underestimates.
Triangular studies (\cref{sec:fig5,sec:large-hexagons}) and five-hour cluster runs (\cref{sec:sr-plateau}) instead time the compiled Numba dictionary on shared CoolMUC-4 nodes, one job per run at the stated thread count.
Those timings measure reach rather than controlled speed and are never mixed with single-threaded runs.
Chain figures report the final stored-operator size in bytes, including dictionary keys and the hash table. For the comparison with Rudolph et al., we match coefficient storage: one retained dictionary coefficient counts as one MPS entry. This does not match total bytes or peak process memory.
Figures use squares for the MPS and circles for the dictionary.

Because $\epsilon$ is local, equal values need not match globally across bases or compression counts, and shrinking the step at fixed $\epsilon$ adds truncations (\cref{app:step-cutoff}).
At $\epsilon=1\text{e-}6$ and $1\text{e-}8$, the Trotter error exceeds both truncation errors at 78--100\% of the chain points and every hexagon point checked (\cref{app:error-sources}).

\section{The nearest-neighbor chain}
\label{sec:short-range}
\begin{figure*}[!p]
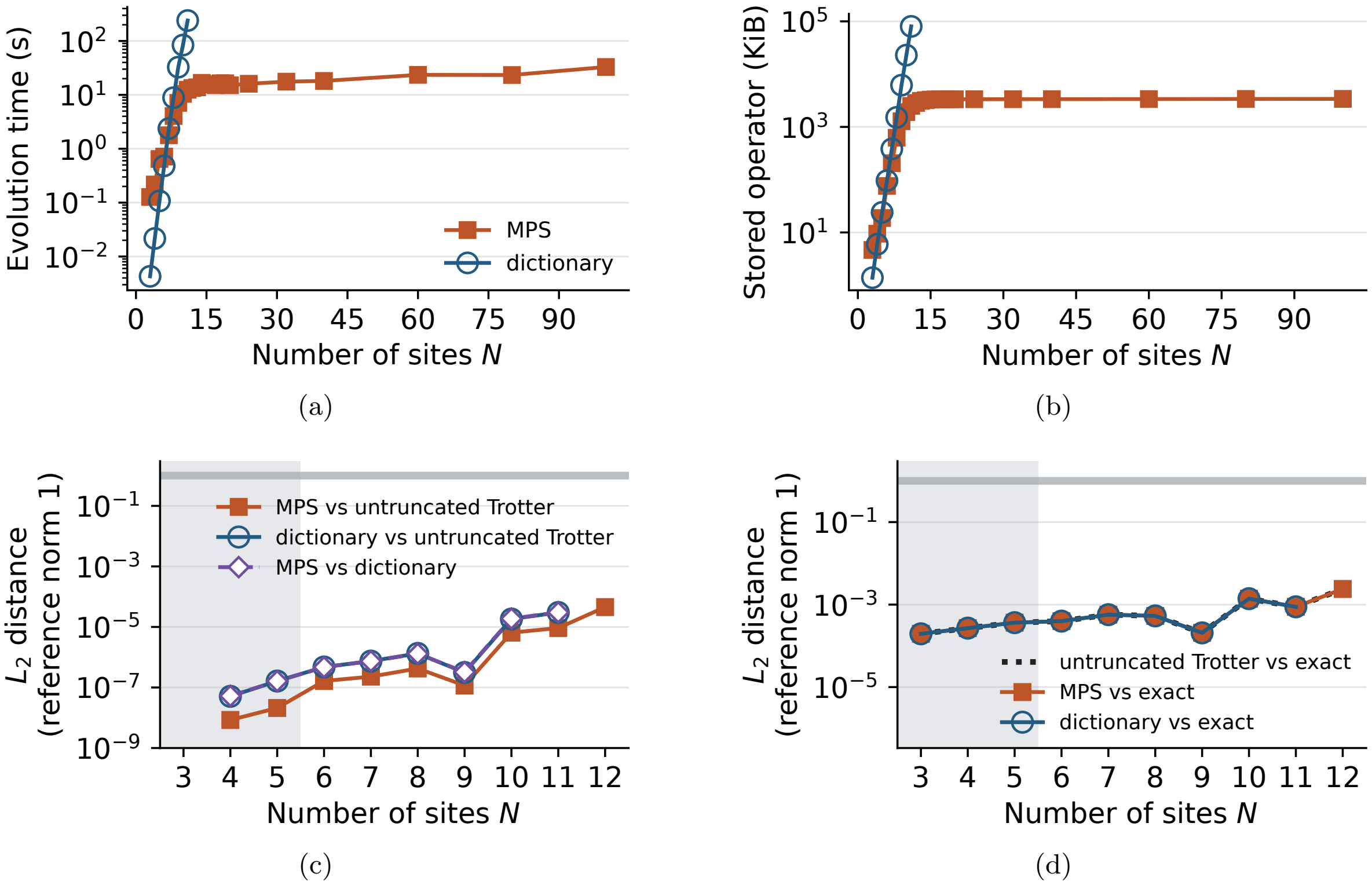

\centering
\panel[0.42]{\MAINpanels/wall-time_realtime_xxz-v0p7_N3-100_t1p2_dt0p04_eps1e-08}\hspace{0.05\linewidth}%
\panel[0.42]{\MAINpanels/stored-memory_realtime_xxz-v0p7_N3-100_t1p2_dt0p04_eps1e-08}

\smallskip
\panel[0.42]{\MAINpanels/distance-trotter_realtime_xxz-v0p7_N3-12_t1p2_dt0p04_eps1e-08}\hspace{0.05\linewidth}%
\panel[0.42]{\MAINpanels/distance-exact_realtime_xxz-v0p7_N3-12_t1p2_dt0p04_eps1e-08}
\caption{Beyond about $N=14$, MPS runtime and storage grow only slowly; the MPS is faster from $N=7$ and smaller in stored bytes from $N=5$. Real-time evolution of $2n_{j_0}-I$ on the same chain to $T=1.2$, second-order
steps of $0.04$, $\epsilon=1\text{e-}8$ per update. (a) Median evolution time over three fresh-process runs on one BLAS thread; (b) memory of the final stored operator. Squares: block-sparse operator MPS; circles: dictionary. (c) Distances from the untruncated Trotter product and between methods; (d) distances from exact evolution; both use 1000 uniformly drawn non-identity even strings (all of them for $N\le5$, gray band), with the reference scaled to norm one. The MPS reaches $N=100$. The dictionary stops at $N=11$
after its $N=12$ run exceeded the 600-second limit. Panels (c) and (d) use the sampled strings up to $N=12$.}
\label{fig:sr-real-main}
\end{figure*}

\begin{figure*}[!p]
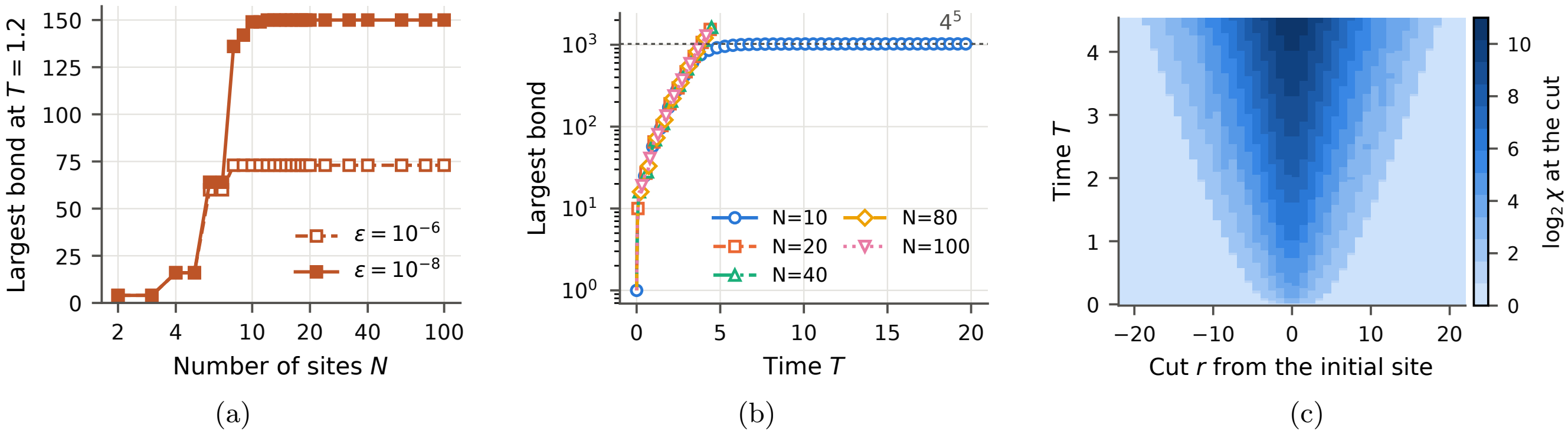

\centering
\panel[0.312]{\LOCgen/max-bond_realtime_xxz-v0p7_N2-100_t1p2_dt0p04_eps1e-06+1e-08_mps-general_threads1}\hfill
\panel[0.312]{\LOCgen/max-bond_realtime_xxz-v0p7_N10+20+40+80+100_dt0p04_eps1e-06_mps-general_threads8}\hfill
\panel[0.345]{\LOCgen/bond-spacetime_realtime_xxz-v0p7_N100_dt0p04_eps1e-06_mps-general_threads8}
\caption{The largest bond levels off with chain length at $T=1.2$ but grows as the evolution continues, inside a light cone. The real-time bond of $2n_{j_0}-I$ on the chain with $t=1$, $V=0.7$, in
second-order steps of 0.04. (a) Largest final bond against $N$ at the fixed time
$T=1.2$ of \cref{fig:sr-real-main}, for $\epsilon=1\text{e-}6$ and $1\text{e-}8$ per update, one BLAS thread.
(b) Two-hour runs on CoolMUC-4 at $\epsilon=1\text{e-}6$, each size ($N=10,20,40,80,100$) run once on a shared node with full SVD and 8 BLAS threads: largest bond after each complete step. The four larger chains lie on one curve and the $N=10$ chain levels
off at $4^5=1024$. (c) $\log_2\chi$ at every cut of the $N=100$ chain of (b) against time, the cut after $k$ sites sitting at $r=k-\frac12-j_0$. Step times of these runs are in \cref{fig:sr-locality-more}.}
\label{fig:sr-locality}
\end{figure*}

The first benchmark compares the block-sparse operator MPS (\cref{sec:block-sparse}) against the dictionary on the nearest-neighbor spinless chain of \cref{sec:models} ($t=1$, $V=0.7$), where every coupling spans a single cut.
Here we track a local density fluctuation in real time. \Cref{fig:sr-real-main}(c) isolates truncation error by comparing with the untruncated Trotter product; panel (d) compares with exact evolution.
In thermal evolution on this chain, the MPS is faster and smaller in stored bytes from $N=6$ (\cref{app:sr-imag}).
In real time, the MPS bond dimension scales very differently with chain length $N$ than with evolution time $T$.
\Cref{sec:sr-plateau} separates these two effects.

At $N=10$ the dictionary takes \RealTimeTenDTime\,s and the MPS takes \RealTimeTenMTime\,s, with errors against exact evolution of \RealTimeTenDError\ and \RealTimeTenMError\ (\cref{fig:sr-real-main}).
At $\epsilon=1\text{e-}6$, both methods reach $N=100$, taking \RealTimeHundredDTimeLoose\,s and \RealTimeHundredMTimeLoose\,s, while at $\epsilon=1\text{e-}8$ the $N=100$ MPS finishes in \RealTimeHundredMTime\,s.
At $N=6$ with $\epsilon=1\text{e-}8$ and a target error of $1\text{e-}4$ against exact evolution, both methods choose a step of $0.02$ at nearly equal error.
Below the $N=7$ crossover the dictionary is faster in real time, whereas the MPS is faster in imaginary time (\cref{app:sr-imag}).
The autocorrelations (\cref{eq:autocorrelation}) of a density fluctuation and of a single Majorana (the odd sector) track exact evolution in both methods.

\subsection{Bond dimension versus chain length and evolution time}
\label{sec:sr-plateau}
\paragraph{Fixed time:} At $T=1.2$ the largest bond levels off with $N$ at \RealTimeHundredMBondLoose\ for $\epsilon=1\text{e-}6$ and \RealTimeHundredMBond\ for $\epsilon=1\text{e-}8$ (\cref{fig:sr-locality}a).
Each nested commutator with a nearest-neighbor term extends the support of $O(T)$ by at most one site, so at fixed time the distant tails stay below the cutoff, outside the effective light cone of Lieb--Robinson bounds~\cite{Lieb_1972}.
Outside this window the bonds have rank one: extending the chain adds identity tensors without increasing the maximum bond dimension.
The dictionary instead prunes the whole operator at every gate, even far outside the light cone: at $T=1$ its summed discarded norm rises from $2.2\text{e-}3$ at $N=20$ to $9.8\text{e-}3$ at $N=100$, whereas an MPS gate on a rank-one identity bond discards nothing.

\paragraph{Growing time:} To measure how the bond dimension grows with time, we evolved the same operator at $\epsilon=1\text{e-}6$ on the cluster for two and for five hours per run, using 8 BLAS threads and the full SVD.
In two hours $N=10$ reached $T=20$, while $N=20$, 40, 80, and 100 reached $T=4.44$--4.52.
These four larger chains lie on one curve (\cref{fig:sr-locality}b): the largest bond reaches 60, 190, 487, and 1135 at $T=1$, 2, 3, and 4, growing by a factor of 2.3--3.2 per unit time.
The bonds with $\chi>1$ occupy a central window (\cref{fig:sr-locality}c). From $T=2$ onward its half-width grows by 2--3 cuts per unit time, close to the maximum group velocity $2t$ of the hopping band.
At $T=3$ and 4, the bond profiles of $N=40$, 80, and 100 differ by at most three at any shared cut, so evolution time rather than chain length drives the cost.
Step time grows as $\chi^{2.3}$ to $\chi^{2.5}$ for bonds above 200 (\cref{app:chain-window}), so each further unit of time costs four to eight times the previous one.
In the five-hour runs, the compiled dictionary stopped at $T\approx1.8$--2.2 for $N=14$, 16, 20, and 40, whereas the operator MPS reached $T\approx4.9$--5.0.
These are wall-clock comparisons: the dictionary used one core and the MPS used eight BLAS threads.

\paragraph{Accuracy:} For $N=12$ and 14 we can compute the density coefficients in blocks of fixed particle number by conjugating the initial density operator with the untruncated Trotter propagator or the exact propagator $e^{-\ii HT}$.
In the five-hour runs the operator MPS stays within $0.7\text{e-}6$--$5.0\text{e-}6$ and the dictionary within $1.9\text{e-}6$--$6.4\text{e-}6$ of the untruncated Trotter product at every readout, with no trend in time.
The Trotter product itself differs from exact evolution by $3\text{e-}5$ to $2.9\text{e-}4$, roughly 14--122 times the truncation error at the same readout, so the time step $\Delta t=0.04$ rather than the cutoff sets the overall accuracy.
Conservation of the operator norm provides an additional check. Since each real-time gate preserves $\|O\|$ and each SVD truncation removes an orthogonal component, $1-\|O(T)\|^2$ must equal the sum of squared discarded norms.
In every MPS run the two agree to within $1.3\text{e-}12$.

\paragraph{Without interaction:} At $V=0$ both methods reach $T=40$ for $N=20$, 40, and 100 with MPS bonds of at most 6, so the interaction, not the spreading of the operator alone, drives the bond growth (\cref{app:free-fermions}); finite-chain boundary effects are examined in \cref{app:chain-ends}.

\section{Long-range couplings and the triangular lattice}
\label{sec:long-range}

We now test the block-sparse MPS on non-local couplings, from 19- and 37-site triangular hexagons to larger patches of up to 1027 sites.
On the triangular hexagons (\cref{sec:models}), row-by-row ordering turns every inter-row bond into a long-range coupling, so many bonds cross each interior cut.
Hexagon jobs ran for up to 23 hours on CoolMUC-4 (\cref{sec:errors}).
The chain with long-range density couplings and distant hopping (\cref{sec:models}) is covered in \cref{sec:lr-thermal,sec:lr-storage,sec:lr-real}.
In thermal evolution to $\beta=0.12$ on that chain, the MPS is about 33 times faster at $N=12$ and $\epsilon=1\text{e-}8$; the stored operator occupies 2.16\,MiB versus 132.68\,MiB for the dictionary.
In real time on the same chain, the dictionary stays faster.

\subsection{Thermal Hubbard model on 19- and 37-site hexagons}
\label{sec:fig5}
\begin{figure*}[t]\centering
\panel[0.44]{\FIGfiveLJ/julia-mps-same-trotter-energy_thermal_hexagon37-spinful-u8_N37_beta0-2_dt0p04}\hspace{0.04\linewidth}%
\panel[0.44]{\FIGfiveLJ/julia-mps-same-trotter-memory_thermal_hexagon37-spinful-u8_N37_beta0-2_dt0p04}

\smallskip
\includegraphics[width=0.94\linewidth]{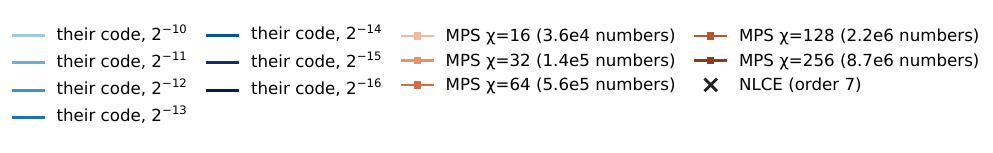}
\caption{On 37 sites, on the same Trotter product, even $\chi=16$ is closer to NLCE at our $\beta=0.4$, 0.8, and 1.2 than any run of their code that reaches the same point. The library Rudolph et al.\ used (blues, \texttt{MajoranaPropagation.jl}~\cite{majoranapropagation_jl}, 8 threads) against the MPS run with their gates, first order, our step 0.04 (orange-red squares, the operator at $\beta/2$ read out with \cref{eq:half-beta}), on the 37-site hexagon with NLCE at
order 7. Their code at $2^{-10}$ reaches their $\beta=1$ (our 2) in 5.3 hours. Runs $2^{-11}$ to $2^{-16}$ stop at the memory limit (40\% of a 200\,GB job) at our $\beta=0.84$, 0.52, 0.32, 0.16, 0.12, and 0.12. All MPS runs ($\chi=16$--256) reach our $\beta=2$, $\chi=256$ in 6.4 hours. (a) Energy against their $\beta$ (our $\beta/2$); (b) peak process memory at each readout, one run per case on shared nodes. The comparison at matched storage on 37 sites is in \cref{sec:fig5}.}
\label{fig:fig5-37}
\end{figure*}

\begin{figure*}[t]
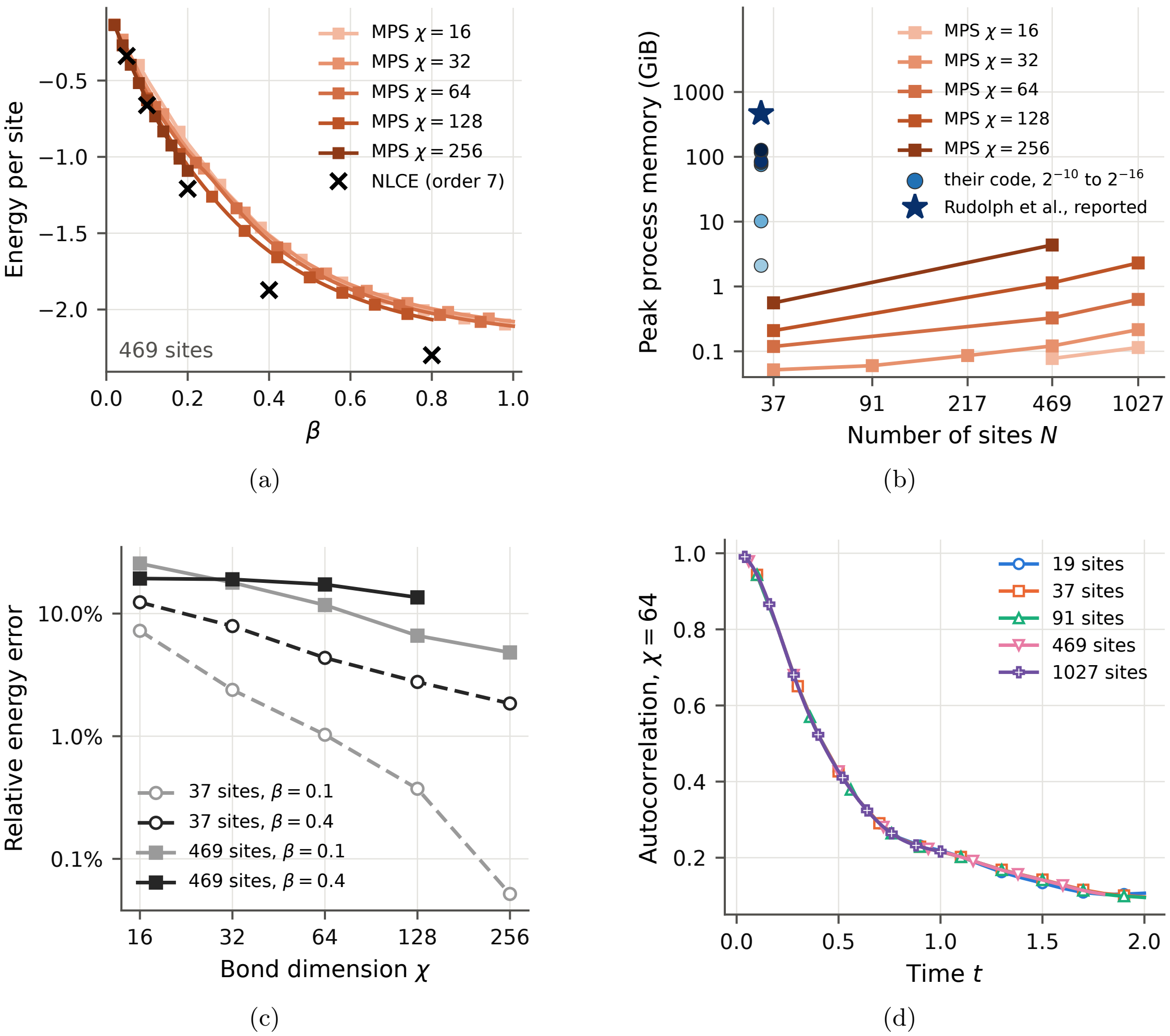
\centering
\panel[0.40]{\LHEX/energy_thermal_hubbard-u8-hexagon_N469_dt0p02_cap16+32+64+128+256_asof2026-12-07}\hspace{0.05\linewidth}%
\panel[0.40]{\LHEX/peak-memory-vs-size_thermal_hubbard-u8-hexagon_N37+91+217+469+1027_dt0p02_cap16+32+64+128+256_asof2026-12-08}\par\medskip
\panel[0.40]{\LHEX/relative-error-vs-cap_thermal_hubbard-u8-hexagon_N37+469_beta0p1+0p4_dt0p02_cap16+32+64+128+256_asof2026-12-07}\hspace{0.05\linewidth}%
\panel[0.40]{\LHEX/autocorrelation_realtime_hubbard-u8-hexagon_N19+37+91+469+1027_dt0p02_eps1e-06_cap64_asof2026-12-07}
\caption{The memory of the MPS grows slowly with the number of sites and stays far below that of Rudolph et al.'s code on 37 sites, but at fixed bond dimension the energy departs further from NLCE as the hexagon widens. Spinful Hubbard model at $U=8$ on radial hexagons, one tensor per mode, rows as the chain; thermal evolution from the identity in second-order steps of 0.02, normalized after every gate and read out directly at $\beta$. (a) Energy per site on the 469-site hexagon (938 modes) for $\chi=16$ to 256 (orange-red squares, darker for larger $\chi$; as in \cref{fig:fig5-37}) and NLCE at order 7 on the same hexagon (crosses; its last order changes the energy by at most $8\text{e-}4$ per site up to $\beta=0.8$); the runs at $\chi=128$ and 256 stopped at their time limit at $\beta=0.8$ and 0.2. (b) Peak process memory against the number of sites, one run per case on a shared node: the MPS at fixed $\chi=16$ to 256 (whole run; the 37-site points at $\chi\ge64$ are the 8-thread second-order runs of \cref{sec:fig5}) and, on 37 sites, the library Rudolph et al.\ used up to our $\beta=0.4$ (blues, as in \cref{fig:fig5-37}, 8 threads; runs that stopped earlier show their memory at the stop), with the roughly 500\,GB they report (star). This panel compares memory only; the accuracy at each size is in (c) and \cref{fig:large-hexagons-more}. (c) Relative energy error against $\chi$ on 37 sites (open circles) and 469 sites (filled squares), at $\beta=0.1$ (gray) and 0.4 (black); on 469 sites $\chi=256$ has no point at $\beta=0.4$. (d) Autocorrelation (\cref{eq:autocorrelation}) of $2n_{j_0}-I$ on the center spin-up mode at $\chi=64$, $\epsilon=1\text{e-}6$ per update, on 19 to 1027 sites; the 469- and 1027-site runs stopped at their time limit at $t=1.8$ and 1. Times and memory of every run are in \cref{tab:large-hexagons}, the error against size in \cref{fig:large-hexagons-more}.}
\label{fig:large-hexagons}
\end{figure*}

In their Fig.~5, Rudolph et al.~\cite{rudolph2026thermalstatesimulationpauli} track the energy and stored string count of $e^{-\beta H}$ for the spinful Hubbard model on 19- and 37-site hexagons at coefficient thresholds $2^{-10}$ to $2^{-16}$.
We first compare the representations on the same first-order Trotter product, running the open-source library Rudolph et al.\ used, \texttt{MajoranaPropagation.jl}~\cite{majoranapropagation_jl} (``their code'' below), with their gate set (\cref{app:replica}). We then compare two second-order schemes at matched coefficient storage (excluding dictionary keys and other overhead); their finite-step products differ. For comparison with Rudolph et al., the horizontal axis in \cref{fig:fig5-37} is $\beta/2$ in our convention; \cref{fig:large-hexagons} uses our $\beta$ directly.
The reference is a numerical linked-cluster expansion (NLCE)~\cite{rigol2006numericallinkedclusterapproachquantum,garwood2022siteresolvedobservablesdopedspinimbalanced} on the finite hexagon itself, carried to order 6 on 19 sites and order 7 on 37 sites with every cluster diagonalized in QuSpin~\cite{weinberg2017quspinpythonpackagedynamics} (\cref{app:nlce}).
On 19 sites, the highest NLCE order shifts the energy by about $4\text{e-}5$ per site at $\beta=0.2$ and $5\text{e-}4$ to $1\text{e-}3$ at $\beta=0.4$--1.2, which is a convergence estimate rather than a bound.
Under row-by-row ordering of the 19-site hexagon, up to nine lattice bonds cross a cut near the middle of the chain (\cref{app:hexagon-cuts}).
All thermal hexagon runs use one tensor per mode.

\paragraph{Two changes to the thermal MPS:}
Following Rudolph et al.'s scheme, we divide the operator by its identity coefficient $c_0$ after every gate and add $\ln c_0$ to $\ln Z$, rescaling only the orthogonality center.
Without this rescaling, $c_0$ grows to 27.7 by $\beta=0.28$, making a fixed absolute cutoff too loose early and too strict late.
With rescaling at negligible cutoff, 7-site energies agree with the unscaled runs to $1\text{e-}12$.
We then fix the maximum bond dimension $\chi$ with a negligible cutoff $2^{-30}$, keeping storage constant once bonds saturate: on 19 sites, $1.8\times10^4$ to $4.0\times10^6$ coefficients for $\chi=16$ to 256.
Two further options appear in \cref{app:thermal-options}.

\paragraph{Matched storage, same Trotter product:}
With Rudolph et al.'s gates in first order at our step 0.04 on both sides and the MPS read out with \cref{eq:half-beta}, both methods compute the same finite-step product.
For each dictionary run, we pick the largest tested bond whose MPS stores no more entries than the dictionary stores strings.
At matched storage, the MPS energy error against NLCE is 6 to 16 times smaller at $\beta=0.4$ and 0.8 (\cref{fig:fig5-main,tab:fig5-storage}), well above the shift between the last two NLCE orders.
At $\beta=0.8$, for example, $\chi=256$ stores $4.0\times10^{6}$ coefficients at an error of $4.7\text{e-}2$, whereas their $2^{-12}$ run holds $3.7\times10^{8}$ strings at error 0.27, and even $\chi=16$ ($1.8\times10^{4}$ coefficients) has smaller error than any run of their code at this temperature.
With the bond capped, $\chi=16$ to 256 reach $\beta=2$ in 1\,min to 2.1\,h.

\paragraph{Second order on both sides:}
We also ran the dictionary with a symmetric second-order schedule at step 0.02, in two ways. With a coefficient budget matched to the MPS after every gate, it is our own dictionary code, since their library has no such truncation. With cutoffs $\epsilon=1\text{e-}3$ to $1\text{e-}5$, it is their code, which gives the same number of strings and the same energies as our dictionary at every step.
Because the two products differ ($e^{-\theta M/2}\rho\,e^{-\theta M/2}$ against $e^{-\theta M}\rho$), this compares the two second-order algorithms, not just their storage formats.
At matched coefficient storage, the MPS error is 4 to 110 times smaller at $\beta=0.4$ and 6 to 47 times smaller at $\beta=0.8$ (\cref{tab:fig5-time}).

\paragraph{Thirty-seven sites:}
On 37 sites, where Rudolph et al.'s original runs needed on the order of $500\,\mathrm{GB}$, the highest NLCE order shifts the energy by at most $1.2\text{e-}3$ per site up to $\beta=1.2$.
From $\beta=0.4$ onward, their code departs from NLCE (\cref{fig:fig5-37}): threshold $2^{-10}$ gives an absolute energy error of 0.75 to 1.06 per site at $\beta=0.4$ to 1.2 with up to $3.5\times10^{7}$ strings.
Tighter thresholds stop early at the memory limit: $2^{-12}$ is still 0.59 away at $\beta=0.4$ with $2.9\times10^{8}$ strings, and $2^{-13}$ stops at $\beta=0.32$.
On their Trotter product, the MPS at $\chi=16$ stores $3.6\times10^{4}$ coefficients and stays 0.28 to 0.31 away at those temperatures, closer than any run of their code that reached them.
At $\beta=0.2$, no run of their code matches $\chi=16$: the closest, $2^{-13}$, is 0.16 away with $1.2\times10^{8}$ strings, and tighter thresholds stop before $\beta=0.2$.
At $\chi=256$, the MPS stores $8.7\times10^{6}$ coefficients, stays 0.058, 0.10, and 0.10 per site away at $\beta=0.4$, 0.8, and 1.2, and reaches $\beta=2$ in 6.4 hours.
With our second-order step and direct readout, $\chi=256$ lowers those errors to 0.033, 0.068, and 0.081 in 22 hours.
At matched storage, the MPS is 8 to 11 times closer to NLCE at $\beta=0.4$ and 0.8 on their Trotter product, and with second order on both sides 5 to 22 times closer at $\beta=0.4$, 6 to 16 at 0.8, and 7 to 14 at 1.2.

\subsection{Larger hexagons and real time}
\label{sec:large-hexagons}

To test scaling beyond 37 sites, we run the second-order spinful Hubbard protocol (direct readout at $\beta$, per-value cutoff $2^{-30}$) on hexagons of radii $r=3$, 5, 8, 12, and 18 (up to $N=1027$ sites, 2054 modes).

\Cref{fig:large-hexagons}b shows peak process memory. At $\chi=32$, peak memory grows from $0.05\,\mathrm{GiB}$ on 37 sites to $0.22\,\mathrm{GiB}$ on 1027 sites. On 469 sites it is $0.08$, $0.12$, $0.33$, $1.1$, and $4.4\,\mathrm{GiB}$ for $\chi=16$ to 256, flat in $\beta$ wherever a run has several readouts. On 37 sites, by contrast, Rudolph et al.'s code peaks at $2.1$ to $127\,\mathrm{GiB}$ before our $\beta=0.4$ or its stop. At $\chi=32$ the stored operator takes $2.2\,\mathrm{MiB}$ on 37 sites, $29\,\mathrm{MiB}$ on 469 sites, and $64\,\mathrm{MiB}$ on 1027 sites (\cref{tab:large-hexagons}).
Single-core step time on shared nodes is the bottleneck instead. At $\chi=32$ a step takes $13\,\mathrm{s}$ on 37 sites and $968\,\mathrm{s}$ on 469 sites, and on 469 sites it reaches $3.7\times10^{3}\,\mathrm{s}$ at $\chi=64$. On 8 threads, a 469-site step takes 3.8 and 14 hours at $\chi=128$ and 256, close to a single-core extrapolation from $\chi=32$ and 64.
Because wider hexagons place more lattice bonds across each row cut, fixed-$\chi$ accuracy against order-7 NLCE falls with width (\cref{fig:large-hexagons}a, \cref{fig:large-hexagons-more}): at $\chi=32$, the relative error rises from $2.4\%$ on 37 sites to $17.9\%$ on 469 sites and $23.4\%$ on 1027 sites at $\beta=0.1$, and from $7.9\%$ on 37 sites to $19.0\%$ on 469 sites and $19.4\%$ on 1027 sites at $\beta=0.4$.
Raising $\chi$ narrows this gap (\cref{fig:large-hexagons}c), reducing the $\beta=0.1$ error from $7.2\%$ to $0.05\%$ over $\chi=16$--256 on 37 sites ($12.4\%$ to $1.9\%$ at $\beta=0.4$) and from $25.6\%$ to $4.8\%$ over $\chi=16$--256 on 469 sites ($19.3\%$ to $13.6\%$ over $\chi=16$--128 at $\beta=0.4$).
These runs test scaling rather than converged physics, so the 37-site comparison with Rudolph et al.\ stays our controlled result.
Without a reference, the change between successive bond dimensions is the usual check, but on wide hexagons it understates the error. In the exact check without interaction on 91 sites (\cref{app:large-hexagons,fig:free-check}), doubling $\chi$ from 32 to 64 shifts the energy at $\beta=0.2$ by $5.5\%$ of the exact value while an error of $17.5\%$ remains, and on 469 sites doubling $\chi$ from 64 to 128 shifts the energy at $\beta=0.4$ by $3.7\%$ of the NLCE value while $13.6\%$ remains.
A run without a reference should therefore also be repeated with a smaller time step and a different cutoff $\epsilon$, not only a larger $\chi$: at fixed $\chi$ the operator is truncated after every gate, so a smaller step adds truncations as well as reducing the Trotter error.
In real time at $\chi=64$, the autocorrelation of $2n_{j_0}-I$ (center spin-up mode) agrees across all five sizes from 19 to 1027 sites to within $1.3\text{e-}5$ at the shared readouts up to $t=0.2$ and $2.9\text{e-}3$ up to $t=1$, the time reached on 1027 sites (\cref{fig:large-hexagons}d). Across 19 to 469 sites the spread stays below $9.3\text{e-}3$ up to $t=1.8$, and across 19, 37, and 91 sites below $1.1\text{e-}2$ up to $t=2$.
On 19, 37, and 91 sites, the norm lost to truncation at $\chi=64$, $1-\|O\|^2$, reaches $1.5\text{e-}3$ at $t=0.4$, $0.11$--$0.13$ at $t=1$, and $0.43$--$0.55$ at $t=2$, so truncation rather than size sets the horizon.
On 469 sites the thermal runs at $\chi=16$ to 64 reached $\beta=1$, and those at $\chi=128$ and 256 stopped at their 7-day limit at $\beta=0.8$ and 0.2. On 1027 sites $\chi=16$ and 32 reached $\beta=1$, and $\chi=64$ and 128 stopped at $\beta=0.9$ and 0.18. In real time at $\chi=64$ the runs stopped at $t=1.8$ on 469 sites and $t=1$ on 1027 sites (\cref{tab:large-hexagons}).

On the 7-site hexagons, the dictionary can also be run in real time and is faster, because fewer than ten thousand strings are retained (\cref{app:tri-real,fig:tri-real-spinful,tab:tri-real}).
The dictionary reaches $t=2$ on the spinless model and $t=0.52$ to 0.82 on the spinful model.
On the spinful model, the MPS hits its maximum bond dimension of 1024 from $t\approx0.3$ and stops between $t=0.38$ and 0.64.
Below that bond, both MPS layouts stay within $9.8\text{e-}7$ of their own untruncated Trotter product at $\epsilon=1\text{e-}6$.

\section{Conclusion and outlook}
\label{sec:conclusion}

We compressed Majorana-string coefficients into a $\mathbb{Z}_2$ parity block-sparse MPS whose virtual bond charge evaluates non-local crossing signs at gate endpoints.
This single representation handles local, long-range, and two-dimensional spinless and spinful couplings.
We compared it against an explicit dictionary under matched gates, schedule, and cutoff, except on thermal hexagons where Rudolph et al.'s scheme keeps its own gates and threshold.

\subsection{Results by regime}
On Rudolph et al.'s triangular hexagons, per-gate identity normalization and a fixed bond cap yield smaller NLCE energy errors than the dictionary at matched coefficient storage (not matched process memory).
On their first-order Trotter product, run with the library they used, errors are 6--16$\times$ smaller on 19 sites and 8--11$\times$ smaller on 37 sites, where their runs reached $500\,\mathrm{GB}$.
With second order on both sides, errors are 4--110$\times$ smaller on 19 sites and 5--22$\times$ smaller on 37 sites (\cref{sec:fig5}).
On 469 sites the measured thermal peak memory was below $0.4\,\mathrm{GiB}$ for $\chi\le64$ and $4.4\,\mathrm{GiB}$ for $\chi=256$. On 1027 sites, $\chi=32$ used $0.22\,\mathrm{GiB}$ through $\beta=1$; the energy error at fixed $\chi$ increased with lattice width (\cref{sec:large-hexagons}).
More generally, MPS compression helps when many strings are populated at low operator Schmidt rank (\cref{tab:conclusion}), as on the long-range thermal chain: for $N=12$ and $\epsilon=1\text{e-}8$, the stored operators occupy 2.16\,MiB (MPS) and 132.68\,MiB (dictionary; \cref{sec:lr-thermal}).
When few strings branch, as at short real times, a sparse dictionary stays faster.

\subsection{Limitations and caveats}
Operator-entanglement growth, not chain length or fermionic signs, is the main MPS bottleneck (\cref{sec:sr-plateau,sec:gates-long}).
In real time, the operator stays inside a light cone at fixed $T$, while bonds grow 2--3$\times$ per unit time with $\chi^{2.3}$--$\chi^{2.5}$ step scaling.
Five-hour runs on 8 threads reach $T\approx5$, passing bond $1{,}100$ by $T=4$.
At $V=0$, both methods reach $T=40$ within half an hour with maximum MPS bond dimension six, confirming that interactions drive the cost.
In imaginary time, 1D chains reach $N=20$ (\cref{app:sr-imag}), whereas on the 19-site hexagon even the best ordering we found leaves nine bonds crossing one cut (\cref{sec:fig5}), and compressing every spanned cut remains costly.
Several caveats apply to these benchmarks.
Exact and untruncated references reach only $N\le10$--14 on chains and 7 sites on hexagons, while NLCE's last two orders differ by $\sim1\text{e-}3$ per site at the coldest points.
At tight cutoffs, the Trotter error exceeds both truncation errors (\cref{sec:errors}).
Shared-node cluster timings measure reach rather than controlled speed, and a faster or parallelized dictionary would shift runtime crossovers. On 37 sites, the runs of their code at the tightest thresholds stopped once their memory passed 40\% of a 200\,GB job.
Finally, the thermal dictionary can lose positivity (\cref{sec:fig5}), and MPS SVD guarantees neither Hermiticity nor positivity.

\subsection{Outlook}
On 19 and 37 sites, runtime rather than memory limits $\chi$, since $\chi=256$ stores only $4.0\times10^{6}$ and $8.7\times10^{6}$ numbers.
Randomized SVD~\cite{halko2010findingstructurerandomnessprobabilistic,tamascelli2015improvedscalingtimeevolvingblockdecimation}, warm-started from the previous step's basis as in QR-based time evolution~\cite{unfried2022fasttimeevolutionmatrixproductstates}, could sketch branch sums at a cost linear in the size of the sum, and same-coupling terms could share one interval sweep per half-step, provided one checks how merging the density term affects Trotter and truncation errors.
In real time, time-reversal readout of \cref{eq:autocorrelation} at $2T$ from $O(T)$ doubles the horizon, while weight-biased (Majorana DAOE~\cite{kuo2023energydiffusionweaklyinteracting}) or observable-targeted truncation could slow bond growth, pending validation against exact references at $N=12,14$.
On long-range and 2D couplings, fermionic swap networks~\cite{kivlichan2018quantumsimulationelectronicstructure} and Zaletel et al.'s MPO time step~\cite{zaletel2014timeevolvingmatrixproductstate} merit direct comparison on the same block-sparse MPS.

\appendix
\section{Majorana-string identities}
\label{app:majorana-details}

This appendix collects the derivations and standard identities behind \cref{sec:preliminaries}.

\paragraph{Squares of strings:}
Since $R_m^\dagger R_m=I$, \cref{eq:raw-dagger} gives $R_m^2=(-1)^{|m|(|m|-1)/2}I$, and the factor $\alpha(m)^2=-1$ for $|m|\equiv 2,3\pmod 4$ cancels this sign, so $M_m^2=I$.

\paragraph{Products of strings:}
For raw strings with masks $m$ and $m'$, the product has the form
\begin{equation}
R_m R_{m'} = \phi_{\raw}(m,m')\, R_{m \oplus m'},
\label{eq:string_product_local}
\end{equation}
where $\phi_{\raw}(m,m')\in\{+1,-1\}$ is the permutation sign restoring canonical ascending order of the Majorana operators (\cref{eq:mask-sign}).

\paragraph{Majoranas as Pauli strings:}
On the $L$ qubits of the Jordan--Wigner picture (\cref{eq:jw}), with $Z_k=(-1)^{n_k}$ and $a_j=(X_j+\ii Y_j)/2$, the Majoranas of \cref{eq:majorana-def} become Pauli strings:
\begin{equation}
 \g_{2j}=\Bigl(\prod_{k<j}Z_k\Bigr)X_j,
 \qquad
 \g_{2j+1}=\Bigl(\prod_{k<j}Z_k\Bigr)Y_j ,
 \label{eq:jw-majorana}
\end{equation}
so a product of two Majoranas on modes $i<j$ retains $Z$ factors on all intervening modes $i<k<j$, as in $\cdag_1 c_3 + \cdag_3 c_1 = \tfrac{1}{2}(X_1 Z_2 X_3 + Y_1 Z_2 Y_3)$ (\cref{eq:lr_spin}).

\paragraph{Hopping and density terms:}
For two modes $i<j$, substituting \cref{eq:c-from-majorana} turns the hopping term into
\begin{equation}
c_i^\dagger c_j + c_j^\dagger c_i
=
\frac{\ii}{2}\left(
\gamma_{2i}\gamma_{2j+1}
- \gamma_{2i+1}\gamma_{2j}
\right),
\label{eq:hopping-majorana-raw}
\end{equation}
and the shifted density into
\begin{equation}
n_i - \frac12
=
\frac{\ii}{2}\gamma_{2i}\gamma_{2i+1}.
\label{eq:shifted-density}
\end{equation}
Therefore,
\begin{equation}
\left(n_i-\frac12\right)\left(n_j-\frac12\right)
=
-\frac14\,
\gamma_{2i}\gamma_{2i+1}\gamma_{2j}\gamma_{2j+1}.
\label{eq:shifted-interaction-majorana-raw}
\end{equation}

\paragraph{Spinful strings:}
On the spinful hexagons, site $j$ hosts $\g_{4j},\g_{4j+1}$ (spin up) and $\g_{4j+2},\g_{4j+3}$ (spin down). Hopping of spin $\sigma\in\{0,1\}$ along bond $(i,j)$ couples modes $2i+\sigma$ and $2j+\sigma$, giving by \cref{eq:pair-strings}
\begin{equation}
-\frac{t}{2}M_{\{4i+2\sigma,\,4j+2\sigma+1\}}
+\frac{t}{2}M_{\{4i+2\sigma+1,\,4j+2\sigma\}}.
\label{eq:spinful-hopping}
\end{equation}
and the on-site interaction is one four-Majorana string,
\begin{equation}
U\left(n_{j\uparrow}-\half\right)\left(n_{j\downarrow}-\half\right)
=-\frac{U}{4}M_{\{4j,4j+1,4j+2,4j+3\}}.
\label{eq:onsite-majorana}
\end{equation}
for which the phase of \cref{eq:raw-global-phase} is $1$.

\section{Details of the operator MPS}
\label{app:operator-details}

\paragraph{Left and right multiplication:}
Thermal (imaginary-time) evolution multiplies the operator from the left, whereas real-time Heisenberg evolution multiplies it from both sides.
Both are linear maps on the coefficients stored by the MPS, and the gates of \cref{sec:evolution} apply them one string at a time.
Multiplying by a raw string $R_m$ from the left or from the right permutes the raw strings up to a sign (\cref{eq:mask-sign}):
\begin{equation}
\begin{gathered}
R_mR_{m'}=(-1)^{\nu(m,m')}R_{m\oplus m'},\\
R_{m'}R_m=(-1)^{\nu(m',m)}R_{m'\oplus m}.
\end{gathered}
\label{eq:raw-actions}
\end{equation}
On the coefficient vector both are therefore signed permutation matrices, with a single entry $\pm1$ in every column.
With fermions, a Majorana acting from the right also passes the legs of all modes to its right, acquiring a minus sign for each odd mode; this is the right-action sign of \cref{sec:gates-long}.
A Hermitian string $M_m=\alpha(m)R_m$ only adds the scalar $\alpha(m)$ of \cref{eq:alpha-def}.
Left and right multiplication commute by associativity, $P(OQ)=(PO)Q$, so the two sides of a real-time gate can be applied in either order.

\paragraph{Thermal and real-time paths:}
Thermal evolution starts from the identity and builds the unnormalized thermal operator $O(\beta)=e^{-\beta H}I$ by left multiplication only.
Real-time Heisenberg evolution $O(t)=e^{\ii Ht}O(0)e^{-\ii Ht}$ multiplies from both sides; its generator maps $O$ to $\ii[H,O]$, so both sides are needed.
The Trotter splitting of \cref{sec:evolution} gives gates from individual terms $h_m M_m$, with parameter $\theta=h_m\Delta t$ in real time and $\theta=h_m\Delta\tau$ in imaginary time (half that for a half-step).
\Cref{sec:evolution} writes these exponentials in closed form as short sums of string actions, and the dictionary of \cref{sec:dictionary} applies the same maps string by string.

\label{sec:alpha}
\paragraph{The phase of a raw-basis gate:}
The generator of a gate is the Hermitian string $M_m=\alpha(m)R_m$, while $O$ remains in the raw basis until readout; by linearity, evolving raw coefficients with the Hermitian generator gives the raw coefficients of the evolved operator.
The thermal gate therefore multiplies from the left by
\begin{equation}
U_m(\Delta\tau)
=e^{-\Delta\tau\,h_mM_m}
=\exp\!\left[-\Delta\tau\, h_m\, \alpha(m)\, R_m\right],
\label{eq:corrected-thermal-gate}
\end{equation}
and the real-time gate conjugates with $e^{\ii\theta\alpha(m)R_m}$.
Omitting $\alpha(m)$ would exponentiate the wrong generator whenever $\alpha(m)\neq 1$ (such as the two-Majorana masks $6$ and $9$, where $\alpha=\ii$).

\paragraph{Truncating one cut:}
Grouping sites before the cut as rows and sites after it as columns gives
\begin{equation}
\begin{gathered}
C_{(s_0\cdots s_{k-1}),(s_k\cdots s_{L-1})}=\sum_{\alpha=1}^{\chi_k}U_{(s_0\cdots s_{k-1}),\alpha}\,\sigma_\alpha\,V^\dagger_{\alpha,(s_k\cdots s_{L-1})},\\
\bigl\|C-\widetilde C_r\bigr\|_F^2=\sum_{\alpha>r}\sigma_\alpha^2 ,
\end{gathered}
\label{eq:cut-svd}
\end{equation}
where $\widetilde C_r$ retains the $r$ largest singular values.

\paragraph{Isometries:}
In mixed-canonical form, the site tensors left and right of the orthogonality center satisfy
\begin{equation}
\begin{gathered}
\sum_{\ell,s}\bigl(A^{[k]}_{\ell,s,a}\bigr)^{*}A^{[k]}_{\ell,s,b}=\delta_{ab}\quad\text{(left isometry)},\\
\sum_{s,r}A^{[k]}_{a,s,r}\bigl(A^{[k]}_{b,s,r}\bigr)^{*}=\delta_{ab}\quad\text{(right isometry)}.
\end{gathered}
\label{eq:isometries}
\end{equation}

\paragraph{Truncating the center truncates the operator:}
Let $\Theta'$ be the local center tensor after applying a gate (shown below for a two-site center; the single-site case in \cref{sec:truncation} is analogous).
Grouping all physical labels to the left into $\mathbf{x}$ and all labels to the right into $\mathbf{y}$ writes the full updated coefficient tensor as
\begin{equation}
C'_{\mathbf{x},s,t,\mathbf{y}}
=\sum_{\ell,r}E^{\mathrm L}_{\mathbf{x},\ell}
\Theta'_{\ell,s,t,r}E^{\mathrm R}_{r,\mathbf{y}},
\label{eq:center-environments}
\end{equation}
where $E^{\mathrm L}$ and $E^{\mathrm R}$ are the contracted left and right environments outside the center.
Unless these blocks are isometric, the singular values of $\Theta'$ are not those of the full operator, and truncating them measures the wrong norm.

We therefore require
\begin{equation}
(E^{\mathrm L})^\dagger E^{\mathrm L}=I,
\qquad
E^{\mathrm R}(E^{\mathrm R})^\dagger=I,
\label{eq:environment-isometries}
\end{equation}
making the left columns and right rows orthonormal.
Under these conditions, replacing $\Theta'$ with $\widetilde\Theta$ changes the full coefficient tensor by the same norm because an isometry preserves the Frobenius norm:
\begin{equation}
 \bigl\|C'-\widetilde C\bigr\|_F
 =\bigl\|E^{\mathrm L}\,(\Theta'-\widetilde\Theta)\,E^{\mathrm R}\bigr\|_F
 =\bigl\|\Theta'-\widetilde\Theta\bigr\|_F ,
 \label{eq:local-equals-global}
\end{equation}
where $\Theta'-\widetilde\Theta$ is reshaped as a matrix from $\ell$ to $(s,t,r)$ in the first product and from $(\ell,s,t)$ to $r$ in the second.
By \cref{eq:operator-coefficient-norm}, this also equals the Hilbert--Schmidt distance between the two operators, so truncating the center truncates the whole operator with the same error; QR sweeps establish this form (\cref{sec:truncation}).

\paragraph{The moving orthogonality center:}
Rather than repeating QR sweeps from both ends before every gate, the MPS tracks the position of its orthogonality center, as in density-matrix renormalization group (DMRG) and time-evolving block decimation (TEBD) codes~\cite{schollwoeck2011densitymatrixrenormalizationgroupage}.
Because a gate modifies only its interval, outer isometries remain valid and the center ends at the right endpoint $j$ after compression; the next gate requires QR only between the center and its interval.
Across an ordered nearest-neighbor layer, the center moves $\mathcal{O}(L)$ sites in total, reducing QR work per layer from $\mathcal{O}(L^2d\chi^3)$ to $\mathcal{O}(Ld\chi^3)$.

\paragraph{Complete steps:}
Without truncation, adjacent half-steps of the same group in consecutive steps could be merged into one full step.
Because the operator MPS compresses after each local gate, however, two truncated half-steps need not match one full step; we therefore retain the complete symmetric sequence at every step, recording histories initially and after each completed step at $\tau_k=k\Delta\tau$.

For a target step size $\Delta\tau_{\mathrm{target}}$ and final inverse temperature $\beta$, we take $n=\lceil\beta/\Delta\tau_{\mathrm{target}}\rceil$ equal steps of $\Delta\tau=\beta/n$ so the evolution lands exactly at $\beta$, and likewise in real time.

\paragraph{Gates per step on the hexagons:}
One step has 60 gate applications on the spinless 7-site hexagon (24 hopping strings twice at half-step and 12 density strings once), and 210 applications of 126 strings on the 19-site hexagon.
The spinful hexagons need 103 and 355 applications per step on 7 and 19 sites; their on-site strings are density products and go into $\Tint$.
\Cref{fig:hexagon-schedule} illustrates the three stages on three spinful sites.

\paragraph{Relative error of one truncation:}
Let $O'$ be the operator just before a truncation and $\widetilde O$ the operator after it, and let $\sigma_a$ be the singular values at the truncated cut, with the MPS in mixed canonical form around it.
When $O'\neq0$, the relative error of this truncation in the norm of \cref{eq:operator-coefficient-norm} is
\begin{equation}
\frac{\|O'-\widetilde O\|_{\mathrm{op}}}{\|O'\|_{\mathrm{op}}}
=\left(\frac{\sum_{a\ \mathrm{discarded}}\sigma_a^2}
{\sum_a\sigma_a^2}\right)^{1/2},
\end{equation}
which matters in imaginary time where the operator norm changes during evolution (\cref{sec:fig5}).

\paragraph{Thermal observables:}
Because all non-identity Majorana strings are traceless and $\operatorname{Tr}(M_mM_n)=2^L\delta_{mn}$, expanding $O(\beta)=\sum_nc_nM_n$ (with $M_0=I$) gives
\begin{equation}
\begin{gathered}
Z=\sum_nc_n\operatorname{Tr}M_n=2^Lc_0,\\
\operatorname{Tr}[O(\beta)M_m]=\sum_nc_n\operatorname{Tr}(M_nM_m)=2^Lc_m,
\end{gathered}
\end{equation}
so $\langle M_m\rangle_\beta=c_m/c_0$.

\section{Details of the block-sparse update}
\label{app:block-details}

This appendix collects the block-level details of \cref{sec:block-sparse}.

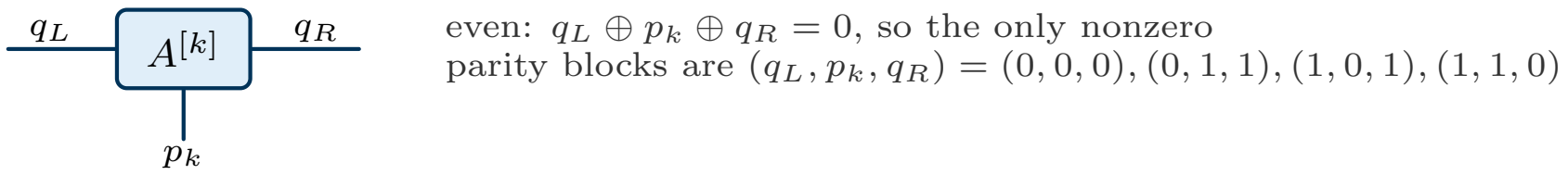
\begin{figure*}[tbp]
\centering
\begin{subfigure}{\linewidth}\centering
\begin{tikzpicture}[tn]
 \node[tens] (t) at (0,0) {$A^{[k]}$};
 \draw[leg] (-1.25,0) -- node[qlab,pos=0.4] {$q_L$} (t);
 \draw[leg] (t) -- node[qlab,pos=0.6] {$q_R$} (1.25,0);
 \draw[leg] (t.south) -- ++(0,-0.35) node[slab] {$p_k$};
 \node[note,anchor=west,align=left] at (1.75,0) {even: $q_L\oplus p_k\oplus q_R=0$, so the only nonzero\\parity blocks are $(q_L,p_k,q_R)=(0,0,0),(0,1,1),(1,0,1),(1,1,0)$};
\end{tikzpicture}
\caption{An even MPS tensor: its three parities add up to zero.}
\label{fig:crossing-sign-even}
\end{subfigure}

\medskip
\begin{subfigure}{\linewidth}\centering
\begin{tikzpicture}[tn]
 \foreach \k in {0,1,2,3}{
   \node[tens] (f\k) at (1.85*\k,0) {$A^{[\k]}$};
   \draw[leg] (f\k.south) -- (1.85*\k,-1.55) node[slab] {$p_\k$};}
 \tnbonds{f}{1/{$q_1$}/leg,2/{$q_2$}/leg,3/{$q_3$}/leg}
 \draw[leg] (f3.east) -- (6.4,0);
 \node[actop] (g) at (-1.5,-0.95) {$c_3$};
 \draw[thick,Pantone158] (g.east) -- (5.0,-0.95) to[out=0,in=-90] (5.55,-0.6);
 \foreach \k in {0,1,2} {\fill[Pantone158] (1.85*\k,-0.95) circle (1.7pt);}
 \node[font=\scriptsize,Pantone158,anchor=west] at (6.0,-0.95) {$(-1)^{p_0+p_1+p_2}=(-1)^{q_3}$};
 \draw[brc] (5.55-0.48,0.42) -- (5.55+0.48,0.42) node[midway,above=3pt,note] {site $k=3$};
\end{tikzpicture}
\caption{The operator $c_3$ of \cref{eq:jw} acting on site $k=3$ passes the physical legs of
sites $0,\dots,k-1$ (orange dots); each odd one gives a minus sign.}
\label{fig:crossing-sign-chain}
\end{subfigure}
\caption{Parity in any fermionic MPS of a state or of an operator. Rule (a) fixes the bond parities along the chain
(\cref{eq:prefix-parity}), so in (b) the product of the signs is the parity $q_k$ of the bond in
front of the site: the Jordan--Wigner string of \cref{eq:jw} is read off one bond instead of the
whole chain.}
\label{fig:crossing-sign}
\end{figure*}

\Cref{fig:crossing-sign} draws the parity rules of \cref{sec:fermionic-tn}, \cref{fig:workflow-tree} the steps of one gate update and \cref{alg:long-gate} the whole long-range gate.

\begin{figure}[htbp]
\centering
\begin{tikzpicture}[font=\footnotesize, node distance=3.2mm,
 box/.style={draw=Pantone540,thick,fill=Pantone540!6,rounded corners=2pt,align=flush center},
 stage/.style={box,text width=6.5cm,align=flush left,minimum height=0.6cm},
 flow/.style={-{Latex[length=2.2mm,width=1.6mm]},thick},
 lab/.style={font=\scriptsize,inner sep=2pt}]
\node[box,text width=6.5cm] (root)
 {For every gate of every Trotter step, on the interval of its string:};
\node[stage,below=of root] (s1)
 {(i)\ QR: make the tensors outside the gate's interval isometric};
\node[stage,below=of s1] (s2)
 {(ii)\ string actions, with the signs read at the two endpoints: $R_mO$, and in real time also $OR_m$ and $R_mOR_m$};
\node[stage,below=of s2] (s3)
 {(iii)\ add the weighted branches: two for thermal, four for real time};
\node[stage,below=of s3] (s4)
 {(iv)\ SVD on every cut of the interval, within $\epsilon$ and $\chi_{\max}$};
\node[box,text width=4.2cm,below=of s4] (done) {gate applied and compressed; next gate};
\node[box,text width=6.5cm,below=6mm of done] (out)
 {After the last step: read out selected coefficients and observables};
\draw[flow] (root) -- (s1);
\draw[flow] (s1) -- (s2);
\draw[flow] (s2) -- (s3);
\draw[flow] (s3) -- (s4);
\draw[flow] (s4) -- (done);
\draw[flow] (done.south) -- (out.north);
\end{tikzpicture}
\caption{One gate update. Its interval runs from the tensor containing the first Majorana of the string to the one containing the last. Steps (i)--(iv) are repeated for every gate of every Trotter step; the coefficients are read out once, after the last step.}
\label{fig:workflow-tree}
\end{figure}
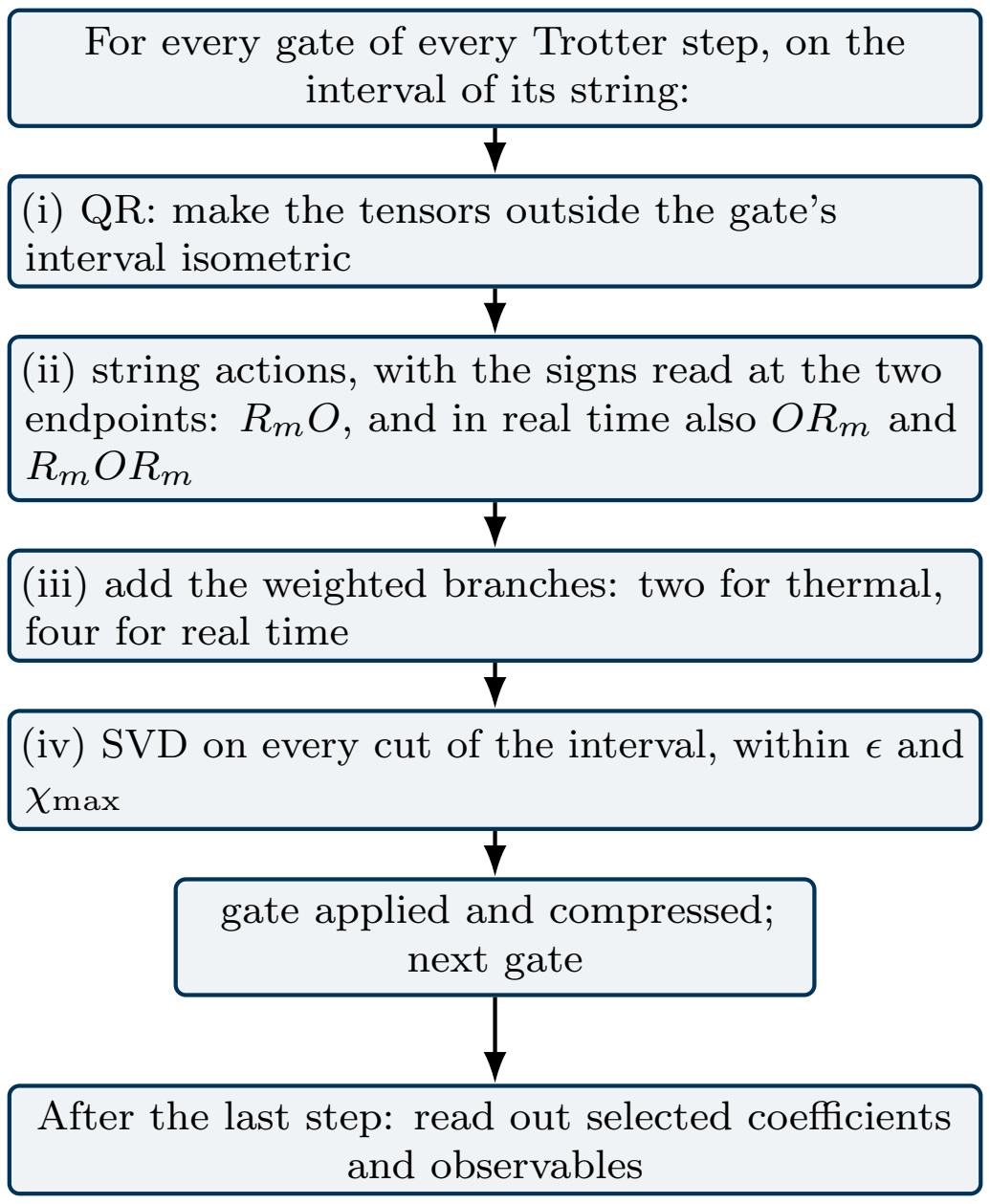

\begin{figure*}[t]
\captionsetup{hypcap=false}
\setlength{\columnwidth}{\textwidth}
\begin{algorithm}[H]
\caption{One long-range gate on the block-sparse MPS}
\label{alg:long-gate}
\begin{algorithmic}[1]
\Require charge-block MPS of $O$, even generator mask $m$, angle $\theta$, thermal or real time, cutoff $\epsilon$, maximum bond dimension $\chi_{\max}$
\State $[i,j]\gets$ the first and last site that $m$ touches
\State make the tensors outside $[i,j]$ isometric
\State $O_L\gets R_mO$ by \cref{alg:string} \Comment{shares every untouched array with $O$}
\If{thermal}
  \State branches $(O,O_L)$ with weights $(\cosh\theta,\,-\sinh\theta/\phi(m))$
\Else
  \State $O_R\gets OR_m$, \ $O_{LR}\gets O_LR_m$, \ $c\gets\cos\theta$, \ $s\gets\sin\theta$
  \State branches $(O,O_{LR},O_L,O_R)$ with weights $(c^2,\,s^2/\phi(m)^2,\,\ii cs/\phi(m),\,-\ii cs/\phi(m))$
\EndIf
\State $O'\gets$ direct sum of the branches on $[i,j]$ \Comment{the weights enter at site $i$ only}
\State QR leftwards from site $j$ down to site $i+1$ \Comment{the interval is now right-canonical}
\For{$k=i,\dots,j-1$} \Comment{one compression per cut}
  \For{$q=0,1$}
    \State $U_q,\sigma_q,V_q^\dagger\gets\operatorname{svd}(B_q)$, with $B_q$ the blocks of $A^{[k]}$ with outgoing charge $q$, stacked
  \EndFor
  \State combine $\sigma_0$ and $\sigma_1$ and choose $r$ by \cref{eq:cumulative-truncation} \Comment{one $\epsilon$ and one $\chi_{\max}$ per cut}
  \State $r_q\gets$ the number of kept values from sector $q$
  \State $A^{[k]}\gets$ the first $r_q$ columns of each $U_q$, reshaped back, and $\Sigma_qV_q^\dagger$ goes into $A^{[k+1]}$
\EndFor
\State \Return $O'$, with its center at site $j$
\end{algorithmic}
\end{algorithm}
\end{figure*}

\paragraph{Charge blocks:}
To see how these blocks arise, take a dense tensor of shape $(\chi_k,4,\chi_{k+1})$ and sort both bond indices by charge. For an even label only blocks with $q_R=q_L$ can be nonzero, whereas for an odd label only those with $q_R\neq q_L$ can be nonzero (\cref{fig:charge-blocks-dense}). We store each site as a map from the four allowed keys $(q_L,p,q_R)$ to their block arrays, and each bond as a map from charge $q$ to its sector dimension $d_k(q)$ (\cref{fig:charge-blocks-dict}):
\begin{equation}
 \begin{gathered}
 \texttt{sites}[k]=\bigl\{(q_L,p,q_R)\mapsto A^{[k]}_{q_L,p,q_R}\ :\ q_R=q_L\oplus p\bigr\},\\
 A^{[k]}_{q_L,p,q_R}\in\mathbb C^{d_k(q_L)\times\frac d2\times d_{k+1}(q_R)},\\
 \texttt{bond\_dims}[k]=\bigl\{q\mapsto d_k(q)\bigr\}.
 \end{gathered}
 \label{eq:block-dictionary}
\end{equation}
The dense tensor is recovered by placing each block at its charges, with $u(s)$ giving the position of label $s$ within its parity:
\begin{equation}
 \begin{gathered}
 A^{[k]}_{(q_L,a),s,(q_R,b)}=
 \begin{cases}
 \bigl(A^{[k]}_{q_L,p(s),q_R}\bigr)_{a,u(s),b}, & q_R=q_L\oplus p(s),\\
 0, & \text{otherwise,}
 \end{cases}\\
 u(0)=u(1)=0,\quad u(3)=u(2)=1 .
 \end{gathered}
 \label{eq:dense-from-blocks}
\end{equation}

\begin{figure*}[tbp]
\centering
\begin{subfigure}{\linewidth}\centering
\begin{tikzpicture}[tn,x=1cm,y=1cm]
 \foreach \j/\p/\firstop/\secondop in {0/0/{\id}/{\g_{2k}\g_{2k+1}},1/1/{\g_{2k}}/{\g_{2k+1}}}{
  \begin{scope}[shift={(5.2*\j,0)}]
   \ifnum\p=0
     \fill[Pantone283!45] (0,0.9) rectangle (0.7,1.5);
     \fill[Pantone283!45] (0.7,0) rectangle (1.7,0.9);
     \node[font=\tiny] at (1.2,1.2) {$0$}; \node[font=\tiny] at (0.35,0.45) {$0$};
   \else
     \fill[Pantone158!35] (0.7,0.9) rectangle (1.7,1.5);
     \fill[Pantone158!35] (0,0) rectangle (0.7,0.9);
     \node[font=\tiny] at (0.35,1.2) {$0$}; \node[font=\tiny] at (1.2,0.45) {$0$};
   \fi
   \draw[Pantone540,thick] (0,0) rectangle (1.7,1.5);
   \draw[Pantone540] (0.7,0) -- (0.7,1.5) (0,0.9) -- (1.7,0.9);
   \node[font=\tiny,left] at (0,1.2) {$q_L{=}0$}; \node[font=\tiny,left] at (0,0.45) {$q_L{=}1$};
   \node[font=\tiny,above] at (0.35,1.5) {$0$}; \node[font=\tiny,above] at (1.2,1.5) {$1$};
   \node[font=\scriptsize,align=center,below=3pt] at (0.85,0)
     {$p=\p$\\[2pt] $u=0:\ \firstop \qquad u=1:\ \secondop$};
  \end{scope}}
 \node[note] at (0.85,1.95) {columns: $q_R$};
 \node[note] at (6.05,1.95) {columns: $q_R$};
 \node[tens] (A) at (3.45,3.05) {$A^{[k]}$};
 \draw[leg] (A.west) -- ++(-1.2,0) node[qlab,left=1pt] {$\alpha=(q_L,a)$};
 \draw[leg] (A.east) -- ++(1.2,0) node[qlab,right=1pt] {$\alpha'=(q_R,b)$};
 \draw[leg] (A.south) -- ++(0,-0.3) node[slab] {$s=(p,u)$};
\end{tikzpicture}
\caption{Allowed blocks of the dense tensor $A^{[k]}_{\alpha,s,\alpha'}$, with rows and columns
sorted by bond charge. For $p=0$ the allowed blocks have $q_R=q_L$; for $p=1$ they have
$q_R\neq q_L$. The two slots $u$ at a given parity have the same pattern of allowed blocks,
but can have different entries.}
\label{fig:charge-blocks-dense}
\end{subfigure}

\medskip
\begin{subfigure}{\linewidth}\centering
\begin{tikzpicture}[tn]
 \node[draw=Pantone540,thick,fill=Pantone283!12,rounded corners=2pt,align=left,font=\small,inner sep=5pt] (d) at (0,0) {%
  $\texttt{sites}[k]=\{$\\[1pt]
  \quad$(0,0,0)\mapsto$ array of shape $(d_k(0),2,d_{k+1}(0))$, labels $(\id,\ \g_{2k}\g_{2k+1})$\\
  \quad$(1,0,1)\mapsto$ array of shape $(d_k(1),2,d_{k+1}(1))$, labels $(\id,\ \g_{2k}\g_{2k+1})$\\
  \quad$(0,1,1)\mapsto$ array of shape $(d_k(0),2,d_{k+1}(1))$, labels $(\g_{2k},\ \g_{2k+1})$\\
  \quad$(1,1,0)\mapsto$ array of shape $(d_k(1),2,d_{k+1}(0))$, labels $(\g_{2k},\ \g_{2k+1})$\ \ $\}$\\[2pt]
  $\texttt{bond\_dims}[k]=\{0\mapsto d_k(0),\ 1\mapsto d_k(1)\}$};
\end{tikzpicture}
\caption{Stored block-sparse representation: the allowed blocks, keyed by $(q_L,p,q_R)$ with
$q_R=q_L\oplus p$, and the sector dimensions of each bond. The middle index of a block picks one of the
two labels of its parity.}
\label{fig:charge-blocks-dict}
\end{subfigure}
\caption{One site tensor of the block-sparse MPS ($d=4$). The bond index $\alpha$ is a pair
$(q,a)$ of a charge and a position $a<d_k(q)$ inside that charge, and $\chi_k=d_k(0)+d_k(1)$.}
\label{fig:charge-blocks}
\end{figure*}

\paragraph{One Majorana on the blocks:}
For $\g_a$ on tensor $k$ ($a=2k$ or $2k+1$) acting from the left,
\begin{equation}
 \begin{gathered}
 \bigl(\g_aO\bigr)^{[k]}_{q_L,\,p\oplus1,\,q_R\oplus1}(\cdot,u',\cdot)=(-1)^{q_L}\,\sigma_a(u)\,A^{[k]}_{q_L,p,q_R}(\cdot,u,\cdot),\\
 \bigl(\g_aO\bigr)^{[k']}_{q_L\oplus1,\,p,\,q_R\oplus1}=A^{[k']}_{q_L,p,q_R}\quad(k'>k).
 \end{gathered}
 \label{eq:majorana-on-blocks}
\end{equation}
The position map $u\mapsto u'$ and local sign $\sigma_a(u)$ are tabulated in \cref{fig:majorana-action-local}: $\g_{2k}$ keeps $u$ unchanged, whereas $\g_{2k+1}$ swaps it with $\sigma=-1$ when $\g_{2k}$ is present.
From the right the roles reverse, with $\g_{2k}$ passing $\g_{2k+1}$.
\Cref{fig:majorana-action} shows the local table of \cref{eq:majorana-on-blocks} and its effect along the chain.

\begin{figure*}[tbp]
\centering
\begin{subfigure}{0.48\linewidth}\centering
\begin{tikzpicture}[tn,
  slot/.style={draw=Pantone540,thick,rounded corners=1.5pt,minimum width=1.12cm,minimum height=0.46cm,font=\scriptsize,inner sep=1pt}]
 \foreach \col/\x/\lbl in {0/0/{$\g_{2k}$},1/3.45/{$\g_{2k+1}$}}{
  \node[font=\scriptsize] at (\x+0.82,1.2) {\lbl\ from the left};
  \node[slot,fill=Pantone283!35] (e0\col) at (\x,0.6) {$\id$};
  \node[slot,fill=Pantone283!35] (e1\col) at (\x,0) {$\g_{2k}\g_{2k+1}$};
  \node[slot,fill=Pantone158!30] (o0\col) at (\x+1.65,0.6) {$\g_{2k}$};
  \node[slot,fill=Pantone158!30] (o1\col) at (\x+1.65,0) {$\g_{2k+1}$};}
 \draw[move,Pantone540] (e00.east) -- node[above,font=\tiny] {$+$} (o00.west);
 \draw[move,Pantone540] (e10.east) -- node[below,font=\tiny] {$+$} (o10.west);
 \draw[move,Pantone540] (e01.east) -- node[pos=0.25,above,font=\tiny] {$+$} (o11.west);
 \draw[move,Pantone540] (e11.east) -- node[pos=0.25,below,font=\tiny] {$-$} (o01.west);
 \node[note] at (0.82,-0.6) {positions kept};
 \node[note] at (4.27,-0.6) {positions swapped};
\end{tikzpicture}
\caption{The local table, from an even block to an odd one (odd to even is the inverse map,
with the same signs on the way back).}
\label{fig:majorana-action-local}
\end{subfigure}\hfill
\begin{subfigure}{0.5\linewidth}\centering
\begin{tikzpicture}[tn]
 \node[lefti] (t0) at (0,0) {$A^{[k-1]}$};
 \node[tens,fill=Pantone158!20] (t1) at (2.45,0) {$A^{[k]}$};
 \node[ghost] (t2) at (4.9,0) {$A^{[k+1]}$};
 \draw[leg] (t0) -- node[qlab] {$q_k$} (t1) (t1) -- node[qlab] {$q_{k+1}$} (t2) (t2) -- (5.8,0);
 \draw[leg] (-0.9,0) -- (t0);
 \foreach \n in {t0,t1,t2} {\draw[leg] (\n.south) -- ++(0,-0.3);}
 \node[actop] (g) at (2.45,1.05) {$\g_a$, sign $(-1)^{q_k}$};
 \draw[move] (g.south) -- (t1.north);
 \node[note] at (0,-0.85) {unchanged};
 \node[note,font=\tiny] at (2.45,-0.85) {$(q_L,p,q_R)$\\$\to(q_L,p{\oplus}1,q_R{\oplus}1)$};
 \node[note,font=\tiny] at (4.9,-0.85) {$(q_L,p,q_R)$\\$\to(q_L{\oplus}1,p,q_R{\oplus}1)$};
\end{tikzpicture}
\caption{On the chain: the sign comes from the bond in front of the tensor, the block moves to the
other parity, and every later tensor only gets new keys.}
\label{fig:majorana-action-chain}
\end{subfigure}
\caption{One Majorana $\g_a$ acting from the left on a block-sparse MPS, with $a=2k$ or $2k+1$.
The arrows are the action on one local label; the numerical arrays are copied with these signs, and no
other tensor's arrays change.}
\label{fig:majorana-action}
\end{figure*}

\Cref{alg:string} summarizes the action of one raw string, reading each Majorana's crossing sign from the bond charges before it acts; \cref{sec:six-tensors} works through an example.

\begin{figure*}[t]
\captionsetup{hypcap=false}
\setlength{\columnwidth}{\textwidth}
\begin{algorithm}[H]
\caption{Raw string action with endpoint signs}
\label{alg:string}
\begin{algorithmic}[1]
\Require charge-block MPS of $O$, mask $m$, side (left or right)
\Ensure $R_mO$ for the left side, $OR_m$ for the right side
\For{each $\g_a$ in $m$, descending on the left, ascending on the right} \Comment{nearest to $O$ first}
  \State $k\gets\lfloor a/2\rfloor$ ($\lfloor a/4\rfloor$ for $d=16$), and $Q\gets$ the current total parity
  \For{each block $(q_k,p,q_{k+1})$ of $A^{[k]}$}
    \State $\eta\gets(-1)^{q_k}$ on the left, $(-1)^{Q\oplus q_{k+1}}$ on the right \Comment{old charges, before this action}
    \State multiply each local label by $\g_a$ from that side, times the table sign and $\eta$
    \State store the block under $(q_k,\,p\oplus1,\,q_{k+1}\oplus1)$
  \EndFor
  \State flip the charge label of every cut after site $k$ and $Q$ \Comment{later block becomes $(q_L\oplus1, p, q_R\oplus1)$; no array copies needed}
\EndFor
\end{algorithmic}
\end{algorithm}
\end{figure*}

\paragraph{Offsets of the direct sum:}
Adding the branches is exact, with compression afterwards (\cref{sec:truncation}).
With sector offsets $o_{k,b}(q)=\sum_{b'<b}d_{k,b'}(q)$ at cut $k$, the branch blocks sit block-diagonally as
\begin{equation}
\begin{gathered}
d'_k(q)=\sum_b d_{k,b}(q),\\
\bigl(A'^{[k]}_{q_L,p,q_R}\bigr)_{o_{k,b}(q_L)+\alpha,\;u,\;o_{k+1,b}(q_R)+\alpha'}\\
 =\bigl(A^{[k]}_{b;\,q_L,p,q_R}\bigr)_{\alpha,u,\beta}
 \quad(i<k<j).
\end{gathered}
\label{eq:direct-sum-sector}
\end{equation}
All other entries of the combined block are zero.
At $k=i$ the row offset is omitted and the block is multiplied by $w_b$; at $k=j$ the column offset is omitted.
Because a row of blocks times block-diagonal matrices times a column produces no cross terms, contracting the interval recovers the weighted sum,
\begin{equation}
\begin{gathered}
A'^{[i]}_{s_i}A'^{[i+1]}_{s_{i+1}}\cdots A'^{[j]}_{s_j}
 =\sum_b w_b\,A^{[i]}_{b,s_i}A^{[i+1]}_{b,s_{i+1}}\cdots A^{[j]}_{b,s_j},\\
\chi'_k=\sum_b\chi_{k,b}\leq b_{\max}\,\chi_k\quad(i<k\leq j),
\end{gathered}
\label{eq:direct-sum-contracts}
\end{equation}
with $b_{\max}=2$ (thermal) or 4 (real time).
\Cref{fig:direct-sum-sector} shows all four real-time branches in one direct sum.

\begin{figure*}[tbp]
\centering
\begin{tikzpicture}[tn,x=1cm,y=1cm]
 \begin{scope}[shift={(0,0)}]
  \foreach \b/\c in {0/Pantone283!50,1/Pantone158!40,2/Pantone383!45,3/MediumGray!35}{
    \fill[\c] (0.55*\b,0) rectangle (0.55*\b+0.55,0.55);}
  \draw[Pantone540,thick] (0,0) rectangle (2.2,0.55);
  \foreach \b in {1,2,3} {\draw[Pantone540] (0.55*\b,0) -- (0.55*\b,0.55);}
  \foreach \b/\w in {0/{$w_1$},1/{$w_2$},2/{$w_3$},3/{$w_4$}} {\node[font=\tiny] at (0.55*\b+0.275,0.275) {\w};}
  \node[note,below] at (1.1,-0.05) {first tensor, $A'^{[i]}$\\one row, weights here};
 \end{scope}
 \begin{scope}[shift={(3.4,-0.85)}]
  \foreach \b/\c in {0/Pantone283!50,1/Pantone158!40,2/Pantone383!45,3/MediumGray!35}{
    \fill[\c] (0.55*\b,1.65-0.55*\b) rectangle (0.55*\b+0.55,2.2-0.55*\b);}
  \draw[Pantone540,thick] (0,0) rectangle (2.2,2.2);
  \foreach \b in {1,2,3} {\draw[Pantone540!50] (0.55*\b,0) -- (0.55*\b,2.2) (0,0.55*\b) -- (2.2,0.55*\b);}
  \node[note,below] at (1.1,-0.05) {inner tensor, $A'^{[k]}$\\block diagonal};
 \end{scope}
 \begin{scope}[shift={(6.8,-0.85)}]
  \foreach \b/\c in {0/Pantone283!50,1/Pantone158!40,2/Pantone383!45,3/MediumGray!35}{
    \fill[\c] (0,1.65-0.55*\b) rectangle (0.55,2.2-0.55*\b);}
  \draw[Pantone540,thick] (0,0) rectangle (0.55,2.2);
  \foreach \b in {1,2,3} {\draw[Pantone540] (0,0.55*\b) -- (0.55,0.55*\b);}
  \node[note,below] at (0.275,-0.05) {last tensor, $A'^{[j]}$\\one column};
 \end{scope}
 \foreach \b/\c/\lab in {0/Pantone283!50/{$O$},1/Pantone158!40/{$R_mOR_m$},2/Pantone383!45/{$R_mO$},3/MediumGray!35/{$OR_m$}}{
   \fill[\c] (8.7,1.2-0.5*\b) rectangle (9.05,1.5-0.5*\b);
   \node[anchor=west,font=\scriptsize] at (9.1,1.35-0.5*\b) {\lab};}
\end{tikzpicture}
\caption{The direct sum of four real-time branches for one fixed key $(q_L,p,q_R)$ and one
local label. Each color is the same block of one branch. Rows of the inner tensor follow the
incoming bond and columns are the outgoing one. A sector of an inner bond grows from $d_k(q)$ of one branch
to $\sum_bd_{k,b}(q)$. Multiplying along the chain (a row times block-diagonal matrices times a
column) gives the weighted sum of the four branches and no mixed terms.}
\label{fig:direct-sum-sector}
\end{figure*}

\paragraph{Reshaping and QR:}
Factorizing individual three-leg blocks separately fails because both blocks entering the same outgoing charge $q$ on bond $k+1$ must share a single right basis $V_q^\dagger$. A rightward move therefore fixes the outgoing charge $q$ and stacks every compatible reshaped block with its incoming bond and physical label as rows:
\begin{equation}
\begin{gathered}
B_q=\begin{pmatrix}A_{0,q,q}\\A_{1,1\oplus q,q}\end{pmatrix}
 \in\mathbb C^{(d/2)[d_k(0)+d_k(1)]\times d_{k+1}(q)},\\
B_q=U_q\Sigma_q V_q^\dagger.
\end{gathered}
\end{equation}
Missing sectors have dimension zero.
After factorization, the rows of $U_q$ originating from $A_{0,q,q}$ and $A_{1,1\oplus q,q}$ are reshaped back into those two blocks.
A leftward move instead fixes the incoming charge and concatenates the compatible blocks horizontally:
\begin{equation}
 \begin{gathered}
 B_q^{\mathrm{row}}=\begin{bmatrix}
 \operatorname{reshape} A_{q,0,q}&
 \operatorname{reshape} A_{q,1,q\oplus1}
 \end{bmatrix},\\
 B_q^{\mathrm{row}}\in\mathbb C^{d_k(q)\times(d/2)[d_{k+1}(0)+d_{k+1}(1)]}.
 \end{gathered}
\end{equation}

A rightward gauge move factors $B_q=Q_qR_q$, leaves the reshaped $Q_q$ at site $k$, and contracts $R_q$ into site $k+1$. A leftward move factors the horizontally stacked matrix $B_q^{\mathrm{row}}$ as
\begin{equation}
 (B_q^{\mathrm{row}})^\dagger=Q_qR_q,\qquad B_q^{\mathrm{row}}=R_q^\dagger Q_q^\dagger,
\end{equation}
leaving the row isometry $Q_q^\dagger$ at site $k$ and passing $R_q^\dagger$ to the left. Because QR applies no numerical cutoff and never mixes the two charges, the block structure survives every gauge move.

Because the QR sweep has made every tensor after the cut right-isometric, the SVD needs only $B_q$ of the tensor before it; the retained columns of $U_q$ become the new left-isometric tensor while $\Sigma_qV_q^\dagger$ moves one step to the right:
\begin{equation}
\begin{gathered}
A^{[k]}_{q_L,\,q_L\oplus q,\,q}\leftarrow \text{rows of }U_q\text{ from }q_L,\\
A^{[k+1]}_{q,p,q\oplus p}\leftarrow \Sigma_qV_q^\dagger\,A^{[k+1]}_{q,p,q\oplus p},
\end{gathered}
\label{eq:sweep-step}
\end{equation}
which is \cref{fig:sector-svd} applied once per cut from $i$ to $j-1$.

\paragraph{Following the charge sequence in a readout:}

In the block-sparse MPS, the physical labels of a mask fix all local parities $p_k$ and hence the entire prefix-charge sequence $q_k$.
After the time loop, readout therefore touches only one block per site while summing over the indices inside each charge sector:
\begin{equation}
\begin{gathered}
v^{[0]}=(1),\\
v^{[k+1]}=v^{[k]}A^{[k]}_{q_k,p_k,q_{k+1}}(\,\cdot\,,u_k,\,\cdot\,),\\
c_m=\phi(m)\,v^{[L]}_1.
\end{gathered}
\end{equation}
For the string of \cref{fig:mask-labels}, these are the blocks $(0,0,0)$, $(0,1,1)$, $(1,0,1)$, and $(1,1,0)$, followed by the phase conversion of \cref{eq:extract-phase}.

\begin{table*}[tbp]
\centering\small
\renewcommand{\arraystretch}{1.2}
\begin{tabular}{L{5.0cm}L{3.3cm}L{4.9cm}}
\toprule
Operation & Cost & Where it comes from\\
\midrule
Move the center by one site & $\mathcal{O}(d\chi^3)$ & QR of a $(d\chi)\times\chi$ matrix\\
One Majorana on a block-sparse tensor & $\mathcal{O}(d\chi^2)$ & one pass over the blocks of one site; later sites are only relabeled\\
Long-range gate & $\mathcal{O}(\ell\,d\,b^3\chi^3)$ & each of $\ell$ cuts a sector QR with both bonds of size $b\chi$ (the $b^3$) then an SVD with one bond back at $\chi$\\
Dictionary gate & $\mathcal{O}(n)$, pruning up to $\mathcal{O}(n\log n)$ & one string product per stored string; sorting the coefficients below $\epsilon$\\
Selected coefficient & MPS $\mathcal{O}(L\chi^2)$, dictionary $\mathcal{O}(1)$ & one vector--matrix product per tensor (\cref{eq:selected-readout}); one lookup\\
Storage & MPS $\sum_kd\,\chi_k\chi_{k+1}$, half with charge blocks; dictionary $n$ & \cref{eq:graded-storage}\\
\bottomrule
\end{tabular}
\caption{Leading costs of the main operations, from the array shapes. $d$ is 4 or 16,
$\chi$ the largest bond involved, $\ell$ the cuts a long-range gate spans, $b$ its
branches (2 thermal, 4 real time), and $n$ the number of dictionary strings. These are the numerical kernels. In addition, each long-range gate copies the state first and relabels the charges of the later sites.}
\label{tab:costs}
\end{table*}

\begin{figure*}[tbp]
\centering
\begin{subfigure}{0.5\linewidth}\centering
\begin{tikzpicture}[tn]
 \fill[Pantone283!45] (0,0.9) rectangle (1.4,1.8);
 \fill[Pantone158!35] (0,0) rectangle (1.4,0.9);
 \draw[Pantone540,thick] (0,0) rectangle (1.4,1.8); \draw[Pantone540] (0,0.9) -- (1.4,0.9);
 \node[font=\tiny,align=center] at (0.7,1.35) {$A_{0,q,q}$};
 \node[font=\tiny,align=center] at (0.7,0.45) {$A_{1,q\oplus1,q}$};
 \node[font=\scriptsize] at (0.7,2.1) {$B_q$};
 \node[font=\tiny,left,align=right] at (0,1.35) {$2d_k(0)$\\rows};
 \node[font=\tiny,left,align=right] at (0,0.45) {$2d_k(1)$\\rows};
 \node[font=\tiny,below] at (0.7,0) {$d_{k+1}(q)$ columns};
 \node[font=\small] at (1.8,0.9) {$=$};
 \draw[Pantone540,thick,fill=Pantone383!30] (2.15,0) rectangle (2.95,1.8); \node[font=\scriptsize] at (2.55,0.9) {$U_q$};
 \draw[Pantone540,thick,fill=white] (3.1,0.5) rectangle (3.9,1.3); \node[font=\scriptsize] at (3.5,0.9) {$\Sigma_q$};
 \draw[Pantone540,thick,fill=Pantone158!20] (4.05,0.5) rectangle (4.85,1.3); \node[font=\scriptsize] at (4.45,0.9) {$V_q^\dagger$};
\end{tikzpicture}
\caption{For $d=4$, both blocks that end in charge $q$ are stacked into one matrix and share one $V_q^\dagger$.}
\label{fig:sector-svd-fold}
\end{subfigure}\hfill
\begin{subfigure}{0.46\linewidth}\centering
\begin{tikzpicture}[tn,x=0.42cm,y=1cm]
 \foreach \i/\h/\q in {0/1.6/0,1/1.25/1,2/0.9/0,3/0.62/0,4/0.4/1,5/0.24/1,6/0.13/0,7/0.07/1}{
   \ifnum\q=0 \fill[Pantone283!70] (\i,0) rectangle (\i+0.8,\h);
   \else \fill[Pantone158!60] (\i,0) rectangle (\i+0.8,\h); \fi}
 \draw[MediumGray] (-0.2,0) -- (8.2,0);
 \draw[dashed,thick,Pantone540] (5.9,-0.1) -- (5.9,1.75);
 \node[note,anchor=west] at (6.0,1.2) {dropped:\\$\sum\sigma^2\le\epsilon^2$};
 \node[note] at (2.9,-0.35) {kept, $r_0+r_1\le\chi_{\max}$};
 \fill[Pantone283!70] (0,2.05) rectangle (0.6,2.25); \node[anchor=west,font=\tiny] at (0.7,2.15) {$q=0$};
 \fill[Pantone158!60] (3.5,2.05) rectangle (4.1,2.25); \node[anchor=west,font=\tiny] at (4.2,2.15) {$q=1$};
\end{tikzpicture}
\caption{The singular values of both charges are sorted together (schematic). One cutoff decides
how many of each charge stay.}
\label{fig:sector-svd-pool}
\end{subfigure}
\caption{The SVD at one cut of the interval. The two charges are factorized separately but
truncated together.}
\label{fig:sector-svd}
\end{figure*}

\section{The explicit parity string}
\label{app:parity-mpo}

This appendix records the explicit parity-string representation retained as intuition and as a numerical control; the endpoint computation of \cref{sec:gates-long} gives the same uncompressed action without multiplying $\Pi$ into each crossed numerical block.

For one spinless site $k$, the local raw basis of \cref{eq:local-raw-basis} and local operator parity \eqref{eq:local-operator-parity} define the diagonal parity matrix
\begin{equation}
\Pi
=
\operatorname{diag}\left(1,-1,-1,1\right),
\label{eq:local-parity-matrix}
\end{equation}
which multiplies each local basis state by $(-1)^{p(s)}$.

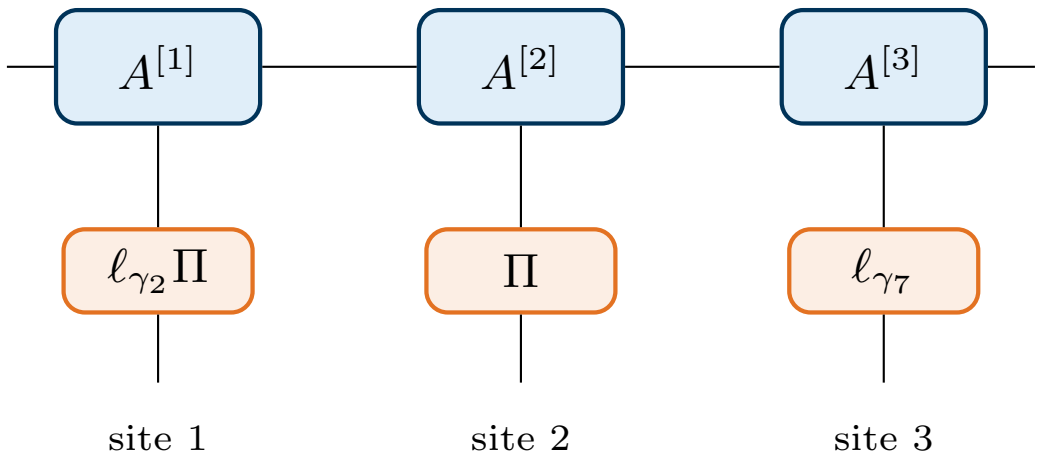
\begin{figure*}[tbp]
\centering
\begin{tikzpicture}[baseline=(current bounding box.center),
 sitebox/.style={draw=Pantone540,thick,rounded corners,minimum width=1.35cm,minimum height=0.75cm,fill=Pantone283!30},
 opbox/.style={draw=Pantone158,thick,rounded corners,minimum width=1.25cm,minimum height=0.55cm,fill=Pantone158!12}]
    \node[sitebox] (A1) at (0,0) {$A^{[1]}$};
    \node[sitebox] (A2) at (2.4,0) {$A^{[2]}$};
    \node[sitebox] (A3) at (4.8,0) {$A^{[3]}$};
    \draw (-1.0,0) -- (A1);
    \draw (A1) -- (A2);
    \draw (A2) -- (A3);
    \draw (A3) -- (5.8,0);
    \node[opbox] (O1) at (0,-1.35) {$\ell_{\g_2}\Pi$};
    \node[opbox] (O2) at (2.4,-1.35) {$\Pi$};
    \node[opbox] (O3) at (4.8,-1.35) {$\ell_{\g_7}$};
    \foreach \k in {1,2,3} {
      \draw (A\k.south) -- (O\k.north);
      \draw (O\k.south) -- ++(0,-0.45);
    }
    \node[font=\scriptsize] at (0,-2.45) {site $1$};
    \node[font=\scriptsize] at (2.4,-2.45) {site $2$};
    \node[font=\scriptsize] at (4.8,-2.45) {site $3$};
\end{tikzpicture}
\caption{Parity-aware long-range action for the string $\g_2\g_7$. Lines are tensor
indices, and each orange box is a local matrix applied to the physical index of its
site. The intermediate tensor is acted on by the diagonal parity matrix $\Pi$, giving
each basis component the sign set by its local operator parity.}
\label{fig:parity-aware-mpo}
\end{figure*}

Let $\ell_a$ denote the local left matrix for multiplication by the endpoint Majorana $\g_a$ in the four-dimensional local operator basis. For $i<j$, the long-range left action of $\g_{2i}\g_{2j+1}$ takes the parity-string form
\begin{equation}
S_{ij}^{(2i,2j+1)}
=
\left(\ell_{2i}\Pi\right)^{[i]}
\otimes
\Pi^{[i+1]}
\otimes\cdots\otimes
\Pi^{[j-1]}
\otimes
\ell_{2j+1}^{[j]}.
\label{eq:parity-aware-string-mpo}
\end{equation}
Here $\Pi$ on the intermediate sites supplies the sign from moving the right endpoint Majorana past the operator content on those sites, while $\Pi$ on the left endpoint accounts for moving it past the operator content on site $i$ before local left multiplication by $\g_{2i}$. Equivalent sign conventions can shift endpoint signs, but intermediate parity dependence cannot be omitted (\cref{fig:parity-aware-mpo}).

\section{Example of one gate on six tensors}
\label{sec:six-tensors}

This section works through \cref{alg:long-gate} for the gate of \cref{fig:one-gate-story}, with one tensor outside each end of the interval to show how local signs and bond charges update.

\paragraph{Setup:}
Six tensors with $d=4$ hold $\g_0,\dots,\g_{11}$, two per tensor.
The operator, gate, and angle are
\begin{equation}
\begin{gathered}
O=\g_4\g_8,\\
M=\ii\,\g_2\g_9=\ii R_m,\quad m=2^2+2^9,\\
\theta=0.1 .
\end{gathered}
\end{equation}
By \cref{eq:thermal-branches},
\begin{equation}
 \begin{aligned}
 e^{-\theta M}O&=\cosh\theta\,\g_4\g_8-\sinh\theta\,(\ii\g_2\g_9)\g_4\g_8\\
 &=\cosh\theta\,\g_4\g_8-\ii\sinh\theta\,\g_2\g_4\g_8\g_9 ,
 \end{aligned}
 \label{eq:six-tensor-exact}
\end{equation}
since $\g_9$ passes $\g_4$ and $\g_8$ to reach its position.
The expected raw coefficients are $\cosh\theta=1.005004$ and $-\ii\sinh\theta=-0.100167\,\ii$.
The gate acts on tensor 1 ($\g_2$) and tensor 4 ($\g_9$), giving the interval $[1,4]$.

\begin{table}[tbp]
\centering\footnotesize
\renewcommand{\arraystretch}{1.15}
\setlength{\tabcolsep}{2.2pt}
\begin{tabular}{cllll}
\toprule
$k$ & $O$, step 0 & $R_mO$, (ii) & sum, (iii) & $O$, $R_mO$ at $k$\\
\midrule
0 & $(0,0,0)$ & $(0,0,0)$ & $(0,0,0)$ & $1$, $1$\\
1 & $(0,0,0)$ & $(0,1,1)$ & $(0,0,0)$, $(0,1,1)$ & $1$, $\g_2$\\
2 & $(0,1,1)$ & $(1,1,0)$ & $(0,1,1)$, $(1,1,0)$ & $\g_4$, $\g_4$\\
3 & $(1,0,1)$ & $(0,0,0)$ & $(1,0,1)$, $(0,0,0)$ & $1$, $1$\\
4 & $(1,1,0)$ & $(0,0,0)$ & $(1,1,0)$, $(0,0,0)$ & $\g_8$, $\g_8\g_9$\\
5 & $(0,0,0)$ & $(0,0,0)$ & $(0,0,0)$ & $1$, $1$\\
\midrule
$q_1,\dots,q_5$ & $0,0,1,1,0$ & $0,1,0,0,0$ & $0,\{0,1\}^{\times3},0$ &\\
\bottomrule
\end{tabular}
\caption{The block keys $(q_L,p,q_R)$ of each tensor $k$ in the six-tensor example, and the local operators of $O$ and $R_mO$ at $k$. Every block has
shape $(1,2,1)$ before the sum and after it, because the two branches land in different charges at
cuts 2--4.}
\label{tab:six-tensor-blocks}
\end{table}

\paragraph{Step 0, non-isometric initial gauge:}
$O$ is a single path of blocks with bond dimension one (\cref{tab:six-tensor-blocks}).
To illustrate step (i), we rescale $A^{[0]}$ by 2, $A^{[5]}$ by 3, and $A^{[1]}$ by $1/6$:
\begin{equation}
\begin{gathered}
A^{[0]}_{0,0,0}(1,\cdot,1)=(2,0),\\
A^{[5]}_{0,0,0}(1,\cdot,1)=(3,0),\\
2\cdot\tfrac16\cdot3=1 ,
\end{gathered}
\end{equation}
leaving the operator unchanged.

\paragraph{Step (i), QR outside the interval:}
Both outer slices become $(1,0)$. Tensor 1 absorbs $R=2$, taking its slice from $1/6$ to $1/3$, and tensor 4 absorbs $R^\dagger=3$.

\paragraph{Step (ii), the branch $R_mO$:}
The left action applies $\g_9$ first and then $\g_2$ (\cref{alg:string}). By \cref{eq:majorana-on-blocks},
\begin{equation}
\begin{gathered}
\g_9\ \text{on tensor 4}:\ (-1)^{q_4}\cdot(-1)=+1,\\
\g_2\ \text{on tensor 1}:\ (-1)^{q_1}\cdot(+1)=+1 ,
\end{gathered}
\end{equation}
where the second factor is the local sign: $\g_9$ passes $\g_8$ inside its tensor, whereas $\g_2$ meets the identity. Tensors 2 and 3 change only their charge keys.

\paragraph{Step (iii), the weighted sum:}
With $w=(\cosh\theta,\,-\ii\sinh\theta)$, the branches are summed by \cref{eq:direct-sum-sector}.
Outer blocks are taken once from $O$, boundary cuts 1 and 5 are shared, and only inner cuts receive offsets.
Here the two branches land in different charges at cuts 2, 3, and 4, so each sector keeps dimension one and the bond becomes $\chi=1+1$ (\cref{tab:six-tensor-blocks}).

\paragraph{Step (iv), compression:}
A QR sweep from tensor 4 down to tensor 2 makes the interval right-canonical, and each cut is then factorized as in \cref{fig:sector-svd}. At cuts 2, 3, and 4, the singular values across both charges are
\begin{equation}
\begin{gathered}
\sigma=1.005004\ \text{and}\ 0.100167,\\
\text{that is}\quad \cosh\theta\ \text{and}\ \sinh\theta,
\end{gathered}
\end{equation}
one per charge. These are the Schmidt values of \cref{eq:six-tensor-exact} at every inner cut because its two strings are orthonormal and differ on both sides of each cut; with $\epsilon=1\text{e-}12$, both stay.

\paragraph{Readout:}
Reading the two masks along their charge paths (\cref{app:block-details}) gives $1.005004$ for $\g_4\g_8$ and $-0.100167\,\ii$ for $\g_2\g_4\g_8\g_9$, matching \cref{eq:six-tensor-exact}.
Running the block-sparse gate update on the same operator reproduces both values.

\section{The two spinful layouts}
\label{app:spinful}

\paragraph{One tensor per mode ($d=4$):}
The chain has $2N$ tensors ordered as $(0{\uparrow},0{\downarrow},\allowbreak 1{\uparrow},1{\downarrow},\dots)$.
A spin-$\sigma$ hopping joins tensors $2i+\sigma$ and $2j+\sigma$ at doubled length $2(j-i)$, crossing both modes of every intermediate site plus the opposite-spin mode of site $i$ (spin up) or site $j$ (spin down).
On the 7-site hexagon, hopping lengths become 2, 4, and 6.

\paragraph{One tensor per site ($d=16$):}
The chain has $N$ tensors, with tensor $j$ holding all four Majoranas of site $j$ in the raw local basis
\begin{equation}
\begin{gathered}
R^{(j)}_s=\g_{4j}^{b_0}\g_{4j+1}^{b_1}\g_{4j+2}^{b_2}\g_{4j+3}^{b_3},\\
s=b_0+2b_1+4b_2+8b_3\in\{0,\dots,15\}.
\end{gathered}
\label{eq:local-basis-16}
\end{equation}
Because the local parity remains $p(s)=\operatorname{popcount}(s)\bmod2$ and half of the 16 labels are even, each allowed block has shape $(d_k(q_k),8,d_{k+1}(q_{k+1}))$ instead of $(d_k(q_k),2,d_{k+1}(q_{k+1}))$.

\begin{widetext}
\begin{center}\begin{minipage}{\textwidth}
\captionsetup{type=figure}
\centering
\begin{tikzpicture}[font=\small,
  tens/.style={draw=Pantone540,thick,rounded corners,minimum width=1.05cm,minimum height=0.62cm,fill=Pantone283!30},
  big/.style={tens,minimum width=1.6cm},
  uarc/.style={very thick,Pantone158},
  hup/.style={thick,Pantone300C},
  hdn/.style={thick,Pantone300C,dashed}]
 \node[anchor=west,font=\bfseries\small] at (-1.3,2.15) {$d=4$: one tensor per mode};
 \node[tens] (a) at (0,0) {$j{\uparrow}$};
 \node[tens] (b) at (1.8,0) {$j{\downarrow}$};
 \node[tens] (c) at (3.6,0) {$j'{\uparrow}$};
 \node[tens] (d) at (5.4,0) {$j'{\downarrow}$};
 \draw[Slate] (-0.9,0)--(a) (a)--(b) (b)--(c) (c)--(d) (d)--(6.3,0);
 \foreach \n/\lab in {a/{\g_{4j},\g_{4j+1}},b/{\g_{4j+2},\g_{4j+3}},c/{\g_{4j'},\g_{4j'+1}},d/{\g_{4j'+2},\g_{4j'+3}}}{
   \draw (\n.south)--++(0,-0.4) node[below,font=\scriptsize] {$\lab$};}
 \draw[uarc] (0.3,0.32) .. controls (0.3,0.75) and (1.5,0.75) .. (1.5,0.32);
 \node[Pantone158,font=\scriptsize] at (0.9,0.85) {$U$};
 \draw[hup] (-0.2,0.32) .. controls (-0.2,1.75) and (3.4,1.75) .. (3.4,0.32);
 \draw[hdn] (2.0,0.32) .. controls (2.0,1.75) and (5.6,1.75) .. (5.6,0.32);
 \node[Pantone300C,font=\scriptsize] at (1.6,1.62) {$t,\uparrow$};
 \node[Pantone300C,font=\scriptsize] at (4.6,1.62) {$t,\downarrow$};
 \node[draw,dashed,rounded corners,fit=(a)(b),inner sep=3pt] (pa) {};
 \node[draw,dashed,rounded corners,fit=(c)(d),inner sep=3pt] (pc) {};
 \node[anchor=west,font=\small] at (-1.3,-1.75) {\textbf{$d=16$: one tensor per site} (each dashed pair contracted, $s=s_\uparrow+4s_\downarrow$)};
 \node[big] (J) at (0.9,-3.6) {$j$};
 \node[big] (K) at (4.5,-3.6) {$j'$};
 \draw[Slate] (-0.9,-3.6)--(J) (J)--(K) (K)--(6.3,-3.6);
 \draw (J.south)--++(0,-0.4) node[below,font=\scriptsize] {$\g_{4j},\dots,\g_{4j+3}$};
 \draw (K.south)--++(0,-0.4) node[below,font=\scriptsize] {$\g_{4j'},\dots,\g_{4j'+3}$};
 \draw[uarc] (0.55,-3.28) .. controls (0.45,-2.75) and (1.35,-2.75) .. (1.25,-3.28);
 \node[Pantone158,font=\scriptsize] at (0.9,-2.65) {$U$};
 \draw[hup] (1.55,-3.28) .. controls (1.75,-2.25) and (3.65,-2.25) .. (3.85,-3.28);
 \draw[hdn] (1.7,-3.28) .. controls (1.9,-2.6) and (3.5,-2.6) .. (3.7,-3.28);
 \node[Pantone300C,font=\scriptsize] at (2.7,-2.25) {$t,\uparrow$ and $t,\downarrow$};
\end{tikzpicture}
\caption{The two layouts of the spinful chain for one bond $(j,j')$. The dashed boxes mark the two modes of one site. With $d=4$
the on-site $U$ is a gate between two neighboring tensors, and each hopping
crosses the opposite-spin tensor between its endpoints. With $d=16$ the two
tensors of a site are contracted into one, the on-site $U$ needs no SVD, and the
hopping of both spins joins the same pair of tensors.}
\label{fig:spinful-layouts}
\end{minipage}\end{center}
\end{widetext}

\subsection{Two layouts}
\label{sec:d4-d16-fusion}
The two layouts represent the same coefficient tensor because contracting the two mode tensors of site $j$ over their shared bond yields the $d=16$ tensor:
\begin{equation}
A^{[j]}_{\alpha,\,s_\uparrow+4s_\downarrow,\,\alpha''}
=\sum_{\alpha'}A^{[2j]}_{\alpha,s_\uparrow,\alpha'}\,A^{[2j+1]}_{\alpha',s_\downarrow,\alpha''}.
\label{eq:d4-to-d16}
\end{equation}
Mode orders agree because spin-up Majoranas precede spin-down ones, and charges match because the intra-site bond carries $q\oplus p(s_\uparrow)$ while the bond after the site carries $q\oplus p(s)$, which is the $d=16$ rule.
A $d=16$ chain is thus a $d=4$ chain with every intra-site bond contracted away.
At the shared cuts between sites, both chains split the same operator into the same halves, so they share the same Schmidt values and require the same minimum bond dimension to represent the operator exactly.
The $d=4$ chain introduces one extra cut inside each site, whose bond dimension is bounded by the four local labels on either side,
\begin{equation}
\chi_{\mathrm{in}}\leq\min(4\chi_L,\ 4\chi_R),
\label{eq:intra-site-bound}
\end{equation}
where $\chi_L$ and $\chi_R$ are the bonds before and after the site.

By the storage count \eqref{eq:graded-storage}, one site stores $2\chi_L\chi_{\mathrm{in}}+2\chi_{\mathrm{in}}\chi_R$ numbers with $d=4$ and $8\chi_L\chi_R$ with $d=16$, so the $d=4$ layout stores fewer numbers precisely when
\begin{equation}
\begin{gathered}
\chi_{\mathrm{in}}(\chi_L+\chi_R)<4\chi_L\chi_R,\\
\text{or}\\
\chi_{\mathrm{in}}<2\chi\quad\text{for }\chi_L=\chi_R=\chi ,
\end{gathered}
\label{eq:d4-cheaper}
\end{equation}
meaning that splitting a site saves storage only when its internal cut compresses below half of its maximum value $4\chi$.
A three-site spinful test (all pairs joined, propagated to $\beta=0.2$ at cutoff $1\text{e-}12$) shows that this need not happen: shared cuts have bond dimension 16 in both layouts, whereas intra-site cuts in $d=4$ have dimensions 4, 52, and 4.
Because $\chi_{\mathrm{in}}=52>2\cdot16$ at the middle site, the chain stores 3600 numbers with $d=4$ against 2304 with $d=16$, matching \cref{eq:graded-storage}; both layouts agree on the coefficients to near machine precision.

\subsection{Signs in the two layouts}
\label{sec:gates-spinful}
The endpoint sign rule of \cref{sec:gates-long} works in both layouts, accounting for intra-site parity in different places.
When the spin-down Majorana $\g_{4j+2}$ acts from the left on site $j$ with prefix charge $q$ before the site, in the $d=4$ chain it is the first Majorana of tensor $2j+1$, so its crossing sign $(-1)^{q_{2j+1}}=(-1)^{q\oplus p(s_\uparrow)}$ already includes the spin-up parity.
In the $d=16$ chain, the crossing sign is only $(-1)^q$, while the local multiplication table supplies the remaining factor:
\begin{equation}
\begin{gathered}
\g_{4j+2}\,R^{(j)}_s=(-1)^{\operatorname{popcount}(s\wedge0011_2)}\,R^{(j)}_{s\oplus0100_2},\\
(-1)^{\operatorname{popcount}(s\wedge0011_2)}=(-1)^{p(s_\uparrow)}.
\end{gathered}
\end{equation}
In general, acting from the left, $\g_{4j+r}$ receives the local sign $(-1)^{\operatorname{popcount}(s\wedge(2^r-1))}$ from the $d=16$ table, whereas acting from the right it passes higher-index Majoranas and receives $(-1)^{\operatorname{popcount}(s\wedge(15-(2^{r+1}-1)))}$.
This single factor of the $d=16$ table combines the $d=4$ local sign with the intra-site part of the $d=4$ prefix charge.
\unskip\footnote{We checked this rule against the local product function for all four Majoranas and all sixteen labels.}
Hopping between sites $i<j$ is then a coupling of length $j-i$, just as in the spinless chain, using the four-bit product rule \eqref{eq:string_product_local}.

\subsection{Gates and SVDs}
\label{sec:compression-spinful}
The layouts differ most on the on-site term.
With $d=4$, it acts on tensors $2j$ and $2j+1$ and requires an SVD across the intra-site cut; with $d=16$, its branches differ only on tensor $j$, so their sum has no internal cut and requires no SVD.
A hopping string between sites $i<j$ spans $2(j-i)+1$ tensors with $d=4$ versus $j-i+1$ with $d=16$, so $d=16$ halves the number of compressed cuts per hopping string and applies both spins and both bilinears of a bond to the same pair of tensors (\cref{tab:d4-d16-counts}).

Each $d=16$ compression is larger, however: the reshaped matrix of one charge sector has $(d/2)\,\chi$ rows, where $\chi$ is the incoming virtual bond dimension.
Because a dense SVD of an $a\times b$ matrix ($a\geq b$) scales as $ab^2$, one $d=16$ compression costs roughly four times as much at equal bond dimension.
A gate also widens the bonds of its interval before compression (by a factor of two in thermal evolution and four in real time), and that interval is twice as long with $d=4$.

Without truncation, both layouts store the same operator (\cref{sec:truncation}).
With truncation, they differ: the $d=4$ chain can discard weak intra-site spin correlations to save storage, whereas the $d=16$ chain keeps the on-site gate exact and truncates only inter-site cuts at the cost of larger tensors and SVDs; \cref{app:tri-real} compares the two layouts on the 7-site hexagon.

\begin{table}[htbp]
\centering
\small\setlength{\tabcolsep}{2.5pt}
\begin{tabular}{lrrrr}
\toprule
 & \multicolumn{2}{c}{7 sites} & \multicolumn{2}{c}{19 sites}\\
\cmidrule(lr){2-3}\cmidrule(lr){4-5}
 & $d=4$ & $d=16$ & $d=4$ & $d=16$\\
\midrule
tensors & 14 & 7 & 38 & 19\\
internal bonds & 13 & 6 & 37 & 18\\
strings & 103 & 103 & 355 & 355\\
hopping lengths & 2, 4, 6 & 1, 2, 3 & 2, 6, 8, 10 & 1, 3, 4, 5\\
compressed cuts & 391 & 192 & 2067 & 1024\\
updates without SVD & 0 & 7 & 0 & 19\\
\bottomrule
\end{tabular}
\caption{The spinful hexagons in the two layouts, for one second-order step of
the schedule \eqref{eq:triangular-schedule}. Compressed cuts: bonds compressed
after the strings, $\sum(\text{last}-\text{first tensor})$. Updates without SVD:
the on-site strings with $d=16$. }
\label{tab:d4-d16-counts}
\end{table}

\section{The hexagons as chains}
\label{app:hexagon-order}

\begin{figure}[htbp]
\centering
\begin{tikzpicture}[x=1.08cm,y=1cm,
  site/.style={draw=Pantone540,thick,rounded corners=2pt,
    minimum width=0.70cm,minimum height=0.57cm,fill=Pantone283!23}]
  \draw[Slate,thick] (0,0) -- (6,0);
  \foreach \k in {0,...,6} {\node[site] at (\k,0) {\k};}
  \draw[Pantone158,very thick] (0,0.29)
    .. controls (0,1.63) and (3,1.63) .. (3,0.29);
  \node[above,text=Ink] at (1.5,1.26) {Gates on interval \(0\!-\!3\)};
      \draw[decorate,decoration={brace,mirror,amplitude=5pt},Slate]
      (0.67,-0.43) -- (2.33,-0.43) node[midway,below=7pt] {middle sites};
\end{tikzpicture}
\caption{The 7-site hexagon as a chain. The boxes are the tensors in the row-by-row order and the line joins their virtual bonds. The lattice bond $0$--$3$ becomes gates on the interval $0$--$3$, with sites 1 and 2 in between. Only the four bonds inside a row join neighboring tensors; the other eight cross one or two tensors.}
\label{fig:triangular-chain}
\end{figure}
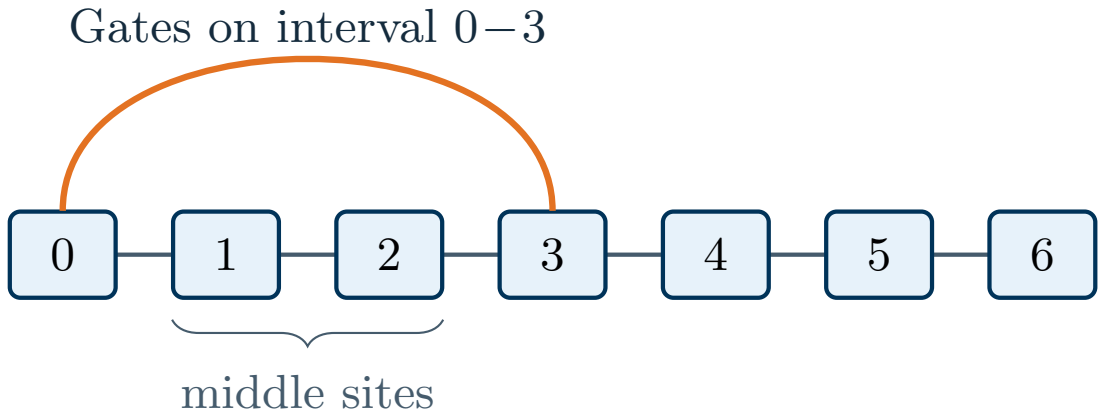

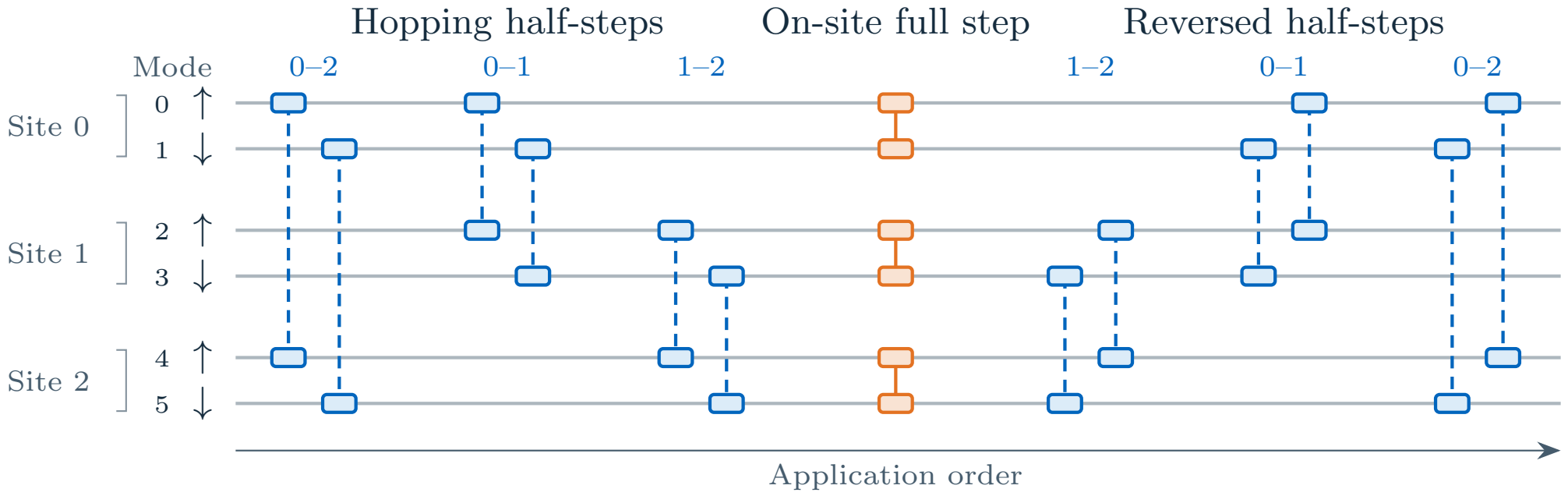
\begin{figure*}[tbp]
\centering
\begin{tikzpicture}[x=0.83cm,y=0.54cm,font=\small,
    wire/.style={Slate!44,thick},
    hop/.style={draw=Pantone300C,fill=Pantone283!34,thick,rounded corners=1pt},
    link/.style={Pantone300C,thick,densely dashed},
    int/.style={draw=Pantone158,fill=Pantone158!20,thick,rounded corners=1pt}]
  \path[use as bounding box] (-2.55,-6.13) rectangle (13.7,1.62);
  \foreach \j in {0,1,2} {
    \pgfmathtruncatemacro{\up}{2*\j}
    \pgfmathtruncatemacro{\down}{\up+1}
    \pgfmathsetmacro{\top}{-2.0*\j}
    \pgfmathsetmacro{\bottom}{\top-0.72}
    \draw[wire] (0,\top) -- (13.55,\top);
    \draw[wire] (0,\bottom) -- (13.55,\bottom);
    \node[left,text=Ink] at (-0.10,\top) {\({\scriptstyle\up}\ \uparrow\)};
    \node[left,text=Ink] at (-0.10,\bottom) {\({\scriptstyle\down}\ \downarrow\)};
    \node[left,text=Slate,font=\scriptsize] at (-1.35,{\top-0.36}) {Site \j};
    \draw[Slate!65] (-1.22,{\top+0.12}) -- (-1.12,{\top+0.12})
      -- (-1.12,{\bottom-0.12}) -- (-1.22,{\bottom-0.12});
  }
  \node[left,font=\scriptsize,text=Slate] at (-0.10,0.57) {Mode};
  \node[text=Ink] at (2.78,1.24) {Hopping half-steps};
  \foreach \x/\i/\j in {0.8/0/2,2.78/0/1,4.76/1/2} {
    \node[text=Pantone300C,font=\scriptsize] at (\x,0.57) {\i--\j};
    \foreach \s in {0,1} {
      \pgfmathsetmacro{\gate}{\x+0.26*(2*\s-1)}
      \pgfmathsetmacro{\a}{-2.0*\i-0.72*\s}
      \pgfmathsetmacro{\b}{-2.0*\j-0.72*\s}
      \draw[link] (\gate,\a) -- (\gate,\b);
      \foreach \y in {\a,\b}
        \draw[hop] ({\gate-0.17},{\y+0.14}) rectangle ({\gate+0.17},{\y-0.14});
    }
  }
      \node[text=Ink] at (6.75,1.24) {On-site full step};
    \foreach \j in {0,1,2} {
      \pgfmathsetmacro{\a}{-2.0*\j}
      \pgfmathsetmacro{\b}{\a-0.72}
      \draw[Pantone158,thick] (6.75,\a) -- (6.75,\b);
      \foreach \y in {\a,\b}
        \draw[int] (6.58,{\y+0.14}) rectangle (6.92,{\y-0.14});
    }
      \node[text=Ink] at (10.72,1.24) {Reversed half-steps};
    \foreach \x/\i/\j in {8.74/1/2,10.72/0/1,12.7/0/2} {
      \node[text=Pantone300C,font=\scriptsize] at (\x,0.57) {\i--\j};
      \foreach \s in {0,1} {
        \pgfmathsetmacro{\gate}{\x-0.26*(2*\s-1)}
        \pgfmathsetmacro{\a}{-2.0*\i-0.72*\s}
        \pgfmathsetmacro{\b}{-2.0*\j-0.72*\s}
        \draw[link] (\gate,\a) -- (\gate,\b);
        \foreach \y in {\a,\b}
          \draw[hop] ({\gate-0.17},{\y+0.14}) rectangle ({\gate+0.17},{\y-0.14});
      }
    }
  \draw[-{Stealth[length=2mm]},Slate] (0,-5.46) -- (13.55,-5.46);
  \node[below,text=Slate,font=\scriptsize] at (6.75,-5.46) {Application order};
\end{tikzpicture}
\caption{One symmetric Trotter step in chain order, drawn for three lattice sites with one tensor per spin mode ($d=4$). Each pair of wires is one lattice site. Two blue boxes joined by a dashed line are the endpoints of one hopping gate between the sites named above it, applied for both spins at half step. The orange gates are the on-site interaction at full step. The second set of hopping half-steps applies the same gates in reverse order.}
\label{fig:hexagon-schedule}
\end{figure*}

\Cref{fig:triangular-chain} shows how the row-by-row order (\cref{fig:lattices}c) turns lattice bonds of the 7-site hexagon into gates on intervals of the chain (\cref{sec:coefficient-tensor}), and \cref{fig:hexagon-schedule} the order of the gates in one symmetric Trotter step (\cref{sec:evolution}).

\section{Further method and benchmark details}
\label{app:more-details}

\subsection{The sign of a distant term}
\label{app:distant-sign}
Consider hopping between site 1 and site 3, with site 2 in between.
Under the Jordan--Wigner transformation this reads
\begin{equation}
  \cdag_1 c_3 + \cdag_3 c_1
  = \frac{1}{2}\bigl(X_1 Z_2 X_3 + Y_1 Z_2 Y_3\bigr),
  \label{eq:lr_spin}
\end{equation}
where $Z_2 = 1-2n_2$ is the parity of site 2.
In the Majorana algebra, the same operator is simply
\begin{equation}
  \cdag_1 c_3 + \cdag_3 c_1
  = \frac{\ii}{2}\bigl(\g_2\g_7 - \g_3\g_6\bigr),
  \label{eq:lr_maj}
\end{equation}
with no explicit site-2 operator in \cref{eq:lr_maj} because the $Z_2$ factor of \cref{eq:lr_spin} is built into the global Majorana algebra.

In the dictionary, multiplying full Majorana masks counts all exchanges needed to restore canonical order at once.
In the operator MPS, however, the coefficient tensor is stored in local site order (\cref{eq:operator-expansion-raw}), so a non-adjacent gate must reproduce those reordering signs through local tensor operations.

For $P=\g_2\g_7$, the sign already depends on the operator on the intervening site. For example,
\begin{equation}
P\g_4
=
\g_2\g_7\g_4
=
-\g_2\g_4\g_7,
\label{eq:long-range-odd-parity-example}
\end{equation}
because $\g_7$ crosses one intermediate Majorana, whereas
\begin{equation}
P(\g_4\g_5)
=
\g_2\g_7\g_4\g_5
=
+\g_2\g_4\g_5\g_7,
\label{eq:long-range-even-parity-example}
\end{equation}
because $\g_7$ crosses two.
The sign thus depends on the intermediate operator parity; because different terms in the MPS sum \eqref{eq:operator-expansion-raw} can hold different intermediate labels, a long-range action must assign different signs to different local basis components.

\paragraph{Where the sign is kept:}
A gate acting only on the endpoint tensors cannot read this parity.
A dense multi-site gate on sites $i$ through $j$ (a $d^{\,j-i+1}\times d^{\,j-i+1}$ matrix followed by an SVD of the fused tensor) or an explicit MPO parity string across the intervening sites would supply it.
We instead store the parity on the virtual bonds, as in parity-preserving fermionic MPS~\cite{bultinck2017fermionicmatrixproductstates} (\cref{sec:fermionic-tn}), so a string's sign is read at its two endpoints (\cref{eq:graded-telescoping}) while the intervening tensors are only relabeled.
The explicit parity string is kept as a control (\cref{app:parity-mpo}).
In an $N=6$ check both agreed; at small bond dimensions, avoiding intermediate parity multiplications yields little speedup on its own because branch sums and interval SVDs (\cref{sec:gates-long,sec:truncation}) still dominate, though the savings grow with bond dimension and sharing unchanged arrays across branches reduces overhead.

\subsection{The sweep over an interval}
\label{app:interval-sweep}
After branch addition, QR factorizations from $j$ down to $i+1$ bring the interval $[i,j]$ into right-canonical gauge, while the moving orthogonality center reuses the isometric tensors outside the interval.
We compress cuts $i$ through $j-1$ from left to right, using the result of each truncation at the next cut (\cref{eq:sweep-step,alg:long-gate}).
Because the sweep does not depend on which side the strings acted from, it is identical for thermal and real-time gates.
The interval is never merged into one dense tensor.
A long-range gate therefore costs $j-i$ compressions on bonds enlarged by the branch sum, which dominates the cost even though the crossing signs are evaluated only at the endpoints.
Let \(O'\) be the exact branch sum, \(\widetilde O'\) the operator after the full sweep, and \(\delta_k\) the norm of the change made by truncation at cut \(k\).
The first inequality below follows from the triangle inequality (applied across full gate sequences in \cref{eq:triangle-bound}), and the second holds under the cumulative cutoff $\epsilon$ when the maximum bond dimension does not bind:
\begin{equation}
 \bigl\|O'-\widetilde O'\bigr\|_{\mathrm{op}}\leq\sum_{k=i}^{j-1}\delta_k\leq(j-i)\,\epsilon .
 \label{eq:gate-loss}
\end{equation}

\subsection{Implementation and costs}
\label{app:implementation}

All simulations are implemented in Python using NumPy~\cite{Harris_2020} and SciPy~\cite{Virtanen_2020}, with Numba~\cite{Lam_2015} for the compiled dictionary and \texttt{fermi\_\allowbreak relations}~\cite{fermi_relations} for Hermitian string products in the dictionary and exact references.
At zero cutoff, the $d=4$ and $d=16$ MPS implementations agree and match dense Jordan--Wigner evolution.
The cost estimates in \cref{tab:costs} use $b$ for the number of branches.

A long-range gate compresses $\ell$ cuts. At fixed $d$ and $\chi$, the $b^3$ factor in \cref{tab:costs} is eight times larger for four branches than for two. This is a cost estimate, not a measured runtime ratio.

Dictionary gates scale with $n$ and operator MPS gates with $\chi^3$, so which method is faster depends on whether the operator has many strings or a large Schmidt rank (\cref{sec:lr-storage}).

\subsection{The Trotter schedules}
\label{app:hexagon-schedule-text}
On the chains one second-order step runs
\begin{equation}
 \begin{gathered}
 T_{\mathrm{LR}}/2\ \longrightarrow\ \Te/2\ \longrightarrow\ \To/2\ \longrightarrow\ \Tint\\
 \longrightarrow\ \To^{\mathrm{rev}}/2\ \longrightarrow\ \Te^{\mathrm{rev}}/2\ \longrightarrow\ T_{\mathrm{LR}}^{\mathrm{rev}}/2,
 \end{gathered}
 \label{eq:graded-schedule}
\end{equation}
where $T_{\mathrm{LR}}$ is long-range hopping (empty on the nearest-neighbor chain), $\Te$ and $\To$ are even- and odd-bond nearest-neighbor hopping, and $\Tint$ holds the commuting density terms.
On the hexagons all hopping strings belong to $T_{\mathrm{LR}}$. The even and odd hopping groups are empty, so \cref{eq:graded-schedule} reduces to
\begin{equation}
T_{\mathrm{LR}}/2\ \longrightarrow\ \Tint\ \longrightarrow\ T_{\mathrm{LR}}^{\mathrm{rev}}/2 .
\label{eq:triangular-schedule}
\end{equation}
\Cref{app:operator-details} counts the gates of one step, and \cref{fig:hexagon-schedule} draws them.

\subsection{Thermal observables}
\label{app:thermal-observables}
From the unnormalized thermal operator $O(\beta)\approx e^{-\beta H}$, expectation values follow from
\begin{equation}
Z=\operatorname{Tr}O(\beta),
\qquad
\langle B\rangle_\beta
=\frac{\operatorname{Tr}[O(\beta)B]}{Z}.
\label{eq:thermal-observable}
\end{equation}
For the energy, the coefficient formula derived in \cref{app:operator-details} gives
\begin{equation}
\langle H\rangle_\beta=\sum_m h_m\,\frac{c_m}{c_0},
\end{equation}
and a correlation such as $\langle(n_{j_0}-\half)(n_i-\half)\rangle$ requires a four-Majorana coefficient.
Any nonzero overall scale cancels in this ratio, so the operator can be rescaled before contraction to avoid underflow or overflow.
For an exact finite-dimensional Hermitian Hamiltonian and finite real $\beta$, $Z>0$.
Truncation can even make $c_0$ negative and can leave small imaginary parts because reversed half-steps no longer cancel exactly; on the hexagons we therefore take the real part of $c_m/c_0$.
When the denominator is small, a small coefficient-norm error does not guarantee a small observable error, so we also check observables across time-step and compression settings.

\subsection{Step size and cutoff}
\label{app:step-cutoff}
Because the operator MPS and the dictionary truncate in different bases, equal local cutoffs $\epsilon$ need not yield equal final compression errors.
For real-time unitary gates, the triangle inequality bounds the distance from the untruncated gate product by
\begin{equation}
\begin{gathered}
\|c_K-\widetilde c_K\|_2\leq\sum_{k=1}^K\delta_k,\\
\delta_k=\|\text{discarded contribution at update }k\|_2,
\end{gathered}
\label{eq:triangle-bound}
\end{equation}
whereas non-unitary imaginary-time gates can also amplify earlier losses.
The bound counts every compression event, and the two methods perform different numbers of them: on the $N=16$ chain with distant hopping, one second-order step performs 184 dictionary gate updates but 800 MPS bond compressions.

A single gate over step $\Delta t$ creates new contributions at order $\Delta t$:
\begin{equation}
 e^{\ii\Delta tH_a}Oe^{-\ii\Delta tH_a}=O+\ii\Delta t[H_a,O]+\mathcal{O}(\Delta t^2),
\end{equation}
and the thermal left action has the same form, $e^{-\Delta\tau H_a}O=O-\Delta\tau H_aO+\mathcal{O}(\Delta\tau^2)$.
A coefficient that is zero before the gate therefore first appears at order $\Delta t$; if discarded after every gate it cannot accumulate over later steps, and the MPS can lose terms with small singular values in the same way.
With $g_N$ compression events per step (compressed cuts in the operator MPS, or gates in the dictionary), $T/\Delta t$ an integer, and no active maximum bond dimension or length limit, \cref{eq:triangle-bound} gives
\begin{equation}
 K=g_N\frac{T}{\Delta t},\qquad
 e_{\mathrm{compression}}\leq K\epsilon=g_N\frac{T\epsilon}{\Delta t},
 \label{eq:step-cutoff-budget}
\end{equation}
which bounds both the absolute and the relative error (\cref{eq:errors}) for unit-norm real-time runs.
Shrinking $\Delta t$ at fixed $\epsilon$ therefore increases the number of truncations $K$ and can cause the exact-error curve of a second-order method to turn upwards at small steps.
Scaling $\epsilon\propto\Delta t$ keeps the bound \eqref{eq:step-cutoff-budget} constant, and $\epsilon=\mathcal{O}(\Delta t^3)$ makes it $\mathcal{O}(\Delta t^2)$.
Because the bound sums all local losses, it can be much larger than the measured error; in practice we vary both $\Delta t$ and $\epsilon$ and compare compression error against the untruncated Trotter error.

\subsection{Sources of error}
\label{app:error-sources}

We compare Trotter and truncation errors for the benchmarks in \cref{sec:short-range,sec:long-range} with exact or untruncated references: the nearest-neighbor chain with and without interaction, both long-range chains, and the spinless and spinful 7-site hexagons.
Across these models, the operator MPS and the dictionary agree closely: on the sampled strings, their median mutual distance on the chains is at most about $1\text{e-}6$ at $\epsilon=1\text{e-}8$, compared with $3\text{e-}4$--$6\text{e-}4$ against exact evolution (where Trotter error dominates), narrowing at $\epsilon=1\text{e-}6$ to a factor of 2 to 10 in most models.
\begin{itemize}
\item \textbf{The time step dominates at small cutoffs.}
At $\epsilon=1\text{e-}6$ and $1\text{e-}8$, the untruncated Trotter error exceeds both methods' truncation errors at 78--100\% of the chain points and at every hexagon point.
\item \textbf{The difference between the methods is about the larger truncation error.}
The ratio $|\mathrm{MPS}-\mathrm{dict}|/\max(|\mathrm{MPS}-T|,|\mathrm{dict}-T|)$ has a median of 0.86--1.14 across every model, evolution kind, and cutoff; the two truncation errors do not cancel.
\item \textbf{The dictionary usually truncates more at the same cutoff.}
Its distance from the Trotter product has a median of 1.0 to 4.0 times that of the MPS, except for two imaginary-time hexagon cases (spinless at $1\text{e-}4$ and spinful $d=4$ at $1\text{e-}6$) and points where the maximum bond dimension of 1024 binds (such as the spinful hexagon at $T=0.4$).
\item \textbf{At coarse cutoffs truncation dominates.}
At $\epsilon=1\text{e-}4$ on the hexagons and $1\text{e-}3$ to $1\text{e-}5$ on the chain, the larger truncation error exceeds the Trotter error at every hexagon point and 81--100\% of the chain points, with the MPS a median 2--3 times closer to the Trotter product on the chain.
\end{itemize}
When Trotter error dominates, the distance from exact evolution alone says little about which representation truncates more accurately. For example, \cref{fig:sr-real-main}(c) compares each method with the untruncated Trotter product, whereas panel (d) includes the splitting error. Reducing that error requires a smaller time step, not a tighter cutoff (\cref{sec:errors}).

\subsection{The numerical linked-cluster expansion}
\label{app:nlce}
No exact reference is available for the 19- and 37-site hexagons at these parameters, so we use NLCE~\cite{rigol2006numericallinkedclusterapproachquantum}, which has been used at high to moderate temperatures for the triangular Hubbard model~\cite{garwood2022siteresolvedobservablesdopedspinimbalanced}.
An extensive lattice property $P$ (here the energy) is written as a sum over connected clusters $c$ of the lattice,
\begin{equation}
P=\sum_c W(c),
\qquad
W(c)=P(c)-\sum_{s\subset c}W(s),
\label{eq:nlce}
\end{equation}
where $P(c)$ is computed exactly on cluster $c$ alone and $W(c)$ subtracts what its connected sub-clusters $s$ already contribute.
Only small clusters need to be diagonalized, and keeping all clusters up to $k$ sites gives the order-$k$ expansion.
We work on the finite hexagon itself so the reference shares the same open edges as the simulations: every connected subset of up to $k$ sites ($k=6$ for 19 sites, $k=7$ for 37) is diagonalized exactly with QuSpin~\cite{weinberg2017quspinpythonpackagedynamics,weinberg2019quspinpythonpackagedynamics} across all particle-number sectors at the chemical potential $\mu=U/2$ of \cref{eq:triangular-hubbard}.
Evaluated to full order on the 7-site hexagon, this expansion reproduces QuSpin's exact energy of the whole hexagon to $2\text{e-}15$ per site.

\subsection{Cuts of the hexagon}
\label{app:hexagon-cuts}
In row-by-row chain order on the 19-site hexagon, a lattice bond spans up to five sites (ten tensors with $d=4$) and cuts near the middle of the chain are crossed by up to nine lattice bonds; a search over alternative 19-site orderings found none with fewer than nine crossing bonds at the worst cut.
All thermal hexagon runs use one tensor per mode ($d=4$); we did not run $d=16$ here because of memory limits, as it requires larger tensors and sector SVDs (\cref{app:spinful}) for little accuracy gain in our 7-site test (\cref{app:tri-real}).
Because each two-branch thermal gate can double the bond dimension across its span before SVD compression (\cref{sec:gates-long}), a cut crossed by many hopping terms can require a large bond dimension, though the retained dimension also depends on the Schmidt spectrum and cutoff.
In initial $d=4$ MPS runs with an unnormalized absolute cutoff, doubling $\beta$ from 0.08 to 0.16 increased the maximum bond from 47 to 781 ($5.2\times10^4$ to $1.6\times10^7$ stored numbers), and at $\beta=0.1$ it already required roughly as many numbers as the dictionary for the same accuracy.

\subsection{Real time on the hexagons}
\label{app:tri-real-text}

On the 7-site spinless hexagon, every method reaches $T=2$ (\cref{tab:tri-real}).
At $\epsilon=1\text{e-}6$, the truncation errors are $1.1\text{e-}6$ for the operator MPS and $5.3\text{e-}6$ for the dictionary, well below their shared Trotter error of about \TriRtSpinlessExactTwo; at the coarse cutoff $1\text{e-}4$, the MPS is more accurate ($3.4\text{e-}4$ versus $1.7\text{e-}3$).
The dictionary remains faster here, retaining fewer than ten thousand of the $4^7$ possible basis strings.

On the 7-site spinful hexagon (14 modes), the maximum bond dimension of 1024 limits the operator MPS (\cref{fig:tri-real-spinful}).
Both $d=4$ and $d=16$ layouts hit this limit from $T=0.3$ at $\epsilon=1\text{e-}6$ (0.4 and 0.5 at looser cutoffs), after which steps become expensive and the runs stop between $T=0.38$ and 0.64 depending on the cutoff.
Up to the last compared time ($T=0.4$ for $d=4$ and $T=0.3$ for $d=16$), density-profile distances from their own untruncated Trotter product stay at most $9.8\text{e-}7$ at $\epsilon=1\text{e-}6$.
The dictionary, which has no bond limit, reaches $T=0.52$ to 0.82.
Against exact evolution at $T=0.4$, all runs with $\epsilon\le1\text{e-}5$ that reached it sit at the shared Trotter error of about $4.4\text{e-}4$ ($6.2\text{e-}4$--$8.4\text{e-}4$ at $\epsilon=1\text{e-}4$).
Both spinful MPS layouts achieve nearly the same accuracy: $d=16$ performs fewer compressions per step (\cref{tab:d4-d16-counts}) but larger sector SVDs, and did not reach further within the 23-hour limit.

\paragraph{Nineteen sites:} On the 19-site spinless hexagon, where no exact reference is available, comparing the dictionary against the $d=4$ operator MPS at common times gives an $L_2$ distance between the density profiles of at most $3.4\text{e-}6$ at $\epsilon=1\text{e-}6$.

\section{Supplementary benchmark results}
\label{app:additional}
\Cref{tab:conclusion} summarizes the comparisons by regime.

\begin{table*}[tbp]
\centering\small
\begin{tabular}{L{2.4cm}L{3.7cm}L{3.4cm}L{3.5cm}}
\toprule
Regime & MPS & Dictionary & MPS bottleneck\\
\midrule
Imaginary, short range & runtime from $N=6$; reaches $N=20$; smaller stored state at $N=6$--10 & smaller stored state at $N=3$--5 & rank grows with $N$ and $\beta$\\
Real, short range & faster from $N=7$; reaches $N=100$ at fixed $T$; $T\approx5$ against 2 in five hours; smaller stored state at $N=5$--11 & smaller stored state at $N=3,4$ & rank grows by a factor 2--3 per unit time\\
Long range, thermal & runtime from $N=8$, 33 times at $N=12$; smaller stored state at $N=6,8,10,12$ & smaller stored state at $N=3,4$ & distant hopping raises the rank\\
Long range, real time & smaller stored state from $N=6$ at the tested sizes & runtime at short time; smaller stored state at $N=3,4$ & interval compression along each long gate\\
Triangular, real time & accuracy at coarse cutoffs & runtime on 7 spinless sites; longer real time on 7 spinful sites & 2D cuts; the maximum bond dimension binds by $T\approx0.3$\\
Triangular, thermal & smaller NLCE energy error at matched coefficient storage on 19 and 37 sites & -- & rapid bond growth across lattice cuts\\
\bottomrule
\end{tabular}
\caption{Benchmark comparisons at equal cutoffs unless stated otherwise. The chain storage comparisons use bytes of the final operator at $\epsilon=1\text{e-}8$ and include only sizes where both methods finish. Chain runtimes use the plain-Python dictionary, except for the five-hour runs. Those runs and the triangular-lattice comparisons use the compiled dictionary; on the thermal hexagons, the first-order comparison runs the library Rudolph et al.\ used.}
\label{tab:conclusion}
\end{table*}

\subsection{Thermal evolution on the long-range chain}
\label{sec:lr-thermal}
\begin{figure*}[tbp]
\centering
\panel[0.48]{\MAINmemory/wall-time_thermal_densitytail-hop0p3_N3-20_beta0p12_dt0p04_eps1e-08}\hfill
\panel[0.48]{\MAINmemory/stored-memory_thermal_densitytail-hop0p3_N3-20_beta0p12_dt0p04_eps1e-08}

\smallskip
\panel[0.48]{\MAINmemory/distance-trotter_thermal_densitytail-hop0p3_N3-20_beta0p12_dt0p04_eps1e-08}\hfill
\panel[0.48]{\MAINmemory/distance-exact_thermal_densitytail-hop0p3_N3-20_beta0p12_dt0p04_eps1e-08}

\smallskip
\includegraphics[width=0.9\linewidth]{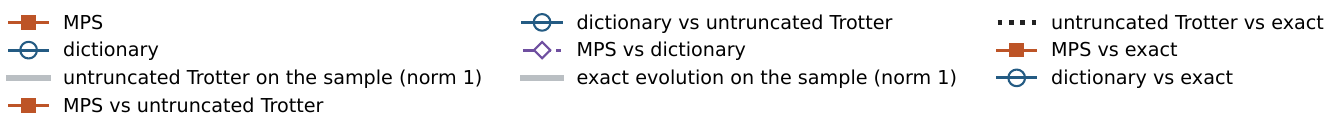}
\caption{With distant hopping, the MPS is faster at the tested sizes from $N=8$ and uses less stored-state memory from $N=6$ where both methods finish. The chain with the long-range density interaction and the distant hopping between its ends
($t=1$, $V=0.7$, density $0.5/|i-j|^2$, distant hopping $0.3$), built from the identity to
$\beta=0.12$ in second-order steps of $0.04$, cutoff $1\text{e-}8$ per update. The plotted sizes are $N=3,4,6,8,10,12,14,16,18,20$. The dictionary finishes at $N=12$ and hits the 600-second limit at $N=14$. The panels, timing, and sampling are as in \cref{fig:sr-real-main}.}
\label{fig:lr-thermal-main}
\end{figure*}

On the chain with the long-range density interaction and the distant hopping (\cref{sec:models}) we build $e^{-\beta H}$ from the identity to $\beta=0.12$ in steps of $0.04$ for $N=3$ to 20 at cutoffs $1\text{e-}6$ and $1\text{e-}8$, a short evolution that keeps the dictionary feasible and separates the cost of long-range gates from entanglement growth.
At equal cutoff the runtime curves cross between $N=6$ and $N=8$ (\cref{fig:lr-thermal-main}a).
At $N=12$ and $\epsilon=1\text{e-}8$, the dictionary takes \LongThermalTwelveDTime\,s against \LongThermalTwelveMTime\,s for the operator MPS, a speedup of about 33, and stores 132.68\,MiB against 2.16\,MiB (panel b); the dictionary hits the 600-second limit at $N=\LongThermalDictStopTight$ for $1\text{e-}8$ and at $N=\LongThermalDictStopLoose$ for $1\text{e-}6$, while the MPS reaches $N=20$ in \LongThermalTwentyMTime\,s.
Both methods sit $6\text{e-}9$ to $2\text{e-}5$ from the untruncated Trotter product (panel c) and on the Trotter error against exact evolution (panel d).
Distant hopping raises the cost of the MPS: at $N=20$ its largest bond is \LongThermalTwentyMBond, compared with \LongThermalTwentyMBondTailOnly\ without it.

\label{sec:lr-storage}
\paragraph{Storage of the thermal MPS:}
At $\beta=0.12$ and $\epsilon=1\text{e-}6$, the dictionary holds roughly $1.45\times10^6$ strings at $N=16$ whereas the operator MPS stores $36{,}890$ numbers\footnote{A string and a number are not the same unit. A stored string also needs its mask and a hash-table entry, so in bytes the gap is larger (\cref{sec:errors}).}, while the 169 selected coefficients (the identity, Hamiltonian strings, and local densities) differ by $4\text{e-}6$ relative to the larger of the two selected coefficient norms.
With the bond between 38 and 45 for $N=8$ to 16, the MPS storage grows about fivefold, from 7{,}400 to 36{,}890 entries, while the dictionary grows 265-fold, from 5{,}494 to 1{,}454{,}953 strings (\cref{fig:lr-storage}); at $N\le6$ the dictionary is smaller, since the MPS stores about $2\chi^2$ entries per site however few strings the operator has.
\Cref{app:lr-cut} compares the rank of the exact operator at the center cut with its string count, tests a length limit on the dictionary, and breaks down the run time.

\subsection{Real time on the long-range chain}
\label{sec:lr-real}
\begin{figure*}[tbp]
\centering
\panel[0.48]{\MAINmemory/wall-time_realtime_densitytail-hop0p3_N3-20_t0p12_dt0p04_eps1e-08}\hfill
\panel[0.48]{\MAINmemory/stored-memory_realtime_densitytail-hop0p3_N3-20_t0p12_dt0p04_eps1e-08}

\smallskip
\panel[0.48]{\MAINmemory/distance-trotter_realtime_densitytail-hop0p3_N3-20_t0p12_dt0p04_eps1e-08}\hfill
\panel[0.48]{\MAINmemory/distance-exact_realtime_densitytail-hop0p3_N3-20_t0p12_dt0p04_eps1e-08}

\smallskip
\includegraphics[width=0.9\linewidth]{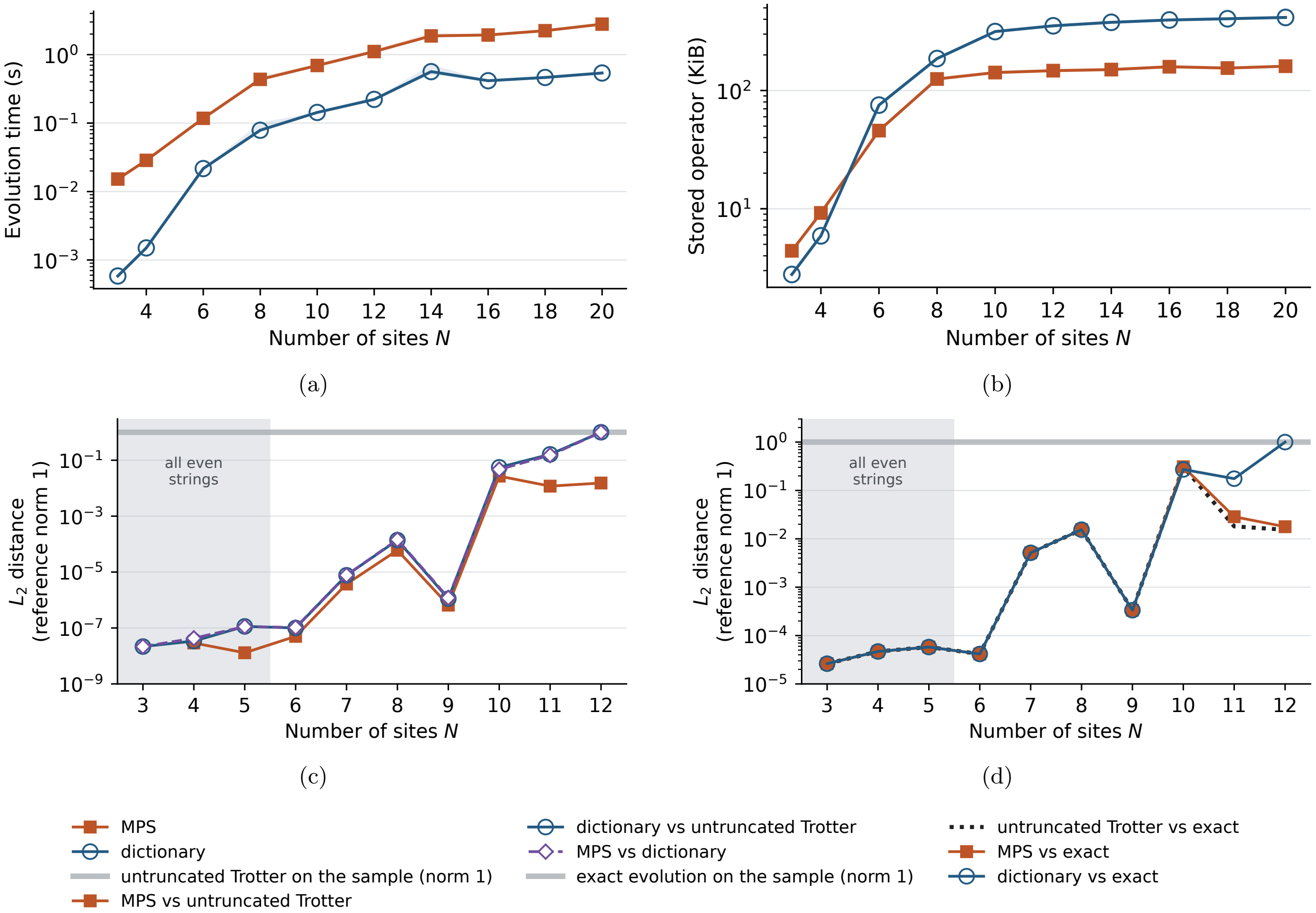}
\caption{Here the dictionary is faster. The same chain, now evolving $2n_{j_0}-I$ in real time to $T=0.12$ with the same
steps, cutoff, timing, and panels as \cref{fig:lr-thermal-main}. Both methods reach $N=20$.
In (c) and (d), from $N=10$ most uniformly drawn strings lie outside the light
cone, where the reference values are below the cutoff. The dictionary deletes more of
them as $N$ grows: its distance from the untruncated Trotter product is 0.06 of the
reference norm at $N=10$, 0.16 at $N=11$ and the whole norm at $N=12$.}
\label{fig:lr-real-main}
\end{figure*}

On the chain of \cref{sec:lr-thermal}, evolved in real time to $T=0.12$, the dictionary is faster: at $N=20$ and $\epsilon=1\text{e-}8$, it takes \LongRealTwentyDTime\,s against \LongRealTwentyMTime\,s for the operator MPS (\cref{fig:lr-real-main}a), because a dictionary gate branches only on anticommuting strings and a local operator at $T=0.12$ has few of them. At the same size and cutoff, the stored operator takes \LongRealTwentyMKiB\,KiB in the MPS and \LongRealTwentyDKiB\,KiB in the dictionary (panel b). Selected coefficients (identity, Hamiltonian strings, and densities) agree to \LongRealTwentySelectedLoose\ and \LongRealTwentySelectedTight\ at the two cutoffs. Panels (c) and (d) show a limit of uniform sampling at short times rather than of the methods: most sampled strings lie outside the few sites the operator covers, where the dictionary prunes them and the MPS partly keeps them. The real-time bond stays near its small-$N$ value (\LongRealTwentyMBond\ at $N=20$, \LongRealTwentyMBondTailOnly\ without distant hopping), for the fixed-time reason of \cref{sec:sr-plateau}.

\subsection{Imaginary time on the nearest-neighbor chain}
\label{app:sr-imag}
\begin{figure*}[tbp]
\centering
\panel[0.48]{\MAINmemory/wall-time_thermal_xxz-v0p7_N3-20_beta1p2_dt0p04_eps1e-08}\hfill
\panel[0.48]{\MAINmemory/stored-memory_thermal_xxz-v0p7_N3-20_beta1p2_dt0p04_eps1e-08}

\smallskip
\panel[0.48]{\MAINmemory/distance-trotter_thermal_xxz-v0p7_N3-20_beta1p2_dt0p04_eps1e-08}\hfill
\panel[0.48]{\MAINmemory/distance-exact_thermal_xxz-v0p7_N3-20_beta1p2_dt0p04_eps1e-08}

\smallskip
\includegraphics[width=0.9\linewidth]{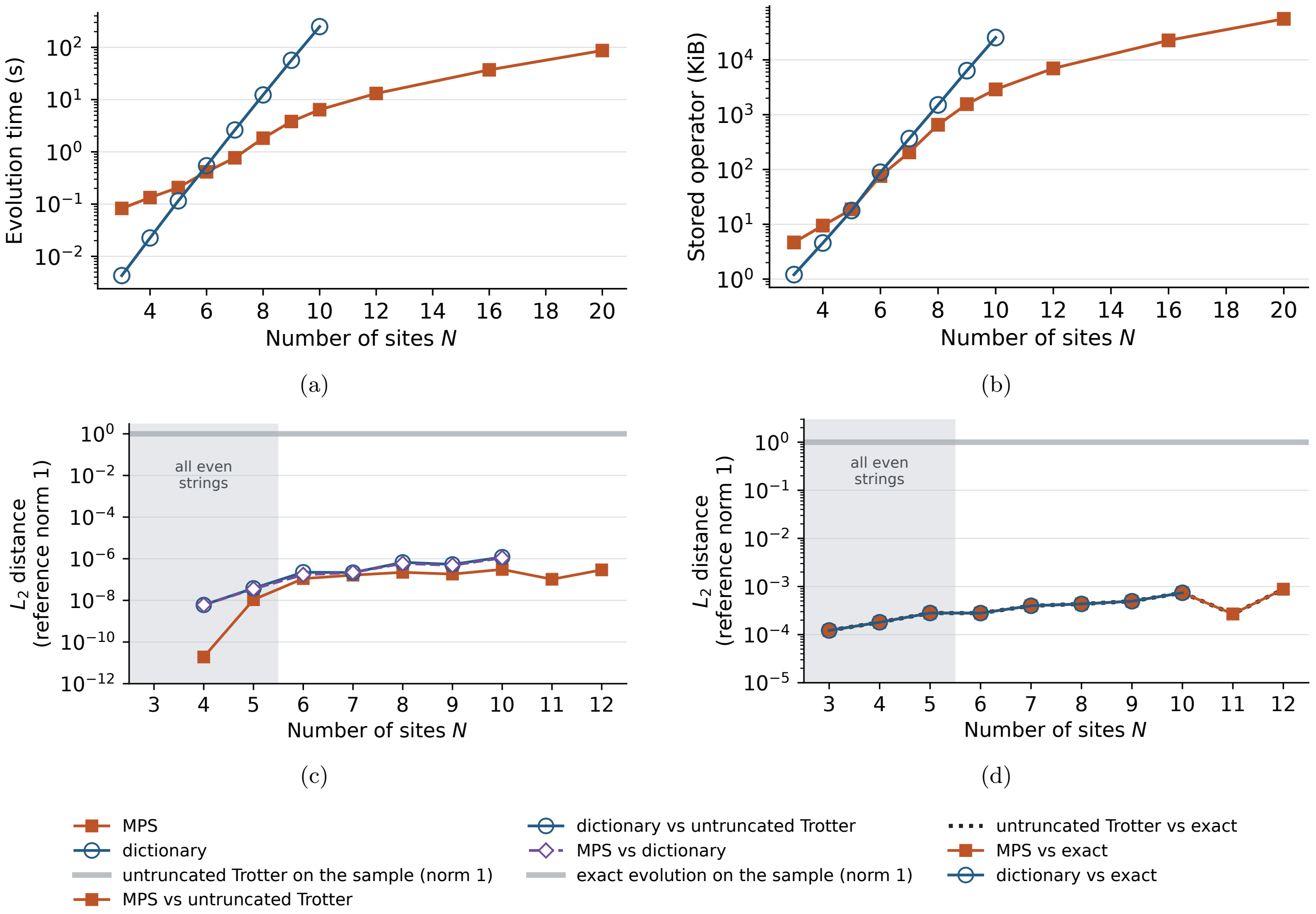}
\caption{The MPS is faster and smaller in stored bytes from $N=6$ and reaches $N=20$, at the same error against exact evolution as the dictionary. Thermal evolution of the nearest-neighbor chain ($t=1$, $V=0.7$) from the
identity to $\beta=1.2$, second-order steps of $0.04$, cutoff $\epsilon=1\text{e-}8$
per update. (a) Median evolution time over three fresh-process runs on one BLAS thread; (b) memory of the final stored operator. Squares: block-sparse operator MPS; circles: dictionary, which stops at $N=10$ because of the time limit. (c) Distances from the untruncated Trotter product and between methods; (d) distances from exact evolution. Both use 1000 uniformly drawn non-identity even strings (all of them for $N\le5$, gray band), with the reference scaled to norm one.}
\label{fig:sr-imag-main}
\end{figure*}

At $N=10$ and $\epsilon=1\text{e-}8$ the dictionary takes \ThermalTenDTime\,s and the operator MPS \ThermalTenMTime\,s, and the stored operator takes \ThermalTenDKiB\,KiB against \ThermalTenMKiB\,KiB (\cref{fig:sr-imag-main}a,b): the dictionary visits every stored string at every gate and keeps a key and a hash slot per coefficient, whereas the MPS updates and compresses the single cut of each gate.
Their errors against exact evolution, \ThermalTenDError\ and \ThermalTenMError, are almost identical because the time step dominates; the compression errors are \ThermalTenDCompression\ and \ThermalTenMCompression\ (panels c, d).
The MPS reaches $N=20$ in \ThermalTwentyMTime\,s, its largest bond growing from \ThermalTenMBond\ at $N=10$ to \ThermalTwentyMBond\ at $N=20$, and with $\beta$.
At $N=6$ both methods follow the second-order Trotter error as the step is varied and the compression error tracks the cutoff over many decades; at loose cutoffs a smaller step can worsen the error (\cref{sec:errors}).
For $N\le5$, or at very tight cutoffs where the MPS needs full ranks, the dictionary can remain more compact.

\subsection{Without interaction}
\label{app:free-fermions}
At $V=0$ the model is non-interacting (quadratic), so $O(T)$ remains a linear combination of two-Majorana strings and both exact and untruncated references follow from the $N\times N$ single-particle propagator for any $N$.
Both methods then reached $T=40$ for $N=20$, 40, and 100, taking 143--1815\,s for the operator MPS and 11--582\,s for the dictionary on shared cluster nodes; at bonds of at most 6 the fixed cost per gate of the long-range update dominates.
Both methods stayed within $7.5\text{e-}4$ of the untruncated Trotter product (below its Trotter error of up to $2.4\text{e-}3$).
With $V=0.7$, the dictionary reaches 20--25 million strings by $T\approx2$ and the MPS bond exceeds 1{,}100 by $T=4$.
Thus the interaction, not operator spreading alone, drives the real-time bond growth.

\subsection{Step cost on the chain}
\label{app:chain-window}
\begin{figure}[tbp]
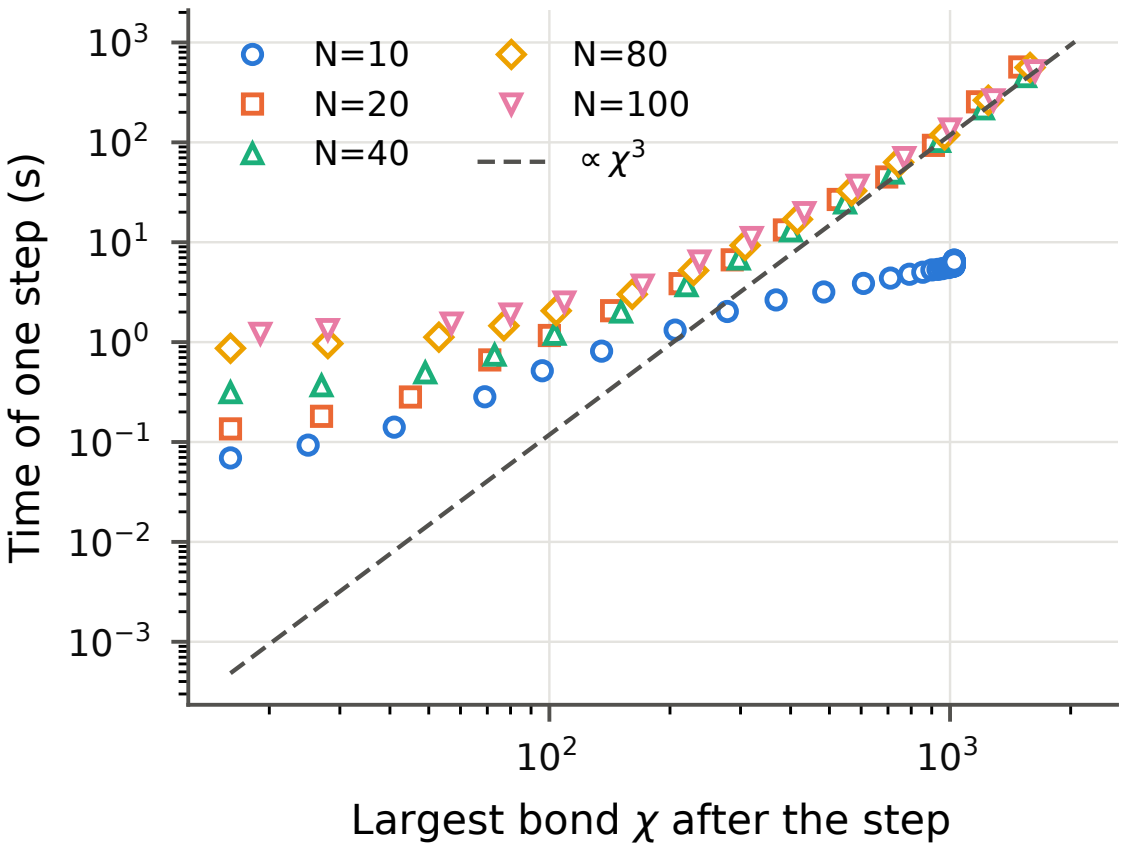
\centering
\stampedgraphics[width=0.9\linewidth]{\LOCgen/step-cost_realtime_xxz-v0p7_N10+20+40+80+100_dt0p04_eps1e-06_mps-general_threads8.pdf}
\caption{The step time grows a little more slowly than $\chi^3$. Wall time of one complete step against the largest bond after it in the two-hour real-time runs of \cref{fig:sr-locality}b, with a dashed line of slope three.}
\label{fig:sr-locality-more}
\end{figure}

Each nearest-neighbor compression near the center factorizes a matrix whose dimension grows linearly with $\chi$, and in the two-hour runs the time for a full step scales as $\chi^{2.3}$ to $\chi^{2.5}$ for bonds above 200 (\cref{fig:sr-locality-more}); below that, the fixed cost per gate dominates, more so on longer chains.

\subsection{When the chain ends begin to matter}
\label{app:chain-ends}
To see when finite-size boundaries affect the evolution, we compared chains of $N=10,12,14,16,20$ sites against the $N=40$ chain (which follows $N=100$, \cref{sec:sr-plateau}), with the nearer boundary at distance $N/2-1$ from the initial site, using the five-hour runs and the two-hour run for $N=10$. Up to $T\approx2.8$, all chains share the same largest bond to within 2\%, after which the smaller chains depart from the $N=40$ curve in order of size at $T=2.88$ ($N=10$), 3.44 ($N=12$), 3.64 ($N=14$), and 4.32 ($N=16$), while $N=20$ remains on the $N=40$ curve through $T=4.92$. From $N=10$ to 16, this onset shifts by 0.45 time units per extra site of distance to the nearer end, or about two sites per unit time, again close to $2t$. The autocorrelation $A_N(T)$ of \cref{eq:autocorrelation} (the coefficient of $2n_{j_0}-I$) differs from the $N=40$ result earlier, but the difference remains small: at $T=4$, its difference from $N=40$ is $1.6\text{e-}2$, $2.9\text{e-}3$, $4.2\text{e-}4$, $4.0\text{e-}5$, and $1.5\text{e-}7$ for $N=10$, 12, 14, 16, and 20, dropping by a factor of 5 to 16 per additional site of distance as expected for light-cone tails at fixed time.

\subsection{Memory of a run}
\label{app:memory}
Each stored complex number takes 16 bytes. A dense operator MPS stores $\sum_k d\,\chi_k\chi_{k+1}$ such numbers; at the same bond dimensions, the block-sparse MPS stores half as many by omitting blocks forbidden by parity (\cref{eq:graded-storage}). For a dictionary with $n$ stored strings, $16n$ bytes counts only the coefficient values.
A running process also needs memory for Python and for gate updates: for example, the branch sum of a long-range gate widens bonds inside its interval until compression, so that segment can briefly hold up to $b^2$ times as many tensor entries. Peak process memory is roughly
\begin{equation}
M_{\mathrm{peak}}\approx M_0+M_{\mathrm{data}}+M_{\mathrm{work}},
\label{eq:peak-memory}
\end{equation}
where $M_0\approx56$\,MiB is Python with the package loaded, the same across runs.
For the dictionary, $M_{\mathrm{work}}$ is mainly the new dictionary built during a gate while the old one remains allocated, so the peak grows with string count: 400 to 730 bytes per string above $M_0$ in chain runs exceeding $2.5\times10^5$ strings.
For the block-sparse MPS, the stored state is small (3.3\,MiB at $\chi=150$ in real time at $N=100$) and most of the peak is update working memory, which depends on the largest bond rather than chain length: 36 to 42\,MiB above $M_0$ at $\chi=73$ for every tested $N$ from 20 to 100 (133 to 158\,MiB at $\chi=150$), and 0.76\,GiB above $M_0$ at $\chi=410$.

\subsection{Thermal error and storage on 19 sites}
\label{app:fig5-storage}

\begin{figure*}[tbp]\centering
\panel[0.44]{\FIGfiveJ/julia-mps-same-trotter-energy_thermal_hexagon19-spinful-u8_N19_beta0-2_dt0p04}\hspace{0.04\linewidth}%
\panel[0.44]{\FIGfiveJ/julia-mps-same-trotter-memory_thermal_hexagon19-spinful-u8_N19_beta0-2_dt0p04}

\smallskip
\includegraphics[width=0.94\linewidth]{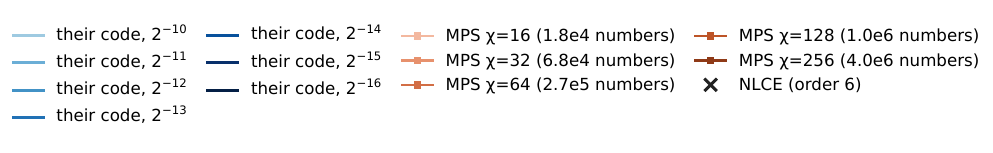}
\caption{On the same Trotter product, the fixed-bond MPS on the 19-site spinful Hubbard hexagon is closer to NLCE than the library Rudolph et al.\ used, while its peak memory stays flat. Blues: their code (\texttt{MajoranaPropagation.jl}~\cite{majoranapropagation_jl}, 8 threads), thresholds $2^{-10}$ to $2^{-16}$. Orange-red squares: the MPS with a fixed bond $\chi=16$ to 256 (one tensor per mode, normalized after every gate, 8 threads; Schmidt values below $2^{-30}$ are also dropped, but the bonds are full from the first step, so only $\chi$ decides what is kept). Both use their gates in first order at our step 0.04; the MPS evolves $X$ with $\rho=XX^\dagger$ and reads out with \cref{eq:half-beta}. The horizontal axes are their $\beta$, our $\beta/2$. (a) Energy, with NLCE at order 6. (b) Peak process memory at each readout, one run per case on shared nodes. The stored counts and the errors at matched storage are in \cref{tab:fig5-storage}.}
\label{fig:fig5-main}
\end{figure*}

\Cref{tab:fig5-storage} gives the stored counts and the errors behind the matched-storage comparison of \cref{sec:fig5}.
\begin{table*}[tbp]
\centering\small
\begin{tabular}{@{}lrrrr@{}}
\toprule
 & \multicolumn{2}{c}{$\beta=0.4$ (their 0.2)} & \multicolumn{2}{c}{$\beta=0.8$ (their 0.4)} \\
\cmidrule(lr){2-3}\cmidrule(lr){4-5}
Run & stored & error & stored & error \\
\midrule
\multicolumn{5}{@{}l}{Their code (order 1, step 0.04)} \\
\quad $2^{-10}$ & $7.7\cdot10^{5}$ & $4.0\text{e-}1$ & $1.3\cdot10^{7}$ & $4.5\text{e-}1$ \\
\quad $2^{-11}$ & $3.7\cdot10^{6}$ & $3.2\text{e-}1$ & $8.3\cdot10^{7}$ & $3.4\text{e-}1$ \\
\quad $2^{-12}$ & $1.8\cdot10^{7}$ & $2.6\text{e-}1$ & $3.7\cdot10^{8}$ & $2.7\text{e-}1$ \\
\quad $2^{-13}$ & $7.0\cdot10^{7}$ & $2.1\text{e-}1$ & -- & -- \\
\quad $2^{-14}$ & $2.7\cdot10^{8}$ & $1.6\text{e-}1$ & -- & -- \\
\quad $2^{-15}$ & -- & -- & -- & -- \\
\quad $2^{-16}$ & -- & -- & -- & -- \\
\multicolumn{5}{@{}l}{MPS, fixed bond, order 2} \\
\quad $\chi$=16 & $1.8\cdot10^{4}$ & $1.6\text{e-}1$ & $1.8\cdot10^{4}$ & $1.7\text{e-}1$ \\
\quad $\chi$=32 & $6.8\cdot10^{4}$ & $6.1\text{e-}2$ & $6.8\cdot10^{4}$ & $9.0\text{e-}2$ \\
\quad $\chi$=64 & $2.7\cdot10^{5}$ & $3.0\text{e-}2$ & $2.7\cdot10^{5}$ & $6.9\text{e-}2$ \\
\quad $\chi$=128 & $1.0\cdot10^{6}$ & $1.3\text{e-}2$ & $1.0\cdot10^{6}$ & $4.5\text{e-}2$ \\
\quad $\chi$=256 & $4.0\cdot10^{6}$ & $2.0\text{e-}3$ & $4.0\cdot10^{6}$ & $9.7\text{e-}3$ \\
\multicolumn{5}{@{}l}{MPS, their Trotter product, order 1} \\
\quad $\chi$=16 & $1.8\cdot10^{4}$ & $2.2\text{e-}1$ & $1.8\cdot10^{4}$ & $2.5\text{e-}1$ \\
\quad $\chi$=32 & $6.8\cdot10^{4}$ & $9.7\text{e-}2$ & $6.8\cdot10^{4}$ & $1.3\text{e-}1$ \\
\quad $\chi$=64 & $2.7\cdot10^{5}$ & $5.6\text{e-}2$ & $2.7\cdot10^{5}$ & $1.0\text{e-}1$ \\
\quad $\chi$=128 & $1.0\cdot10^{6}$ & $3.6\text{e-}2$ & $1.0\cdot10^{6}$ & $8.2\text{e-}2$ \\
\quad $\chi$=256 & $4.0\cdot10^{6}$ & $1.6\text{e-}2$ & $4.0\cdot10^{6}$ & $4.7\text{e-}2$ \\
\bottomrule
\end{tabular}

\caption{19-site hexagon: error per site against NLCE and coefficient storage (retained dictionary strings or MPS entries) at our
$\beta=0.4$ and 0.8. The third block is the MPS run with exactly Rudolph et al.'s Trotter product,
read out as in \cref{eq:half-beta}; it and their code share the first-order Trotter product. The second-order MPS of the middle block is compared with the second-order dictionary in \cref{tab:fig5-time}. Dashes: the run stopped before that $\beta$.}
\label{tab:fig5-storage}
\end{table*}

\subsection{The center cut of the long-range thermal operator}
\label{app:lr-cut}

\begin{figure}[htbp]
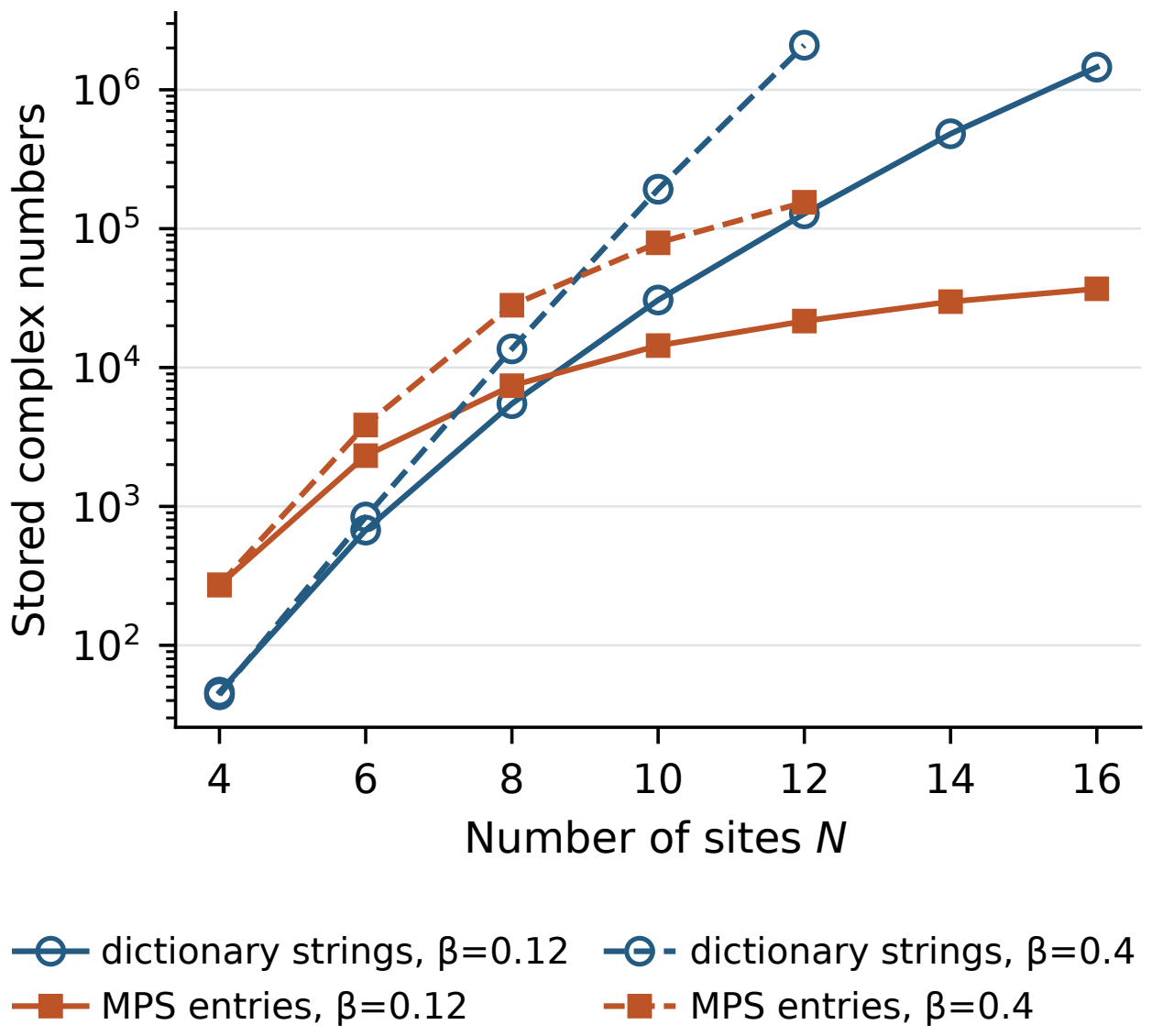
\centering
\stampedgraphics[width=\linewidth]{\LRstore/storage-column_thermal_densitytail-hop0p3_N4-16_beta0p12+0p4_dt0p04_eps1e-06.pdf}
\caption{At $\beta=0.12$, going from $N=8$ to $N=16$ increases the dictionary's string count by $265\times$ and the MPS entry count by about $5\times$. For the chain with end hopping, the sizes are $N=4,6,8,10,12,14,16$ at $\beta=0.12$ and $N=4,6,8,10,12$ at $\beta=0.4$. The operator is built in second-order steps of 0.04 with a
discarded-norm cutoff of $1\text{e-}6$ per update.}
\label{fig:lr-storage}
\end{figure}

We computed the Schmidt values of the exact operator at the center cut for $N=4,6,8,10$ (\cref{tab:lr-cut}). At $\beta=0.12$, a discarded tail of $1\text{e-}5$ requires rank 14--52, close to the MPS bond (16--43), while the exact operator has 39 to 9{,}596 strings above $1\text{e-}6$; at $\beta=0.4$, both counts grow while the gap persists.

A length limit on the dictionary is no substitute: at $N=10$, reducing the dictionary toward the 14{,}392 entries of the MPS worsens the full-operator distance from the untruncated Trotter product by one to two orders of magnitude, while the energy (a sum of short strings) suffers much less.

\begin{table*}[tbp]
\centering\small
\begin{tabular}{@{}rrrrrrr@{}}
\toprule
 & & \multicolumn{2}{c}{exact $e^{-\beta H}$} & & \multicolumn{2}{c}{dictionary} \\
\cmidrule(lr){3-4}\cmidrule(lr){6-7}
$\beta$ & $N$ & rank, tail $1\text{e-}5$ & strings $>1\text{e-}6$ & MPS bond & strings & rank, tail $1\text{e-}5$ \\
\midrule
0.12 & 4 & 14 & 39 & 16 & 46 & 14 \\
0.12 & 6 & 38 & 477 & 32 & 675 & 37 \\
0.12 & 8 & 49 & 2{,}819 & 38 & 5{,}494 & 52 \\
0.12 & 10 & 52 & 9{,}596 & 43 & 30{,}625 & 63 \\
0.4 & 4 & 16 & 39 & 16 & 44 & 16 \\
0.4 & 6 & 64 & 543 & 56 & 839 & 64 \\
0.4 & 8 & 161 & 7{,}191 & 98 & 13{,}619 & 171 \\
0.4 & 10 & 214 & 63{,}993 & 116 & 192{,}233 & 283 \\
\bottomrule
\end{tabular}

\caption{The center cut: rank of the exact $e^{-\beta H}$ for a discarded tail of
$1\text{e-}5$, its number of strings above $1\text{e-}6$, the MPS bond there, and the
dictionary's stored strings and the rank of its coefficient matrix.}
\label{tab:lr-cut}
\end{table*}

At $N=16$, each of the 184 dictionary gates per step visits all 1.45 million stored strings.
By contrast, the numerical work of the 184 MPS gates stays between their endpoints (aside from copying the state at the start of each gate), compressing 800 cuts per step in total at roughly $\chi^3$ each with $\chi\approx44$.
On a single CPU core at $N=16$, the dictionary takes 526\,s and the MPS takes 3.2\,s.

\subsection{The 19-site comparison: further runs}
\label{app:fig5-more}
Removing the bond cap and using only the per-value threshold $2^{-k}$ lets the MPS bond dimension grow with $\beta$ like the dictionary string count and yields lower accuracy per stored number than a fixed bond: at $\beta=0.4$, threshold $2^{-7}$ stores $2.1\times10^{5}$ numbers at error 0.15, whereas fixed $\chi=64$ stores $2.7\times10^{5}$ numbers at error 0.030.
With limits of $6.8\times10^{4}$, $1.0\times10^{6}$, and $4.0\times10^{6}$ strings, the dictionary energy stalls near $-25$, $-33$, and $-36$, whereas the operator MPS with the same storage tracks NLCE and reaches $-43.1$, $-43.9$, and $-44.3$ at $\beta=2$.
By $\beta=1.2$, the runs with a string limit lie 0.47 to 1.2 from NLCE, compared with 0.03 to 0.16 for the MPS; their code at $\epsilon=1\text{e-}4$ is 0.24 away there, after 9.0\,h and with $6.8\times10^{8}$ strings (\cref{tab:fig5-time} lists every run's error and time).

\subsection{Second order on both sides: every run}
\label{app:fig5-time}
In the second-order comparison of \cref{sec:fig5}, every dictionary run except the two fastest is slower than the MPS at $\chi=16$, and all but one are also less accurate (\cref{tab:fig5-time}).
At $\beta=0.4$, the most accurate dictionary run (their code at $\epsilon=1\text{e-}5$) lies 0.15 per site from NLCE after 2.0\,h (7.8\,h with our dictionary code), slightly better than the 0.16 of $\chi=16$ after 0.011\,h; $\chi=32$ reaches 0.061 in 0.025\,h and $\chi=256$ reaches $2.0\text{e-}3$ in 1.4\,h.

\begin{table*}[tbp]
\centering\small
\begin{tabular}{@{}lrrrrrr@{}}
\toprule
 & \multicolumn{2}{c}{$\beta=0.4$} & \multicolumn{2}{c}{$\beta=0.8$} & \multicolumn{2}{c}{$\beta=1.2$} \\
\cmidrule(lr){2-3}\cmidrule(lr){4-5}\cmidrule(lr){6-7}
Run & error & hours & error & hours & error & hours \\
\midrule
our dictionary, $1.8\cdot10^{4}$ strings & $6.7\text{e-}1$ & 0.0058 & $1.1$ & 0.011 & $1.2$ & 0.017 \\
our dictionary, $6.8\cdot10^{4}$ strings & $4.9\text{e-}1$ & 0.02 & $8.7\text{e-}1$ & 0.039 & $9.8\text{e-}1$ & 0.059 \\
our dictionary, $2.7\cdot10^{5}$ strings & $4.4\text{e-}1$ & 0.091 & $7.8\text{e-}1$ & 0.18 & $8.7\text{e-}1$ & 0.28 \\
our dictionary, $1.0\cdot10^{6}$ strings & $3.4\text{e-}1$ & 0.3 & $5.6\text{e-}1$ & 0.59 & $5.9\text{e-}1$ & 0.87 \\
our dictionary, $4.0\cdot10^{6}$ strings & $2.2\text{e-}1$ & 1.1 & $4.5\text{e-}1$ & 2.3 & $4.7\text{e-}1$ & 3.4 \\
their code, $\epsilon=1\text{e-}5$ & $1.5\text{e-}1$ & 2.0 & -- & -- & -- & -- \\
their code, $\epsilon=1\text{e-}4$ & $3.4\text{e-}1$ & 0.024 & $3.6\text{e-}1$ & 0.68 & $2.4\text{e-}1$ & 9.0 \\
their code, $\epsilon=1\text{e-}3$ & $7.0\text{e-}1$ & $3.4\text{e-}4$ & $1.1$ & $9.7\text{e-}4$ & $9.8\text{e-}1$ & 0.0047 \\
MPS $\chi$=16 & $1.6\text{e-}1$ & 0.011 & $1.7\text{e-}1$ & 0.022 & $1.6\text{e-}1$ & 0.033 \\
MPS $\chi$=32 & $6.1\text{e-}2$ & 0.025 & $9.0\text{e-}2$ & 0.049 & $9.9\text{e-}2$ & 0.073 \\
MPS $\chi$=64 & $3.0\text{e-}2$ & 0.13 & $6.9\text{e-}2$ & 0.27 & $8.9\text{e-}2$ & 0.4 \\
MPS $\chi$=128 & $1.3\text{e-}2$ & 0.35 & $4.5\text{e-}2$ & 0.72 & $6.5\text{e-}2$ & 1.1 \\
MPS $\chi$=256 & $2.0\text{e-}3$ & 1.4 & $9.7\text{e-}3$ & 2.8 & $2.9\text{e-}2$ & 4.2 \\
MPS $\chi$=512 & $1.7\text{e-}3$ & 8.7 & $1.2\text{e-}2$ & 17 & -- & -- \\
\bottomrule
\end{tabular}

\caption{Second order on both sides: error per site against NLCE and propagation time in
hours (8 threads, one run each on shared nodes) to $\beta=0.4$, 0.8, and 1.2, for every
dictionary run (string limits in our dictionary code, cutoffs in their code) and every MPS bond. Increasing the bond dimension to $\chi=512$ gives no further gain within the uncertainty of the NLCE reference. Dashes: not reached.}
\label{tab:fig5-time}
\end{table*}

\subsection{The larger-hexagon runs}
\label{app:large-hexagons}
\begin{figure*}[tbp]
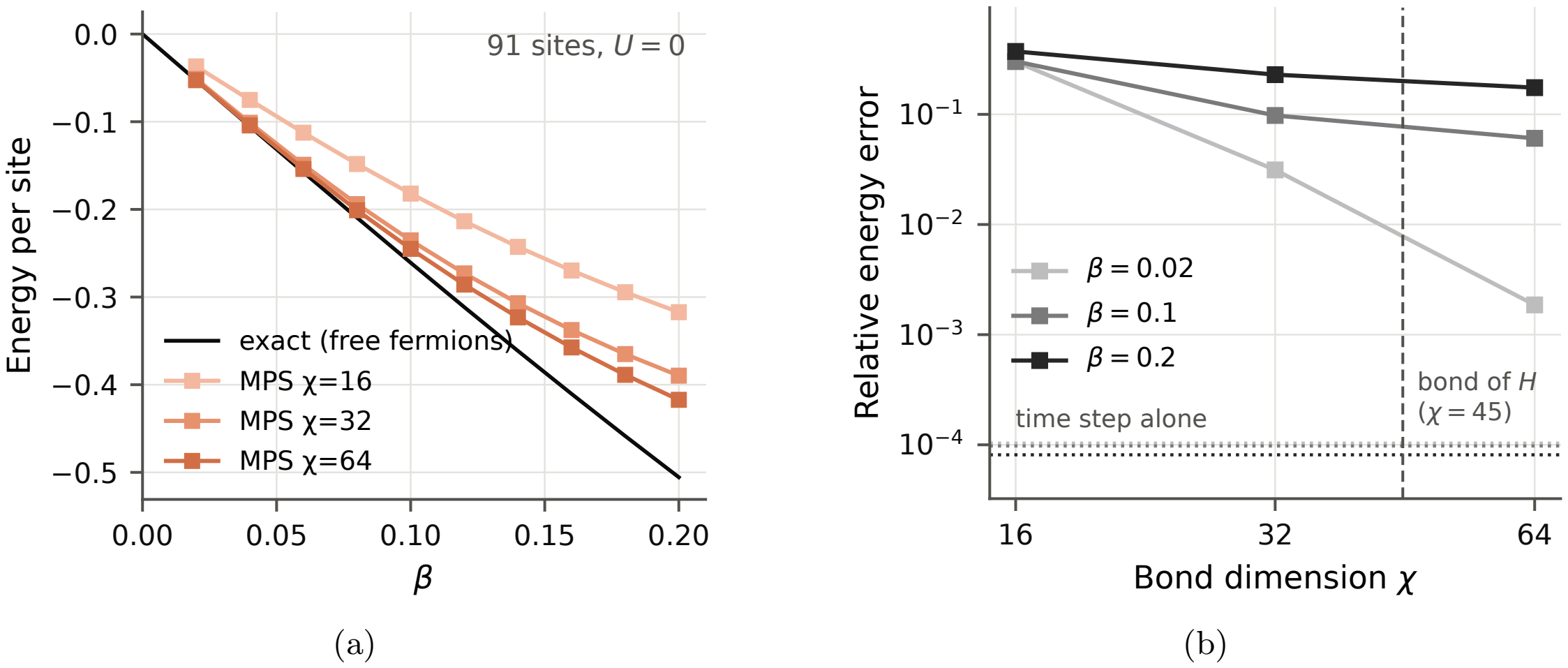
\centering
\panel[0.40]{\FREE/energy_thermal_hubbard-u0-hexagon_N91_dt0p02_cap16+32+64_asof2026-12-07}\hspace{0.05\linewidth}%
\panel[0.40]{\FREE/relative-error-vs-cap_thermal_hubbard-u0-hexagon_N91_beta0p02+0p1+0p2_dt0p02_cap16+32+64_asof2026-12-07}
\caption{Without interaction, where the exact energy is known, the MPS error falls quickly with $\chi$ at $\beta=0.02$ but slowly at $\beta=0.2$. Spinful Hubbard model at $U=0$ on the 91-site hexagon with the settings of \cref{fig:large-hexagons} (second order, step 0.02 from the identity, normalized after every gate, per-value cutoff $2^{-30}$, fixed $\chi$, direct readout at $\beta$), one laptop core per run. (a) Energy per site for $\chi=16$, 32, and 64 (orange-red squares, darker for larger $\chi$) and the exact energy of $e^{-\beta H}$, computed from the single-particle energies of the $91\times91$ hopping matrix rather than from NLCE (black line). (b) Relative error against the exact energy at $\beta=0.02$, 0.1, and 0.2 (light to dark). Dotted: the untruncated Trotter product with the same gates against exact, the time-step error alone. Dashed: the bond of 45 that the Hamiltonian alone needs.}
\label{fig:free-check}
\end{figure*}

Without interaction ($U=0$) the Hubbard model is free fermions, so the exact energy on a hexagon follows from its $n\times n$ hopping matrix, without Majorana strings or NLCE.
\Cref{fig:free-check} uses this as an exact reference for the thermal runs of \cref{fig:large-hexagons}: the same driver and settings with $U=0$, on the 91-site hexagon.
At $\beta=0.02$ the error falls from 30\% at $\chi=16$ to 3.1\% at $\chi=32$ and 0.19\% at $\chi=64$, once $\chi$ is above the bond of 45 that the Hamiltonian alone needs here; the time step alone contributes $1\text{e-}4$.
At $\beta=0.2$ the error still falls with $\chi$, but slowly, from 37\% to 23\% and 17.5\%.
This is the pattern of the 469-site energies in \cref{fig:large-hexagons}a, so it is not caused by the NLCE reference or by the interaction.
With interaction the Hamiltonian alone needs a bond of 30, 46, 70, and 102 on 37, 91, 217, and 469 sites, four for every site across the widest row plus two.
We ran this check on 91 sites because one step there takes 14\,s at $\chi=16$ and about 170\,s at $\chi=64$ on one laptop core, whereas on 469 sites one step takes about an hour at $\chi=64$ and 3.8 hours at $\chi=128$ (\cref{tab:large-hexagons}).

\begin{figure*}[tbp]
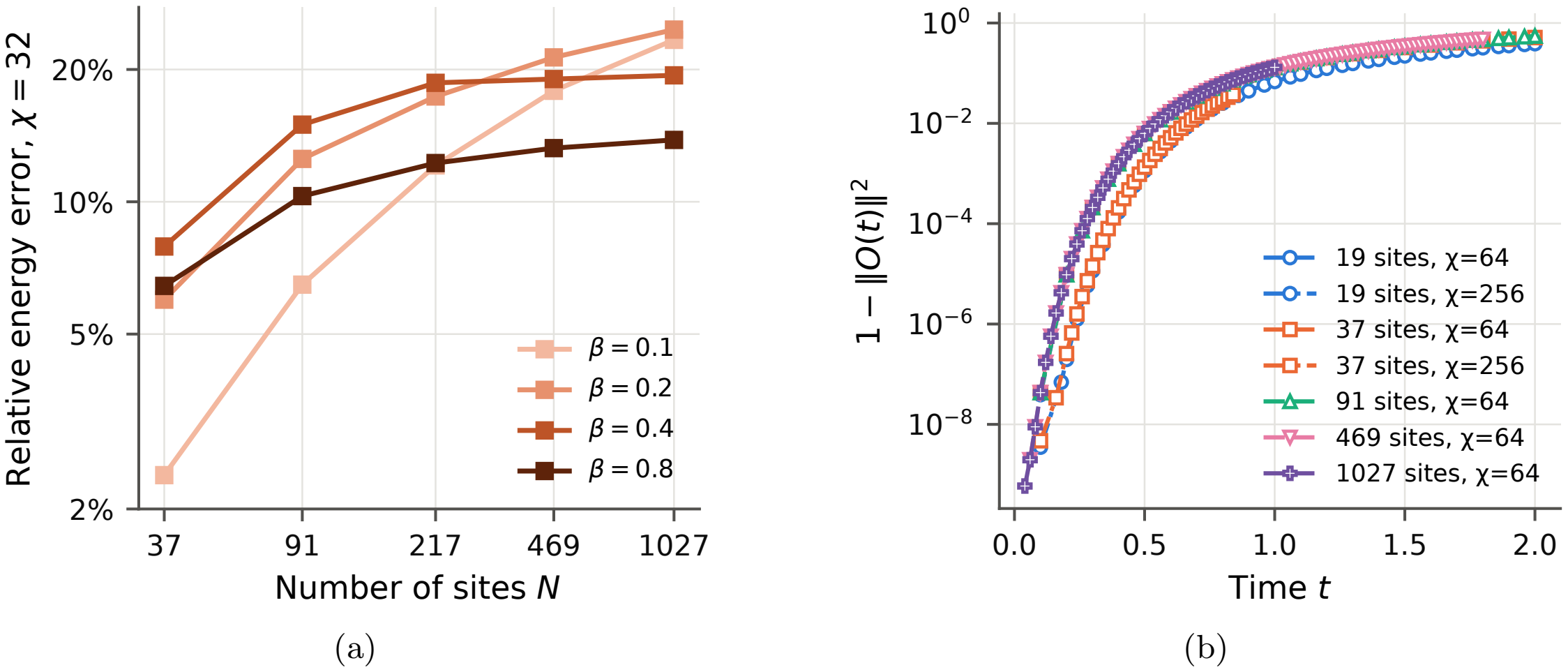
\centering
\panel[0.40]{\LHEX/relative-error-vs-size_thermal_hubbard-u8-hexagon_N37+91+217+469+1027_beta0p1+0p2+0p4+0p8_dt0p02_cap32_asof2026-12-07}\hspace{0.05\linewidth}%
\panel[0.40]{\LHEX/norm-loss_realtime_hubbard-u8-hexagon_N19+37+91+469+1027_dt0p02_eps1e-06_cap64+256_asof2026-12-07}
\caption{At a fixed bond the thermal error grows with the width of the hexagon, and in real time the norm lost to truncation grows with time on every size. (a) Relative energy error against NLCE at $\chi=32$ for 37 to 1027 sites, one line per $\beta$, the runs of \cref{fig:large-hexagons}. (b) Norm lost to truncation, $1-\|O(t)\|^2$, in the real-time runs of \cref{fig:large-hexagons}d at $\chi=64$ (solid) and 256 (dash-dot); it vanishes without truncation.}
\label{fig:large-hexagons-more}
\end{figure*}

\begin{table*}[tbp]
\centering\small
\begin{tabular}{llrrrrr}
\toprule
Kind & Sites (modes) & $\chi$ & Reached & s/step & Peak GiB & Stored MiB\\
\midrule
thermal & 37 (74) & 32 & $\beta=1$ & 13 & 0.05 & 2.2\\
thermal & 91 (182) & 32 & $\beta=1$ & 62 & 0.06 & 5.5\\
thermal & 217 (434) & 32 & $\beta=1$ & 267 & 0.09 & 13.4\\
thermal & 469 (938) & 16 & $\beta=1$ & 520 & 0.08 & 7.3\\
thermal & 469 (938) & 32 & $\beta=1$ & 968 & 0.12 & 29.2\\
thermal & 469 (938) & 64 & $\beta=1$ & 3667 & 0.33 & 116.6\\
thermal & 469 (938) & 128 & $\beta=0.8^\ast$ & 13836 & 1.14 & 465.6\\
thermal & 469 (938) & 256 & $\beta=0.2^\ast$ & 51795 & 4.36 & 1861.1\\
thermal & 1027 (2054) & 16 & $\beta=1$ & 2351 & 0.11 & 16.0\\
thermal & 1027 (2054) & 32 & $\beta=1$ & 3838 & 0.22 & 64.0\\
thermal & 1027 (2054) & 64 & $\beta=0.9^\ast$ & 12210 & 0.63 & 256.1\\
thermal & 1027 (2054) & 128 & $\beta=0.18^\ast$ & 54744 & 2.31 & 1023.6\\
\midrule
real time & 19 (38) & 64 & $t=2$ & 67 & 0.09 & 4.1\\
real time & 19 (38) & 256 & $t=2$ & 762 & 0.85 & 61.1\\
real time & 37 (74) & 64 & $t=2$ & 190 & 0.12 & 8.6\\
real time & 37 (74) & 256 & $t=0.84^\ast$ & 1929 & 1.15 & 133.1\\
real time & 91 (182) & 64 & $t=2$ & 741 & 0.17 & 22.1\\
real time & 469 (938) & 64 & $t=1.8^\ast$ & 6243 & 0.39 & 95.7\\
real time & 1027 (2054) & 64 & $t=1^\ast$ & 11272 & 0.47 & 105.1\\
\bottomrule
\end{tabular}

\caption{The larger-hexagon runs of \cref{fig:large-hexagons}: sites (modes, one MPS tensor each), fixed bond $\chi$, the $\beta$ or $t$ reached, evolution time per step, peak process memory and the size of the stored operator. One run per case on a shared CoolMUC-4 node with one BLAS thread (8 for $\chi=128$ and 256 on 469 sites and for $\chi=256$ in real time), so the times show reach rather than speed. $^\ast$Stopped at the time limit of the job (24 hours on 37 sites, 7 days on 469 and 1027 sites).}
\label{tab:large-hexagons}
\end{table*}

\subsection{Real time on the 7-site hexagons}
\label{app:tri-real}

\begin{figure*}[tbp]
\centering
\panel[0.32]{\MAINmemory/peak-memory_realtime_hexagon7-spinful-u8_N7_t0-2_dt0p02_eps1e-06_cap1024_threads1}\hfill
\panel[0.32]{\MAINmemory/distance-trotter_realtime_hexagon7-spinful-u8_N7_t0-2_dt0p02_eps1e-06_cap1024_threads1}\hfill
\panel[0.32]{\MAINmemory/distance-exact_realtime_hexagon7-spinful-u8_N7_t0-2_dt0p02_eps1e-06_cap1024_threads1}

\smallskip
\includegraphics[width=0.6\linewidth]{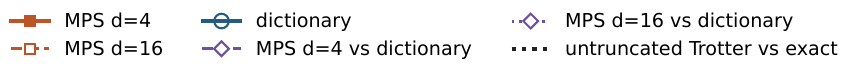}
\caption{On 14 modes the dictionary gets further than the MPS. Real-time evolution of $2n_{j_0\uparrow}-I$ on the spin-up mode of the central site of
the 7-site spinful Hubbard hexagon ($t=1$, $U=8$, 14 modes), second-order step size of
0.02, cutoff $1\text{e-}6$ per update, maximum bond dimension 1024, one thread and about 23 hours per
case; the horizontal extent of each curve shows how far the run got. (a) Peak process memory at each readout for the block-sparse
MPS with $d=4$ (filled squares) and $d=16$ (open squares) and the dictionary
(circles). (b) $L_2$ distance of the density profile from each method's untruncated
Trotter product, and between the MPS and the dictionary. (c) Distances from exact
evolution, including the untruncated Trotter error (dotted). The references use blocks of fixed particle number. The maximum bond dimension starts limiting truncation at $T\approx0.3$.}
\label{fig:tri-real-spinful}
\end{figure*}

\Cref{tab:tri-real} summarizes the 7-site real-time runs of \cref{sec:large-hexagons}.

\begin{table*}[tbp]
\centering\small
\begin{tabular}{@{}llrrrrrrr@{}}
\toprule
 & & \multicolumn{2}{c}{$\epsilon=1\text{e-}4$} & \multicolumn{2}{c}{$\epsilon=1\text{e-}5$} & \multicolumn{2}{c}{$\epsilon=1\text{e-}6$} & $\chi_{\max}$ from \\
\cmidrule(lr){3-4}\cmidrule(lr){5-6}\cmidrule(lr){7-8}
Model & Method & $T$ & error & $T$ & error & $T$ & error & $T$ \\
\midrule
spinless & MPS, $d=4$ & 2 & $3.4\text{e-}4$ & 2 & $1.6\text{e-}5$ & 2 & $1.1\text{e-}6$ & -- \\
spinless & dictionary & 2 & $1.7\text{e-}3$ & 2 & $9.6\text{e-}5$ & 2 & $5.3\text{e-}6$ & -- \\
\midrule
spinful & MPS, $d=4$ & 0.64 & $4.4\text{e-}4$ & 0.5 & $2.2\text{e-}5$ & 0.44 & $9.8\text{e-}7$ & 0.3 \\
spinful & MPS, $d=16$ & 0.6 & $3.7\text{e-}4$ & 0.46 & $9.8\text{e-}6$ & 0.38 & $4.5\text{e-}7$ & 0.3 \\
spinful & dictionary & 0.82 & $5.3\text{e-}4$ & 0.62 & $3.1\text{e-}5$ & 0.52 & $1.6\text{e-}6$ & -- \\
\bottomrule
\end{tabular}

\caption{The 7-site hexagons in real time to $T=2$: the time each run reached in its
23 hours, and its $L_2$ distance from its own untruncated Trotter product (density profile) at the last time compared, a multiple of 0.1. ``$\chi_{\max}$ from'': the first saved time
at which the maximum bond dimension 1024 removed weight, at $\epsilon=1\text{e-}6$. The MPS and the
dictionary use the same gates in the same order.}
\label{tab:tri-real}
\end{table*}

\section{Two further options for the thermal MPS}
\label{app:thermal-options}
\paragraph{Drop Schmidt values below $2^{-k}$:} Once $c_0$ is normalized to unity after every gate, the per-value threshold $\epsilon=2^{-k}$ (replacing \cref{eq:cumulative-truncation}) is the closest analogue of Rudolph et al.'s coefficient threshold $2^{-k}$, applied to Schmidt values instead of string coefficients. At $\beta=0.1$, combining this threshold with normalization reduces the storage needed for an energy error of about $9\text{e-}3$ from $4.2\times10^5$ numbers (unnormalized $\epsilon=1\text{e-}3$, error $8.2\text{e-}3$) to $3.2\times10^4$ numbers at $2^{-10}$ (error $9.1\text{e-}3$), primarily due to normalization.

\paragraph{Read the observables at $\beta$ from the operator at $\beta/2$:} Because a symmetric second-order step is a palindrome of Hermitian gates, if $A=\rho(\beta')$ is the untruncated operator after $k$ steps, then $AA^\dagger$ is the operator after $2k$ steps; with truncation, $AA^\dagger$ gives a positive approximation.
This yields
\begin{equation}
\begin{gathered}
\langle M_m\rangle_{2\beta'}=\frac{\operatorname{Tr}(A^\dagger M_mA)}{\operatorname{Tr}(A^\dagger A)}
 =\frac{\langle A,M_mA\rangle}{\langle A,A\rangle},\\
\langle X,Y\rangle=2^{-L}\operatorname{Tr}(X^\dagger Y).
\end{gathered}
\label{eq:half-beta}
\end{equation}
This guarantees positivity even when truncation breaks Hermiticity.
It is also inexpensive, because $M_mA$ is a single raw string action (\cref{alg:string}) modifying $A$ only on the span of $M_m$, and at negligible cutoff it reproduces direct readout on 7 sites to $1\text{e-}14$.
An error in $A$ affects both factors in $AA^\dagger$; at fixed bond dimension this readout was less accurate than direct readout in our comparison, so the main second-order runs use direct readout.
Rudolph et al.'s dictionary scheme, however, updates $\rho\to G\rho G = XX^\dagger$ with $X=G_n\cdots G_1$, so evolving $X$ with the operator MPS and reading out via \cref{eq:half-beta} reproduces their exact Trotter product (verified on 7 sites to $3.5\text{e-}8$ per site).

\section{Running the code of Rudolph et al.}
\label{app:replica}
\begin{figure*}[tbp]
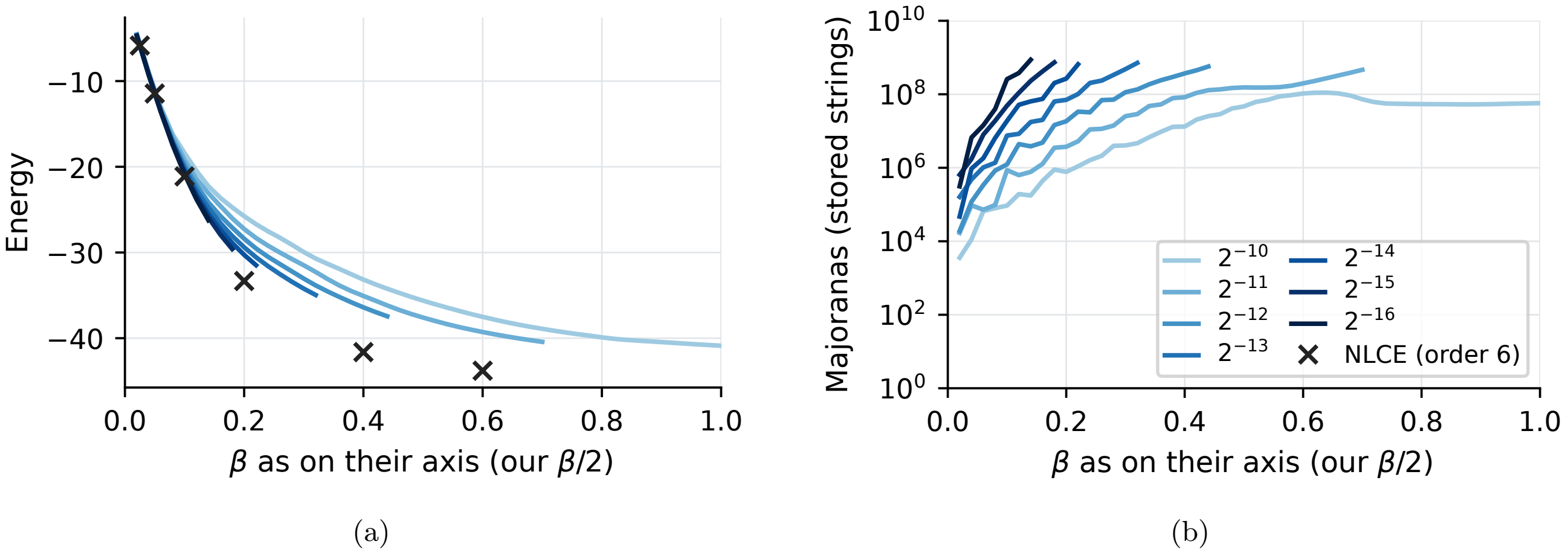
\centering
\panel[0.46]{\FIGfiveJ/julia-their-axes-energy_thermal_hexagon19-spinful-u8_N19_beta0-2_dt0p04}\hspace{0.04\linewidth}%
\panel[0.46]{\FIGfiveJ/julia-their-axes-strings_thermal_hexagon19-spinful-u8_N19_beta0-2_dt0p04}
\caption{Rudolph et al.'s code on 19 sites: their gate set, first order, our step 0.04 (their
0.02), division by the identity coefficient and the cut $2^{-k}$ after every rotation,
for $k=10$ (light) to 16 (dark), drawn at $\beta/2$ with the axis ranges of their
Fig.~5: (a) energy, (b) stored strings. Eight threads per run on shared nodes.}
\label{fig:fig5-replica}
\end{figure*}

We run \texttt{MajoranaPropagation.jl} by D'Anna and Rudolph~\cite{majoranapropagation_jl,danna2026majoranastringsimulationnonequilibrium} (version 0.4.1, commit c9ed4ba), the open-source library with which Rudolph et al.\ obtained their Majorana propagation results~\cite{rudolph2026thermalstatesimulationpauli}, in Julia 1.12~\cite{Bezanson_2017}.
It applies each gate to every stored string (\cref{sec:dictionary}), divides the operator by its identity coefficient, and drops coefficients below $2^{-k}$ in magnitude after every Majorana rotation, as in its own imaginary-time example.
On that example (a 6-site Hubbard chain at $U=8$, step 0.02, cutoff $1\text{e-}4$ to $\beta=1.5$), our installation retains 179{,}131 strings, as in the published example.
Three details of their setup matter for the hexagon comparison: their library applies $Un_\uparrow n_\downarrow$ and $-\mu n$ as separate gates so on-site bilinears do not cancel within a step; the string count is sensitive to the step size; and their plotted $\beta$ axis corresponds to our $\beta/2$, since their energy curves match NLCE at twice the plotted $\beta$ (making their step 0.02 equivalent to our 0.04).
Running their gate set at our step 0.04 and plotting against $\beta/2$ gives roughly the string counts and energies of their Fig.~5 (\cref{fig:fig5-replica}).
Each run uses 8 threads and starts with a short untimed warm-up of the same case, so compilation is not timed.
On 19 sites, $2^{-10}$ reaches our $\beta=2$, and the tighter thresholds stop once their memory passes 40\% of a 200\,GB job\footnote{Their memory limit was 500\,GB.} ($4.6$--$8.7\times10^{8}$ strings), before their end points.
Applying the same rotations in the same order, our own dictionary kernel gives the same string count at every step and energies that agree to within $1\text{e-}14$ per site, on 7 and 19 sites up to our $\beta=0.4$.

\clearpage
\bibliography{bibliography/ref}

\end{document}